\documentclass{article}
\usepackage[T1]{fontenc}
\usepackage{iclr2027_conference,times}
\usepackage{amsmath,amsfonts}
\usepackage{graphicx}
\usepackage{wrapfig}
\usepackage{booktabs,tabularx,placeins}
\usepackage{hyperref}
\usepackage{url}
\usepackage{framed}
\ifdefined\XeTeXversion
  \catcode"221E=13
  \protected\def∞{\ensuremath{\infty}}
\else
  \ifdefined\DeclareUnicodeCharacter
    \DeclareUnicodeCharacter{221E}{\ensuremath{\infty}}
  \fi
\fi
\makeatletter
\renewcommand{\section}{\@startsection{section}{1}{\z@}
  {-8pt}{5pt}{\large\sc\raggedright}}
\renewcommand{\subsection}{\@startsection{subsection}{2}{\z@}
  {-6pt}{3pt}{\normalsize\sc\raggedright}}
\renewcommand{\subsubsection}{\@startsection{subsubsection}{3}{\z@}
  {-5pt}{2pt}{\normalsize\sc\raggedright}}
\makeatother

\title{EnterpriseSaga: A Billion-Token Benchmark\\for Evidence Retrieval and Reasoning\\over Evolving Enterprise Knowledge}
\author{Yang Qiao$^{1,2}$ \quad Xuchao Zhang$^{1,3}$ \quad Liang Zhao$^{1,2}$\\
\textbf{Bowen Zhu}$^{1}$ \quad \textbf{Hasibul Haque}$^{1}$\\[4pt]
\normalfont $^{1}$Causal Dynamics Lab \quad $^{2}$Emory University\\
\normalfont $^{3}$Microsoft}

\iclrfinalcopy
\hypersetup{
  hidelinks,
  pdftitle={EnterpriseSaga: A Billion-Token Benchmark for Evidence Retrieval and Reasoning over Evolving Enterprise Knowledge},
  pdfauthor={Yang Qiao, Xuchao Zhang, Liang Zhao, Bowen Zhu, Hasibul Haque}
}
\begin{document}
\maketitle
\lhead{Preprint}
\vspace{-8pt}

\begin{abstract}
Enterprise question answering requires connecting evidence across systems while
distinguishing activities that share participants, terminology, and business context.
We introduce EnterpriseSaga, a billion-token benchmark for evidence retrieval and
reasoning built around a synthetic B2B SaaS company. It contains 966 questions spanning
18 months and 12 enterprise systems, with 1.213 billion tokens in the exported
serialization. Our Coarse-to-Fine Enterprise Simulation Framework develops projects
and recurring operations within a shared company history and generates artifacts
grounded in their activities. To represent the repetition and overlap of real company
operations in finer detail, question-conditioned augmentation enriches local business
contexts with artifacts of comparable activities. Across seven evaluated systems,
reranking and iterative search improve answer quality, although full-corpus performance
remains substantially below the gold-evidence reference. System rankings reverse
between multi-hop and synthesis questions, revealing different strengths in relational
search and information coverage. Scale experiments show lower performance as the company
background expands, with questions and annotated supporting files held fixed. Additional
analyses examine evidence use, computational costs, reader--judge sensitivity, and
question and annotation quality through human assessment.
The benchmark website and leaderboard are available at
\url{https://enterprisesaga-leaderboard.onrender.com/}.

\end{abstract}

\section{Introduction}
\label{sec:introduction}
\begin{wrapfigure}[21]{r}{0.42\textwidth}
    \vspace{-\baselineskip}
    \centering
    \setlength{\parskip}{0pt}
    \includegraphics[width=\linewidth,trim=0 4bp 0 0,clip]{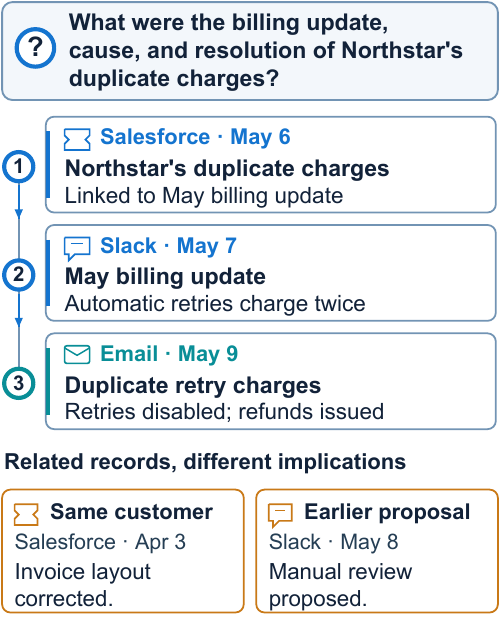}
    \par\vspace{-2pt}
    \setlength{\abovecaptionskip}{2pt}
    \small
    \caption{An example of connecting evidence across systems and time amid similar activities and proposals.}
    \label{fig:intro-business-evidence}
    \vspace{-6pt}
\end{wrapfigure}
The information needed to answer business questions is produced through a company's
day-to-day work. As teams coordinate across enterprise systems, messages, tickets, and
documents capture different parts of an activity and its changing outcomes. Consider the
illustrative question in Figure~\ref{fig:intro-business-evidence}: ``What were the
billing update, cause, and resolution of Northstar's duplicate charges?'' Answering it
requires connecting a support ticket identifying the affected update, an engineering
discussion explaining the cause, and a later email confirming the resolution. An earlier
complaint concerns the same customer but a different incident, while a preliminary
proposal does not establish the final outcome. Enterprise question answering therefore
requires evidence retrieval and reasoning to locate relevant artifacts, determine which
facts apply, and connect evidence across activities, systems, and time.

Recent benchmarks address different aspects of this challenge. NoLiMa studies long-context
retrieval beyond literal matching, while BEAM examines memory over coherent
conversational histories~\citep{modarressi2025nolima,tavakoli2025beyond}. Enterprise-related benchmarks address
questions over workplace artifacts: HERB generates supporting evidence through
query-guided workflows, while EnterpriseRAG-Bench combines project-grounded document
generation with topic-based corpus expansion~\citep{choubey2025benchmarking,sun2026enterpriserag}. Workplace benchmarks such as
TheAgentCompany model a company environment, but evaluate task execution rather than
question answering over its accumulated artifacts~\citep{xu2026theagentcompany}.
These directions motivate a setting that connects enterprise question answering with
the activities through which company information develops. We pursue this connection
by constructing a shared, evolving company history in which projects, recurring
operations, and organizational changes produce both supporting and background artifacts.
Related activities share participants and terminology, requiring systems to use business
relationships, timing, and scope to determine which evidence applies.

Building such a benchmark requires addressing four challenges. First, a shared company
context needs to connect activities across teams while tracking changes in participants,
responsibilities, and plans. Second, a long company history requires detailed local
activities that remain connected to broader developments. Project work progresses
through linked stages, while recurring operations produce related cases with different
circumstances and outcomes. Third, activities need to be expressed through evidence
distributed across systems. Different artifacts capture partial views at different
times, requiring control over shared facts and the distinction between proposed actions
and completed outcomes. Fourth, questions need verifiable answers within richly
developed business contexts. Real company operations involve repeated requests, parallel
assignments, and successive updates whose extensive overlap is difficult to reproduce
exhaustively, motivating finer elaboration around the situations selected for evaluation.

To address these challenges, we develop the Coarse-to-Fine Enterprise Simulation
Framework and use it to build EnterpriseSaga, a billion-token benchmark for evidence
retrieval and reasoning over evolving enterprise knowledge. Specifically, Company
Context Modeling establishes shared business and organizational conditions over time.
Hierarchical Project Planning progressively develops strategic initiatives into concrete
activities, while Scenario-Based Operations Generation produces recurring situations
with varied circumstances and outcomes. Artifact Plans and shared facts guide
Activity-Grounded Artifact Generation across 12 enterprise sources. Together, these
stages capture 18 months of work at Clearpath, a fictional company with approximately
1,000 initial employees. We use the resulting history to design multi-hop questions
that trace business relationships and synthesis questions that combine complementary
information. Evidence grounding traces their planned facts to generated artifacts and
verifies their support. Question-conditioned augmentation then develops the surrounding
business contexts in finer detail, adding artifacts of comparable activities with
different participants, periods, or versions. These additions enrich the local context
within the shared company setting while preserving the reference answers.

Experiments across seven retrieval pipelines and agents show gains from reranking and
iterative search, with substantial room for improvement relative to the gold-evidence
reference. System rankings reverse between multi-hop and synthesis questions, while
scale experiments reveal challenges as the company background expands. Further analyses
examine corpus composition, evidence requirements, retrieval coverage, failure cases,
and computational costs. Reader--judge comparisons and human assessment additionally
examine evaluation sensitivity and annotation quality. Our contributions are threefold:\nopagebreak[4]
\begingroup\setlength{\parskip}{2pt}\par
\noindent\textbf{(1)} We introduce EnterpriseSaga, a billion-token benchmark for enterprise question answering, with artifacts spanning 18 months of work at Clearpath. Its 966 questions evaluate evidence retrieval and reasoning within a shared company history, using reference answers, answer subfacts, and annotated sufficient evidence sets to assess answer quality and evidence selection.

\noindent\textbf{(2)} We develop the Coarse-to-Fine Enterprise Simulation Framework, combining company-wide activity planning and artifact generation with question-guided local refinement. The framework connects evolving business activities to questions with traceable supporting evidence and enriches their surrounding contexts with artifacts of comparable activities.

\noindent\textbf{(3)} We establish an empirical evaluation of enterprise question answering across retrieval pipelines and iterative agents, assessing answer quality, evidence recovery, and computational costs. Controlled corpus comparisons, question-level analyses, and execution traces characterize where systems succeed and where evidence acquisition and interpretation break down.
\par\endgroup

\section{Related Work}
\label{sec:related-work}

\textbf{Enterprise QA and evidence construction.}
WixQA and OfficeQA Pro evaluate QA over collected content, while HERB and
EnterpriseRAG-Bench use synthetic enterprise artifacts~\citep{cohen2025wixqa,opsahl2026officeqa,choubey2025benchmarking,sun2026enterpriserag}. EnterpriseRAG examines instruction
adherence under imperfect retrieval~\citep{miao2026enterpriserag}. WinSyn and OrgForge connect
generated evidence to project histories and organizational events~\citep{varhade2026winsyn,flynt2026orgforge}. EnterpriseSaga combines company-wide project and
operations planning with question-guided local refinement, supporting multi-hop and
synthesis questions within a shared, evolving business context.

\textbf{Workplace agents, long contexts, and memory.}
WorkArena, CRMArena, and TheAgentCompany evaluate workplace task execution~\citep{drouin2024workarena,huang2025crmarena,xu2026theagentcompany}. RULER, HELMET, and ETHIC examine information
use in long contexts~\citep{hsieh2024ruler,yen2025helmet,lee2025ethic}, while LongMemEval and
MEMTRACK study information retained or updated across interactions~\citep{wu2024longmemeval,deshpande2025memtrack}. EnterpriseSaga evaluates evidence retrieval and reasoning
over accumulated company activities, using a fixed corpus that captures their
development over time. Appendix~\ref{app:related-work} gives detailed comparisons
across these settings.

\section{EnterpriseSaga Corpus Construction}
\label{sec:corpus}

\begin{figure}[t]
    \centering
    \includegraphics[width=\linewidth]{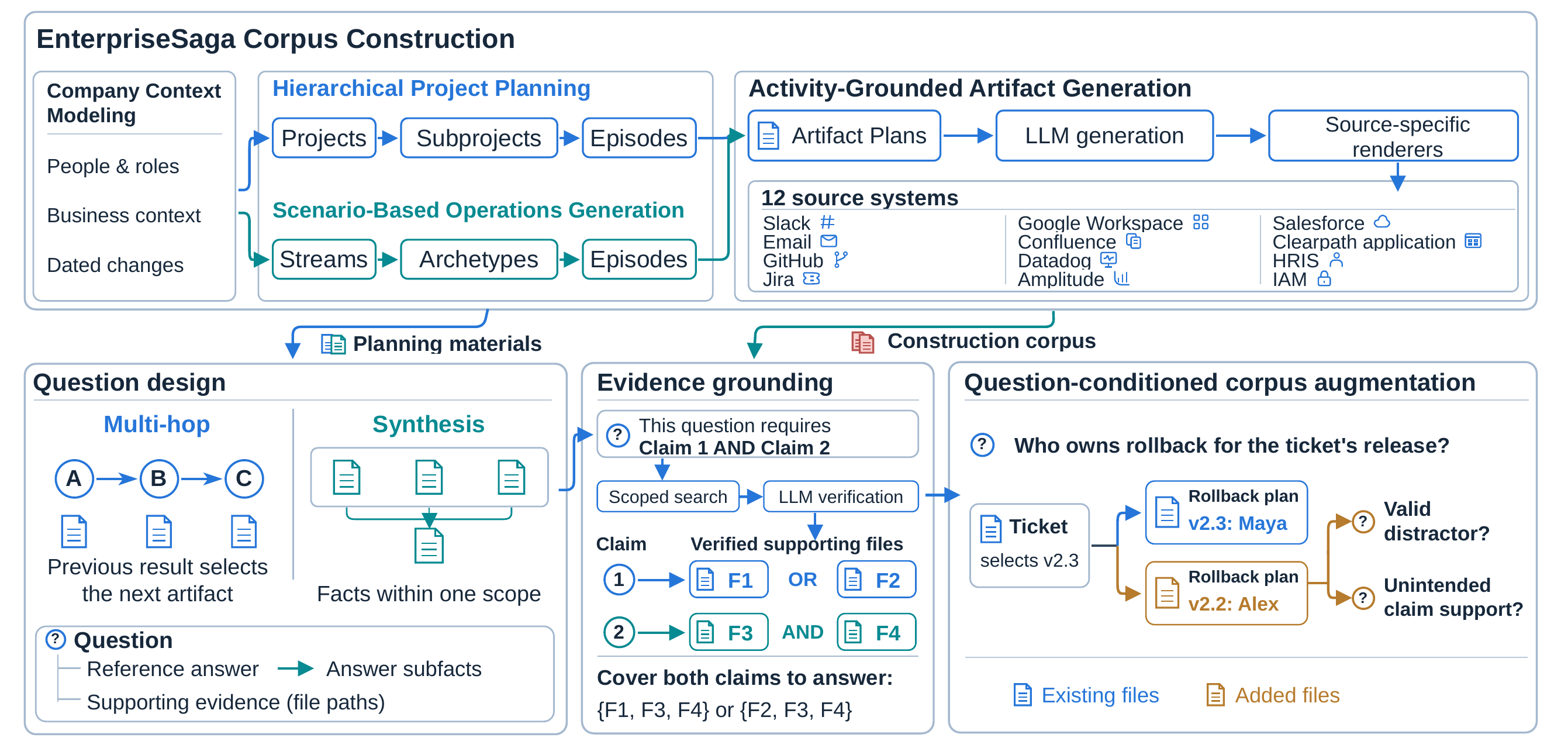}
    \caption{\textbf{EnterpriseSaga construction pipeline.}
    Company context supports two activity-generation paths, followed by artifact
    generation across 12 source systems. QA construction comprises question design,
    evidence grounding, and question-conditioned corpus augmentation. Competing
    claims are reviewed before artifact generation; the resulting artifacts are
    checked for intended content and unintended cross-question support. Retained,
    verified support updates the evidence annotations. Planning hierarchies are schematic.}
    \label{fig:corpus-construction}
\end{figure}

Our Coarse-to-Fine Enterprise Simulation Framework plans company activities before
generating their artifacts, preserving shared business context and links for subsequent
QA construction. Figure~\ref{fig:corpus-construction} summarizes the framework, from
company modeling and activity planning to artifact generation, QA construction, and
corpus refinement.
Throughout corpus construction, batch generation uses GPT-5.6-luna, and
model-based review uses GPT-5.6-sol with medium reasoning effort~\citep{todo68}.

\subsection{Company Context Modeling}
\label{sec:company-context}

A shared company setting connects work across departments through common business
objectives, participants, and resources. Human guidance specifies Clearpath as a fictional
B2B SaaS company with approximately 1,000 initial employees and an 18-month horizon,
allowing sustained cross-team interactions and organizational change. Through iterative
human--LLM collaboration, we establish its business model, product portfolio, and initial
operating state. Strategic initiatives define development objectives and milestones;
employee and external-entity registries establish the teams, customers, partners, and
relationships available to subsequent activities.

To represent changes in this setting, LLM-generated department-level workforce plans are
expanded programmatically into dated personnel events. Employment and role histories
constrain when employees can participate and which responsibilities they hold. The
resulting registry contains 666 events affecting 642 employees, covering hiring,
departures, promotions, transfers, reporting changes, and leave. Human review focuses on
the plausibility of high-level business and organizational specifications, personnel
distribution, and planned workforce changes. Appendix~\ref{app:foundations} provides the
company profile, organizational distributions, personnel-event statistics, and review
procedures.

\subsection{Hierarchical Project Planning}
\label{sec:projects}

Developing detailed activities across an 18-month company history requires coordinating
local execution with broader business plans. We use hierarchical planning to
progressively specify objectives, boundaries, and dependencies before elaborating
execution details. Starting from the strategic initiatives in
Section~\ref{sec:company-context}, we consolidate shared capability requirements into
programs, organize sustained execution areas as workstreams, and define projects with
bounded objectives and time windows.

The company story then describes developments that change these plans, linking
company-level events to their consequences for project scope, schedules, and staffing.
These developments can also initiate new work: five event-triggered projects expand the
initial portfolio from 79 to 84 projects. Project stories elaborate execution within this
shared trajectory, while subproject stories specify delivery boundaries, participants,
and handoffs. These stories are expanded into episodes describing how individual
matters progress, then into occurrences specifying dated actions, participants, and
before-and-after states. Each expansion follows the scope, timing, and established
outcomes of its source narrative, with participant assignments checked against personnel
histories. Retained links connect company developments to local activities and provide
a path for subsequent QA construction to trace planned facts to their intended evidence.
Appendix~\ref{app:projects} reports the planning inventory, cross-project relationships,
construction constraints, and a worked example spanning a shared event, local execution,
and a downstream handoff.

\subsection{Scenario-Based Operations Generation}
\label{sec:operations}

Alongside project work, companies repeatedly handle activities such as customer support,
invoice reconciliation, and employee onboarding. Their recurrence calls for reusable
scenarios that produce distinct cases with different circumstances and outcomes.
Operational programs and streams organize ongoing responsibilities; story families
describe recurring mechanisms and decision branches; scenario archetypes specify
concrete situations, role requirements, and possible outcomes.

We allocate episodes across archetypes according to recurrence patterns and scenario
categories. Episodes from the same archetype are generated jointly, varying their
business objects, evidence, complications, and decisions. The resulting 9,000 archetypes
produce 50,003 operational episodes. A worked invoice-challenge example illustrates how
similar requests lead to different outcomes: reconciliation of reporting boundaries,
correction of a billing discrepancy, confirmation of billed usage, or an unresolved
dispute (Appendix~\ref{app:operations}). Project-linked episodes additionally inherit
delivery and handoff facts, connecting project execution to subsequent operational
responses. All episodes enter the shared occurrence and artifact-generation stages.
Appendix~\ref{app:operations} also provides the operational taxonomy, allocation
procedure, and instance-generation controls.

\subsection{Activity-Grounded Artifact Generation}
\label{sec:records}

Business activities leave partial accounts across systems, with each artifact reflecting
its purpose and stage of work. We generate artifacts across 12 sources covering
communication, documents and knowledge, engineering and work tracking, customer
operations, monitoring and analytics, and personnel and access management.
Source-specific specifications define the information each system records and how it is
expressed: Slack captures conversational exchanges, Jira tracks issues and actions, and
Amplitude records behavioral analyses and metrics. Format specifications draw on
official API schemas, documented exports, and public standards where available,
supplemented by explicitly defined internal formats
(Appendix~\ref{app:records-plans}).

An Artifact Plan connects an episode's ordered occurrences to the artifacts they create
or modify, specifying the source, participants, content requirements, and lifecycle.
One occurrence can contribute to several artifacts, while later occurrences can extend
a thread, change a system record, or revise a document. Conditioned on these plans, an
LLM generates shared observations and artifact-specific details. A structured fact layer
tracks where observations are established and which later observations supersede them.
Artifact dates and generation instructions distinguish proposed actions from completed
outcomes. Source-specific specifications and persistent person-level profiles guide
expression, while programmatic renderers supply identifiers, timestamps, and metadata.
Appendix~\ref{app:records} details the plan schema, lifecycle rules, and generation
procedure, with a worked example tracing an invoice investigation across systems from
the initial discrepancy to its resolution.

\section{QA Construction and Corpus Refinement}
\label{sec:qa-construction}

\noindent\textbf{Question design.}
Business questions may require identifying the relevant activity through connections
to other work or combining information distributed across several activities. We
therefore initially design multi-hop and synthesis questions from the planning
materials. For multi-hop questions, we explore the materials step by step: a fact
recovered from the current record supplies the identifying information used to find
the next. Each accepted step records the fact, its source, and its connection to the
preceding step. We then formulate a question around the resulting path, leaving
intermediate results to be recovered by the answering system. For synthesis questions,
we establish a business scope and select a single information need, such as the
handoff responsibilities of participating teams. We assemble the relevant facts
across that scope and separately review their support and the answer's coverage.
Each question is accompanied by a reference answer and reasoning claims: factual
statements that establish intermediate relationships or supply the requested
information. Appendix~\ref{app:qa-design} details both construction procedures.
To check whether the proposed
dependencies are needed to identify the requested answer, we withhold individual
claims and test whether the remaining claims still suffice. These tests guide
revisions to the recorded reasoning routes. Reference answers are decomposed into
answer subfacts, with checks for coverage, redundancy, and preservation of qualifying
conditions. Appendix~\ref{app:qa-validation} details these checks.

\noindent\textbf{Evidence grounding.}
We establish support for each claim and expand the coverage of its supporting files.
We trace claims through the planning hierarchy to Artifact Plans and their generated
artifacts. When an artifact does not express supporting content specified in its plan,
we revise or supplement it to realize the planned content. To discover additional
support, we search artifacts within the relevant business scopes using programmatic
keyword screening followed by LLM-based semantic verification. The verification
assesses both which claims the candidate files support and whether their content
suffices to answer the question. Verified passages identify alternative supporting
files or groups of files that jointly support a claim. Combining these support
options across a reasoning route yields a sufficient evidence set. Questions with
verified whole-question support in one file are retained as single-file questions.
Appendix~\ref{app:qa-grounding} describes scope selection, evidence verification, and
support-set construction.

\noindent\textbf{Question-conditioned corpus augmentation.}
Recurring business activities produce artifacts that can be highly similar in content
while referring to different events, participants, or stages of work. The extensive
repetition and overlap of real company operations are difficult to reproduce
exhaustively. To enrich the local context around evaluated business situations, we
synthesize competing claims conditioned on each question's reasoning claims. For
multi-hop questions, these introduce similar candidates distinguished by information
recovered earlier. For example, ticket CS-1842 identifies billing release v2.3, whose
rollback owner is Maya; an added plan assigns Alex to v2.2. The ticket's release
identifier determines which assignment applies. For synthesis questions, comparable
activities lie outside the requested scope, such as a January release added alongside
evidence for a question about February release owners. Proposed claims are reviewed
for meaningful competition and conflicts with existing claims before artifact
generation. We then verify their expression in the generated artifacts and check for
unintended support for target and other potentially affected question claims. Such
support is preferentially removed through revision; retained, verified support is
incorporated into the evidence annotations. Appendix~\ref{app:qa-augmentation} details
claim review, artifact verification, and evidence updates.

\begin{figure}[htbp]
    \centering
    \includegraphics[width=\linewidth]{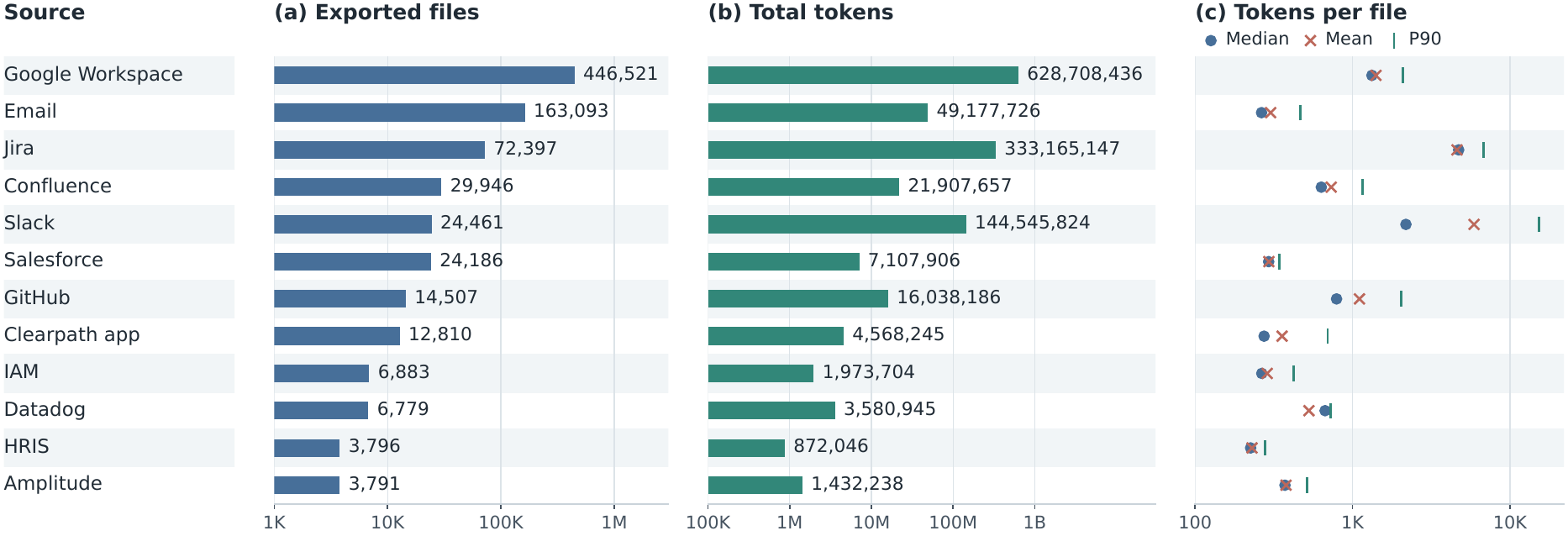}
    \caption{Corpus composition and file lengths for all 809,170 evaluation
    files. Source order is fixed across panels: (a) exported-file counts,
    (b) raw token totals, and (c) per-file median, mean, and P90 token lengths.
    All horizontal axes use base-10 logarithmic scales.
    Tokens include exported metadata and serialization;
    Appendix~\ref{app:quality} reports the counting protocol and tail statistics.}
    \label{fig:corpus-statistics}
\end{figure}

\noindent\textbf{Benchmark summary.}
The final benchmark contains 966 questions: 802 multi-hop, 143 synthesis, and
21 single-file questions. The reported minimum sufficient support spans multiple
files for 97.8\% of questions and multiple source systems for 61.4\%
(Appendix~\ref{app:qa-grounding}).
Human assessment of 100 questions, with two reviewers and third-reviewer
follow-up on flagged issues, yields pre-revision mean ratings of 1.76--1.98
out of 2 across five dimensions. Identified issues were corrected, and the
reported experiments use the revised version
(Appendix~\ref{app:human-evaluation}).
The final corpus contains 809,170 files across 12 source systems, including
14,135 augmentation files, and totals 1.213 billion tokens in its exported
serialization. Figure~\ref{fig:corpus-statistics} summarizes corpus composition;
Appendix~\ref{app:quality} provides detailed statistics and counting conventions.

\section{Experiments}
\label{sec:experiments}

We evaluate evidence retrieval and reasoning in an evolving company environment.

\noindent\textbf{Experimental setup.}
\label{sec:experiment-setup}
We evaluate seven systems on all 966 questions over 809,170 exported files.
The release partitions these questions into 580 Open and 386 Blind questions;
Appendix~\ref{app:experiment-protocol} also reports results for each partition.
BM25~\citep{robertson2009probabilistic}, Dense, Hybrid, and Hybrid + Reranker
retrieve evidence for a shared GPT-6.1-sol reader.
Dense uses Qwen3-Embedding-4B; Hybrid combines lexical and dense rankings through
reciprocal rank fusion~\citep{cormack2009reciprocal}, and reranking uses
Qwen3-Reranker-4B~\citep{zhang2025qwen3}. The Bash Agent adapts
EnterpriseRAG-Bench's shell-based retrieval~\citep{sun2026enterpriserag}, using
GPT-5.6-terra to select evidence for the same reader. Claude Sonnet 5~\citep{todo69}
and GPT-6.1-sol serve as end-to-end agents that search, read, and answer.
GPT models use medium reasoning effort; Claude uses its provider-default
setting. Systems access exported artifacts without construction plans or
reference annotations. Appendix~\ref{app:experiment-protocol} provides
configurations, access protocols, and budgets.

\noindent\textbf{Evaluation.}
We measure answer quality and evidence retrieval separately. Correctness is a
binary judgment of whether an answer satisfies the question's essential
requirements without conflicting with the reference. Completeness measures
coverage of reference-answer subfacts; Combined Score averages their
per-question products. GPT-6.1-sol evaluates correctness and subfact coverage
with medium reasoning effort. Recall@20 measures the largest
recovered fraction of an annotated sufficient file set within the final selection
of up to 20 files. Questions receive equal weight. Metric definitions, scoring
prompts, and paired bootstrap intervals appear in
Appendices~\ref{app:experiment-metrics}, \ref{app:judge-prompts},
and~\ref{app:paired-comparisons}.

\noindent\textbf{Overall performance.}
\label{sec:main-results}
Table~\ref{tab:main-results} compares answer quality and evidence recovery on
the full corpus. Hybrid improves over BM25 by 5.03 Combined Score points,
and reranking improves Hybrid by a further 11.79 points. With the reader held
fixed, selecting applicable evidence from the retrieved candidates yields a
larger gain than combining the initial lexical and dense rankings.

\begin{table}[htbp]
\centering\small
\setlength{\tabcolsep}{4pt}
\caption{Full-corpus results on 966 questions. Corr.: correctness; Comp.: subfact completeness; Score: mean per-question product. Recall uses final selected files. All values are percentages. The separate gold-evidence protocol is in Appendix~\ref{app:experiment-protocol}.}
\label{tab:main-results}
\begin{tabularx}{\linewidth}{@{}Xrrrr@{}}
\toprule
System & Corr. & Comp. & Score & Recall@20 \\
\midrule
BM25 + reader & 21.53 & 35.25 & 20.46 & 40.49 \\
Dense + reader & 19.36 & 31.63 & 18.43 & 27.74 \\
Hybrid + reader & 26.50 & 39.50 & 25.49 & 41.76 \\
Hybrid + Reranker + reader & 38.72 & 52.06 & 37.28 & 51.99 \\
Bash Agent + reader & 47.10 & 58.19 & 45.85 & 48.20 \\
Claude Sonnet 5 agent & 35.40 & 43.36 & 33.58 & 46.74 \\
GPT-6.1-sol agent & 45.13 & 54.57 & 43.60 & 51.23 \\
Gold-evidence reference & 97.00 & 98.62 & 96.17 & -- \\
\bottomrule
\end{tabularx}
\end{table}

Iterative search provides a second route to stronger performance. The Bash
Agent achieves the highest overall score, 45.85, followed by the GPT-6.1-sol
agent at 43.60. Sol exceeds Hybrid + Reranker by 6.33 points, while Claude
Sonnet 5 scores 33.58, below Hybrid + Reranker. The advantage therefore depends
on the evaluated agent configuration. Across all seven systems, the highest
answer completeness is 58.19\%, leaving a substantial gap in answer coverage.
The following analyses examine performance by question requirement and by the
evidence encountered during answering.

\noindent\textbf{Question requirements.}
\label{sec:question-requirements}
The overall ranking conceals a pronounced difference between question families
(Table~\ref{tab:groups-task_type}). Sol outperforms Hybrid + Reranker on
multi-hop questions, scoring 45.13 versus 35.31, but trails it on synthesis
questions, scoring 29.55 versus 43.97. Synthesis completeness follows the same
pattern: 62.19\% for Sol versus 79.99\% for Hybrid + Reranker. The two families
test different information needs: multi-hop questions use an intermediate
finding to identify subsequent evidence, whereas synthesis questions require
coverage of complementary information within a specified scope. An overall
advantage on this predominantly multi-hop benchmark does not imply stronger
performance on both requirements.

\begin{table}[htbp]
\centering\small
\setlength{\tabcolsep}{3.5pt}
\caption{Combined Score (percent) by question family on the 966 main questions. Grouping uses recorded evidence requirements. Rerank denotes Hybrid + Reranker.}
\label{tab:groups-task_type}
\begin{tabularx}{\linewidth}{@{}Xrrrrrrrr@{}}
\toprule
Question family & N & BM25 & Dense & Hybrid & Rerank & Bash & Sol & Claude \\
\midrule
Multi-hop & 802 & 19.23 & 14.80 & 21.54 & 35.31 & 44.93 & 45.13 & 35.13 \\
Synthesis & 143 & 22.67 & 37.96 & 43.32 & 43.97 & 46.57 & 29.55 & 22.50 \\
Single-file & 21 & 52.38 & 23.81 & 54.76 & 66.67 & 76.19 & 80.95 & 50.00 \\
\bottomrule
\end{tabularx}
\end{table}

Appendix~\ref{app:qd-family} examines this ordering within shared business-content
labels and under a long-answer restriction.

\begin{figure}[htbp]
\centering
\includegraphics[width=\linewidth]{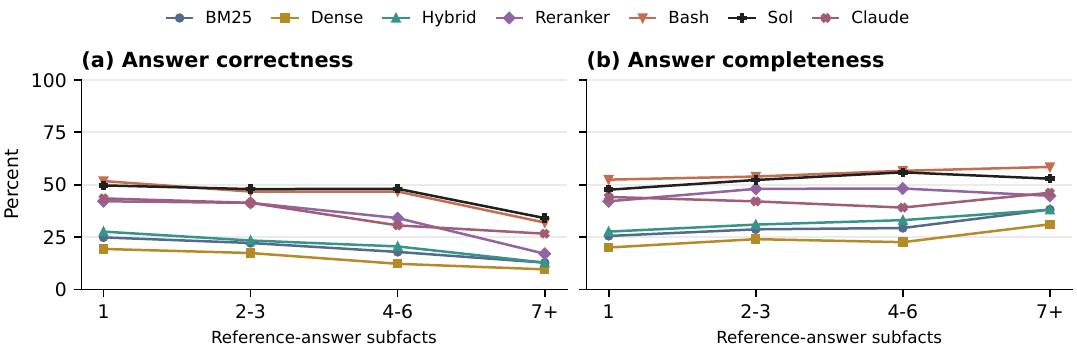}
\caption{Answer correctness and completeness by reference-answer subfact count
within 802 multi-hop questions. The four groups contain 145, 334, 229, and
94 questions. Both panels use the same systems and 0--100 scale; lines connect
different question groups. Reranker denotes Hybrid + Reranker.}
\label{fig:answer-load}
\end{figure}

We next examine how performance varies with the amount of information an
answer must cover. Figure~\ref{fig:answer-load} groups the 802 multi-hop
questions by reference-answer subfact count. Sol's correctness is 49.66\% for
single-subfact answers and 34.04\% for answers with at least seven subfacts;
completeness is 47.59\% and 52.85\%, respectively. Hybrid + Reranker's
correctness falls from 42.07\% to 17.02\%, while completeness changes from
42.07\% to 44.68\%. The intermediate groups show that these trends need not
be monotonic.

\FloatBarrier

Richer answers can retain substantial factual coverage without satisfying
the question as a whole. These are comparisons across questions. After adjusting
for evidence counts and question length, Sol's completeness has a positive
association with subfact count, while its correctness association is less clear
(Appendix~\ref{app:qd-answer-size}). The two measures distinguish partial
coverage from overall correctness; Combined Score reflects both.

Time can also connect successive evidence-selection steps. In 151 multi-hop
questions, a time value recovered at one step identifies the applicable
activity or evidence at a later step. Sol scores 32.25 on these questions,
compared with 48.12 on the other 651 multi-hop questions. The groups also
differ in evidence requirements, so this is a descriptive association.
Appendix~\ref{app:qd-time} reports covariate-adjusted associations and
multiple-comparison correction across connection types.
Time-based selection complements the update-following case below.

\noindent\textbf{Evidence acquisition and use.}
\label{sec:evidence-analysis}
The execution traces expose concrete gaps between locating and using evidence.
In a responsibility-synthesis question, Hybrid + Reranker supplied evidence
for two of the three requested people, but omitted the document detailing
Liam's scope-decision duties. Its answer missed his criteria, exclusions, and
deferral rationale. Sol read all three documents and answered completely.

A payment-capacity question asks what specialist-capacity risk remained at
the end of a deployment review and how its impact was handled. Sol read the
January 23 and February 21, 2026 discussions, but missed the February 6 update
recording protected but limited allocations for two Tier 1 dependencies and
their intervention owners. Its answer correctly described the broader capacity
risk and adjustments for non-Tier 1 deployments, while omitting the bounded
Tier 1 allocations (Appendix~\ref{app:case-time}). Locating the activity and
some later updates had not yielded complete coverage of its final state.

A different failure occurs when the applicable content is already visible.
For a partner-quality question, Hybrid + Reranker supplied the target-project
link and its finding without truncation. The reader nevertheless selected a
similar finding from another workstream. This case separates wrong-scope
interpretation from missing evidence. Together, the cases show how reading
the relevant details, following later updates, and maintaining project
relationships affect answer quality. Appendix~\ref{app:case-studies} provides
all six verified cases; Appendices~\ref{app:experiment-diagnostics}
and~\ref{app:question-dimensions} report path-level diagnostics and performance
by evidence requirements, time, and business scope.

\begin{figure}[t]
\centering
\includegraphics[width=\linewidth]{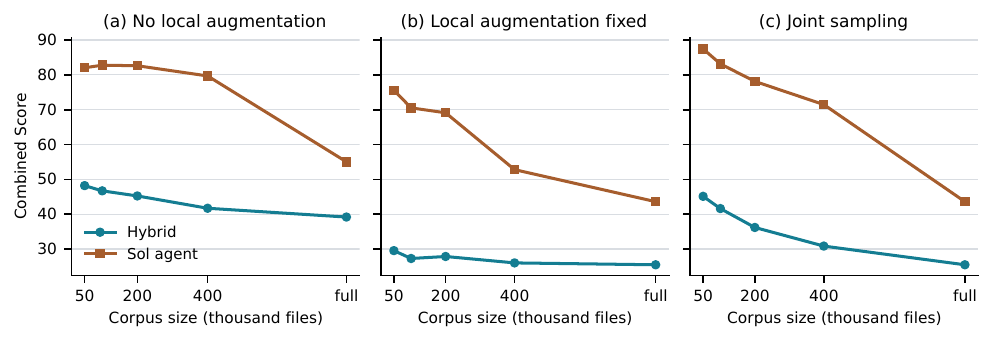}
\caption{Background scale and local evidence competition on the same 966
questions. Supporting files remain protected under all three sampling policies.
The full endpoints contain 795,044 files in (a) and 809,170 in (b--c).
Appendix~\ref{app:scale-protocol} reports all 52 conditions, four metrics,
and the shared evaluation protocol.}
\label{fig:scale-summary}
\end{figure}

\noindent\textbf{Corpus scale and local refinement.}
\label{sec:scale-analysis}
Our construction combines a broad company background with finer elaboration
around evaluated business situations. To examine their contributions, we keep
the questions and annotated supporting files fixed while varying the remaining
corpus under three policies: removing unprotected augmentation and sampling
the background, retaining all augmentation while sampling the background, and
sampling both together. Nine augmentation-origin files belong to the
protected set and remain in every condition. Figure~\ref{fig:scale-summary}
shows how the resulting search environments affect performance.

Expanding the background reduces performance even after unprotected
augmentation is removed. Between 50k files and the full background corpus,
Hybrid's score declines from 48.21 to 39.19 and Sol's from 82.03 to 55.04.
For Sol, Recall@20 also falls from 78.09\% to 57.03\%, while completeness
falls from 87.98\% to 63.98\%. Supporting files remain available, so the
comparison changes the surrounding search environment rather than removing
the evidence needed to answer. The endpoint losses occur alongside local
reversals in the curves; Appendix~\ref{app:scale-protocol} supplies the
sampling protocol and all intermediate measurements.

The two augmented policies distinguish a fixed local candidate set from one
that grows with the corpus. At 50k files, Hybrid scores 29.55 when all
augmentation is retained and 45.13 under joint sampling; at 400k, the scores
are 26.03 and 30.86. Fixed augmentation exposes systems to the full set of
local alternatives from the smallest size, whereas joint sampling increases
both background and augmentation. At equal total file counts, the comparison
therefore changes the mix of background and close alternatives.
Removing unprotected augmentation improves all four tested systems in the
full-corpus ablation, confirming local refinement's contribution.

Under joint sampling, the changes also extend to evidence and answer
coverage: Sol's Recall@20 falls from 80.08\% at 50k files to 51.23\% at full
scale, and completeness from 92.46\% to 54.57\%. The three policies thus
provide complementary views of the constructed environment: wider company
background, a fixed set of local competitors, and their joint expansion.
The full metric curves and augmentation ablations appear in
Appendix~\ref{app:scale-protocol}.

\begin{wrapfigure}{r}{0.48\textwidth}
\centering
\includegraphics[width=\linewidth]{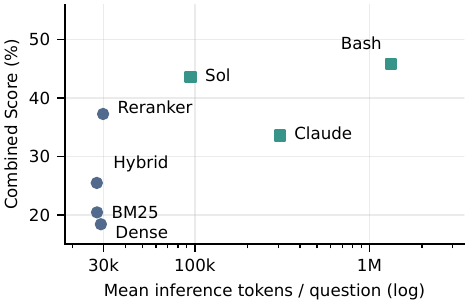}
\caption{Answer quality versus inference tokens for seven systems.
Tokens include repeated and cached input where reported.}
\label{fig:resource-tradeoff}
\end{wrapfigure}
\noindent\textbf{Computational cost.}
Figure~\ref{fig:resource-tradeoff} relates answer quality to inference cost.
Sol uses 94,558 input-plus-output tokens per question, about three times
Hybrid + Reranker's 29,825, for a 6.33-point score gain. Bash uses
1,326,442 tokens and achieves a 2.24-point higher score than Sol. It averages
20.5 model calls and 32.7 tool calls, versus 8.8 and 16.5 for Sol. The results
connect each system's performance to its search and context-management costs.

Median recorded duration is 499.7 seconds for Bash's retrieval and reader,
and 331.5 seconds for Sol's exploration and answering. Pipeline timing covers
only the reader, so we retain separate timing boundaries rather than combining
them into an end-to-end latency ranking. Appendix~\ref{app:resource-use}
reports usage and latency distributions for all seven systems, along with
reader truncation for retrieval pipelines. Judging and offline corpus construction,
embedding, and indexing are excluded.

\noindent\textbf{Reader and judge sensitivity.}
\label{sec:resource-sensitivity}
To distinguish answer generation from scoring effects, we cross GPT-6.1-sol
and Claude Sonnet 5 readers and judges on saved Hybrid + Reranker inputs.
Evidence is identical for the readers, and each judge comparison uses the
same saved answers. Table~\ref{tab:reader-judge-paired-main} summarizes the
paired comparisons, whose sample sizes reflect available answers and judgments.

\begin{table}[htbp]
\centering\small
\setlength{\tabcolsep}{4pt}
\caption{Fixed-evidence reader/judge comparisons. Differences are Claude minus
GPT in Combined Score, with paired 95\% bootstrap intervals. Each row fixes the
other component and question subset.}
\label{tab:reader-judge-paired-main}
\begin{tabularx}{\linewidth}{@{}XXrr@{}}
\toprule
Changed component & Fixed component & Paired $N$ & Score difference [95\% CI] \\
\midrule
Judge & GPT reader answers & 918 & $+2.76\;[+1.15,\,+4.35]$ \\
Judge & Claude reader answers & 867 & $+4.14\;[+2.63,\,+5.69]$ \\
Reader & GPT judge & 875 & $-5.95\;[-8.08,\,-3.83]$ \\
\bottomrule
\end{tabularx}
\end{table}

Replacing the GPT judge with Claude changes scores by $+2.76$ points on GPT
answers and $+4.14$ points on Claude answers. Binary correctness agreement is
91.29\% and 92.39\%, respectively. With GPT judging 875 paired reader
answers, the GPT reader scores 38.41 and Claude scores 32.46. Thus answer
generation remains a source of variation after retrieval is fixed, while judge
choice also affects the reported score.
Appendix~\ref{app:reader-judge} details the fixed-evidence protocol, paired
subsets, refusals, and unscored outcomes.

\FloatBarrier
\section{Conclusion}
\label{sec:conclusion}

We introduced EnterpriseSaga, a billion-token benchmark for evidence retrieval
and reasoning within a shared, evolving synthetic company. Its coarse-to-fine
framework connects company-wide activities to cross-system artifacts and
enriches local business contexts around grounded questions. Across seven systems,
experiments reveal distinct strengths in tracing relationships and synthesizing
information, alongside performance losses as the company background expands.
Execution traces show how missed updates, incomplete reading, and confusion
between business scopes lead to incorrect or incomplete answers. Together,
these findings highlight the challenge of connecting evidence to the activities
and conditions under which it applies. EnterpriseSaga provides a structured
testbed for developing and evaluating methods that address this challenge at
enterprise scale.

\section*{AI Use Disclosure}

We used large language models for dataset construction and experimental
evaluation, and AI tools for language polishing of the manuscript.

\bibliographystyle{iclr2027_conference}
\bibliography{iclr2027_conference}

\clearpage
\appendix
\hypersetup{hidelinks}
\setcounter{table}{0}
\renewcommand{\thetable}{A\arabic{table}}
\renewcommand{\theHtable}{appendix.\arabic{table}}
\setcounter{figure}{0}
\renewcommand{\thefigure}{A\arabic{figure}}
\renewcommand{\theHfigure}{appendix.\arabic{figure}}
\section{Corpus Construction Details}
\label{app:construction}

The construction proceeds from shared company context to project and operational
activities, then to source-specific artifacts. We first describe the organization,
identities, and dated changes that constrain generation. The following sections
trace the project and operational planning paths, their checks, and the artifact
plans that connect activities to published evidence. Counts distinguish planning
objects from physical exported files throughout.

\noindent\textbf{Construction models.}
Across the corpus-construction stages described in this appendix, all batch
generation uses GPT-5.6-luna and all model-based review uses GPT-5.6-sol with
medium reasoning effort~\citep{todo68}. This assignment covers company-context generation,
project and operational planning, and source-specific artifact generation and
their model-based checks. Human review and programmatic validation are described
separately at the relevant stages. QA construction configurations are reported
in Appendix~\ref{app:qa}.

\subsection{Company Context Modeling}
\label{app:foundations}

\noindent\textbf{Company profile and initial state.}
Clearpath is a fictional B2B SaaS company whose business profile is summarized in
Table~\ref{tab:company-profile}. Its sector, initial scale of approximately 1,000
employees, and 18-month horizon were specified through human guidance and
elaborated through iterative human--LLM collaboration. The overview defines the
company's business and organization; a separate baseline dated January 1, 2026
records existing capabilities and operational gaps
(Table~\ref{tab:initial-capabilities}) that inform subsequent planning.

\begin{table}[htbp]
    \centering
    \caption{Company profile and business scope. All attributes describe the
    fictional company used for corpus construction.}
    \label{tab:company-profile}
    \small
    \renewcommand{\arraystretch}{1.12}
    \begin{tabularx}{\linewidth}{@{}p{0.22\linewidth}X@{}}
        \toprule
        Attribute & Specification \\
        \midrule
        Company & Clearpath, a B2B SaaS company \\
        Stage and location & Founded in 2015; late-stage private software company
        headquartered in San Francisco \\
        Core business & Customer-support and service-operations software \\
        Product scope & Shared inbox and ticketing; live chat; knowledge management;
        workflow automation; AI assistance; reporting and analytics \\
        Customer segments & Mid-market and enterprise customers in SaaS,
        ecommerce, fintech, subscription businesses, and digital platforms \\
        Revenue model & Subscriptions, seat- and usage-based charges, premium
        add-ons, implementation services, and enterprise support \\
        Simulation horizon & January 1, 2026--June 30, 2027 (18 months) \\
        Initial organization & 1,000 employees; 17 departments; 42 organizational
        groups; 91 named teams \\
        Strategic initiatives & AI workflows; enterprise readiness; platform
        modernization; commercial expansion; implementation efficiency;
        customer health and retention \\
        \bottomrule
    \end{tabularx}
\end{table}

\FloatBarrier
\begin{table}[htbp]
    \centering
    \caption{Selected capabilities and limitations in the January 1, 2026
    initial-state specification.}
    \label{tab:initial-capabilities}
    \small
    \renewcommand{\arraystretch}{1.15}
    \begin{tabularx}{\linewidth}{@{}>{\raggedright\arraybackslash}p{0.19\linewidth}>{\raggedright\arraybackslash}X>{\raggedright\arraybackslash}X@{}}
        \toprule
        Area & Existing capabilities & Initial limitations \\
        \midrule
        Core support & Shared inbox, ticketing, live chat, routing, and agent
        case handling & Fragmented cross-channel context and inconsistent
        ticket/conversation lifecycles \\
        Automation and AI & Rule-based workflows, suggested replies,
        summarization, and recommendations & Limited execution observability;
        uneven context grounding and incomplete feedback and policy controls \\
        Enterprise trust & SSO/SAML, SCIM, roles, permissions, and audit
        capabilities & Provisioning reliability, granular access control,
        regional controls, and assurance evidence remain incomplete \\
        Integration & Connections to CRM, billing, order, and product systems &
        Inconsistent data contracts and mappings; teams duplicate data-access
        work without a shared context platform \\
        Commercial operations & Subscriptions, premium add-ons, enterprise
        sales, and expansion motions & Metering, entitlements, value proof,
        and commercial rollout readiness are insufficiently coordinated \\
        Implementation and retention & Implementation services, migration,
        partner delivery, customer success, renewals, and support & Manual
        deployment work, inconsistent handoffs, fragmented health signals,
        and late risk detection \\
        \bottomrule
    \end{tabularx}
\end{table}

\noindent\textbf{Strategic direction.}
The roadmap translates the initial conditions into six initiatives, each with
an owner, priority, scope, quarterly milestones, and dependencies.
Cross-initiative responsibilities and dependencies are summarized
in Table~\ref{tab:initiative-boundaries} in Appendix~\ref{app:projects}, alongside
the project-planning details.

\noindent\textbf{Organizational composition.}
Table~\ref{tab:organization} reports the initial organization and department-level
workforce changes. The directory contains 17 departments, 42 organizational
groups, and 91 named teams. Engineering is the largest department; customer
success, support, and professional services provide distinct adoption, service,
and implementation functions. Each employee record includes an identifier,
display name, email, title, department, group, team, start date, reporting
manager where applicable, and a short biography. Leadership and individual
functions contribute to department headcounts alongside named teams.
The 1,000 initial records have unique employee identifiers and 995
distinct display names. Employee identifiers serve as stable keys for
construction-stage joins.

\begin{table}[htbp]
\centering\small
\caption{Department-level workforce over the 18-month horizon. Teams are initial named teams; leadership and individual functions are included in headcounts. Final equals initial plus hires minus departures; employees on leave remain included.}
\label{tab:organization}
\begin{tabularx}{\linewidth}{@{}Xrrrrr@{}}
\toprule
Department & Initial & Teams & Hires & Departures & Final \\
\midrule
Engineering & 270 & 12 & 65 & 38 & 297 \\
Sales & 175 & 9 & 50 & 42 & 183 \\
Customer Success & 96 & 6 & 24 & 17 & 103 \\
Support & 88 & 7 & 25 & 20 & 93 \\
Marketing & 68 & 9 & 15 & 11 & 72 \\
Professional Services & 68 & 7 & 17 & 12 & 73 \\
Product Management & 42 & 7 & 10 & 5 & 47 \\
Data \& AI & 36 & 5 & 12 & 4 & 44 \\
Security \& IT & 30 & 6 & 7 & 3 & 34 \\
Finance & 24 & 4 & 4 & 2 & 26 \\
Design & 22 & 5 & 5 & 2 & 25 \\
People / HR & 22 & 4 & 4 & 2 & 24 \\
Revenue Operations & 15 & 4 & 4 & 2 & 17 \\
Legal \& Compliance & 14 & 3 & 2 & 1 & 15 \\
Executive & 12 & 0 & 1 & 1 & 12 \\
Business Operations & 10 & 2 & 3 & 1 & 12 \\
Partnerships & 8 & 1 & 2 & 1 & 9 \\
Total & 1,000 & 91 & 250 & 164 & 1,086 \\
\bottomrule
\end{tabularx}
\end{table}

\begin{figure}[htbp]
\centering
\includegraphics[width=\linewidth]{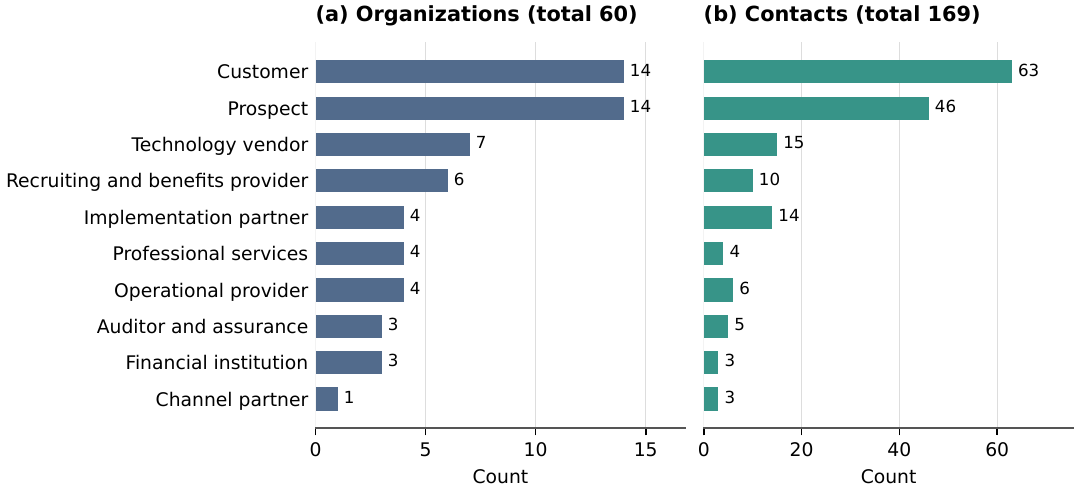}
\caption{External-entity registries: 60 organizations and 169 associated contacts. Bar labels give exact counts; organization identifiers link contacts to organizations.}
\label{fig:external-entities}
\end{figure}

\noindent\textbf{External entities.}
Figure~\ref{fig:external-entities} summarizes 60 registered external organizations
and 169 associated contacts. The registry includes customers and prospects as
well as implementation partners, technology vendors, auditors, financial
institutions, and other service providers. Organization records describe business
category, industry, and geographic scope; contact records specify individual
roles and organizational affiliations. For example, the customer organization
LatticePay is represented by contacts in customer operations, security
architecture, privacy, and support technology. These registries provide shared
external identities for generation.

\noindent\textbf{Organizational evolution.}
Workforce generation separates aggregate capacity planning from individual
transitions. An LLM-based stage develops a department-by-quarter workforce plan
under fixed department-level staffing targets. The resulting plan specifies
movement counts by department and quarter. Programmatic expansion then uses the
workforce plan and company-event requirements to assign employees to dated
personnel events. Quarterly timing may be rephased while preserving department
and company totals over the horizon. Each event records an employee identifier,
type, effective date, previous and updated states, and a reason; selected events
also record company-event references, project impacts, onboarding ramps, or
handoff requirements.

\begin{figure}[htbp]
\centering
\includegraphics[width=\linewidth]{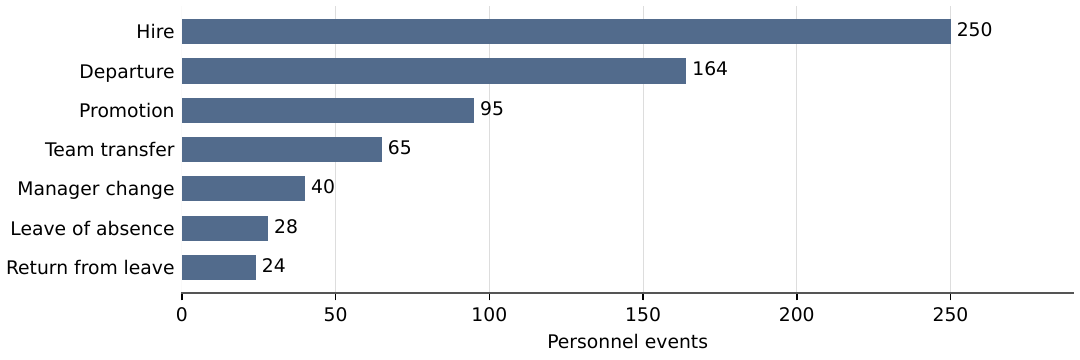}
\caption{The 666 personnel events affecting 642 employees. Transfers remain within departments; standalone manager changes exclude reporting changes already caused by promotion or transfer. Leave starts and returns are events, not endpoint headcounts.}
\label{fig:personnel-types}
\end{figure}

The registry contains 666 events affecting 642 distinct employees
(Figure~\ref{fig:personnel-types}). Across the full period, 250 hires extend the
initial 1,000 identities to 1,250, while 164 departures leave 1,086 employees at
the horizon end. Team transfers occur within departments, and employees on leave
remain included in headcount. Four leave spells remain open at the end of the
horizon. These counts distinguish identities observed over time, endpoint
headcount, and event occurrences.

The company-event layer couples selected personnel changes to the evolving
project portfolio. Its 22 dated events are planned after the initial portfolio
and can revise project scope, schedules, or workforce requirements. The full
company narrative and these project consequences are reserved for
Appendix~\ref{app:projects}. A linked leadership transition illustrates these constraints: President and COO
Daniel Park (\texttt{emp-0002}) departs on December 18, 2026; Elena Harris
(\texttt{emp-1245}) joins as COO on January 23, 2027 and reports to the CEO.
On the same date, VP of Business Operations Layla Hassan (\texttt{emp-0991})
changes reporting manager from Park to Harris. Employment, role, leave, and
ramp-up dates supply constraints for subsequent participant assignments;
complete project staffing is handled in the project-planning stages.

\noindent\textbf{Workforce-planning prompt.}
The box below reproduces selected constraints from the Step 11.1 template,
conditioned on department targets, an organization summary, and the company
overview. The caller validates department coverage, staffing totals, and
quarterly hire/departure sums before accepting the plan.

\begingroup
\setlength{\FrameSep}{6pt}
\begin{framed}
\small\raggedright
\textbf{Selected prompt excerpts: workforce movement planning}\par\medskip
Use the locked department baseline and hire/departure targets supplied below. The
company ends with 1,086 employees: 1,000 + 250 hires - 164 departures. Allocate the
locked company totals of 95 promotions, 65 within-department team transfers, 40
standalone manager/reporting-line changes, 28 extended leaves, and 24 returns across
departments plausibly. A return count may not exceed leave starts in its department.
\par\medskip
Top-level keys: \texttt{metadata}, \texttt{quarters}, \texttt{departments},
\texttt{company\_totals}, and \texttt{planning\_principles}. Each department record
must contain \texttt{department}, \texttt{baseline\_headcount}, \texttt{hires},
\texttt{departures}, \texttt{ending\_headcount}, \texttt{promotions},
\texttt{team\_transfers}, \texttt{manager\_changes}, \texttt{leave\_starts},
\texttt{leave\_returns}, \texttt{quarterly\_hires}, \texttt{quarterly\_departures},
and \texttt{rationale}. Quarterly mappings must cover exactly 2026-Q1 through
2027-Q2 and sum to their department totals.
\par\medskip
Explain that project-critical people will be resolved after company events, while
routine changes remain realistic background operations.
\par\medskip
\normalfont\footnotesize
Source: \path{src/prompts/company_story_universe.py},
\texttt{STEP11\_WORKFORCE\_SYSTEM\_PROMPT}. Selected passages from the current code
template, with original wording and formatting adapted for print.
Input placeholders: \texttt{\{locked\_department\_targets\}},
\texttt{\{organization\_summary\}}, \texttt{\{company\_overview\}}.
\end{framed}
\endgroup

\noindent\textbf{Provenance and oversight.}
The inventories summarize the company specifications, identity registries, and dated
personnel events retained during construction.
Human review covers high-level business and organizational specifications,
personnel distribution, and planned workforce changes. Programmatic checks cover
staffing arithmetic, event counts,
identifiers, employment windows, and manager references. Communication styles
and source-specific record conventions belong to Appendix~\ref{app:records}.

\subsection{Project Planning and Narratives}
\label{app:projects}

\subsubsection{Planning Hierarchy and Expansion}
\label{app:projects-hierarchy}

Project planning translates the company roadmap into a bounded portfolio. The initial portfolio contains 79 projects referencing 18 programs and 57 workstreams. Each project identifies its primary program, parent workstream, objective, planned dates, and participating teams. For example, \emph{AI Quality Taxonomy and Feedback Instrumentation} (\path{proj-001}) references \path{prog-001} and \path{ws-001}. Strategic responsibility boundaries are summarized in Table~\ref{tab:initiative-boundaries}.

\noindent\textbf{Strategic responsibility boundaries.}
Table~\ref{tab:initiative-boundaries} records the scope divisions used for project
planning. The Customer Context and Integration Platform belongs to Initiative 3
and provides shared capabilities for several initiatives.
Initiative 5 owns implementation through stable go-live and severe escalation
recovery; Initiative 6 owns normal post-go-live health and retention. Initiative 4
consumes the resulting health signals for commercial planning.

\begin{table}[htbp]
    \centering
    \caption{Strategic initiative scopes and responsibility boundaries,
    summarized from the company roadmap. Initiative names are shortened.}
    \label{tab:initiative-boundaries}
    \small
    \renewcommand{\arraystretch}{1.15}
    \begin{tabularx}{\linewidth}{@{}>{\raggedright\arraybackslash}p{0.24\linewidth}>{\raggedright\arraybackslash}X>{\raggedright\arraybackslash}X@{}}
        \toprule
        Initiative & Main responsibility & Boundary or dependency \\
        \midrule
        1. AI workflows & AI behavior, evaluation, feedback, and governed
        assistance & Consumes shared context and execution foundations from
        Initiative 3 \\
        2. Enterprise readiness & Identity, administration, security,
        compliance, and assurance & Coordinates security and compliance
        requirements for AI policy controls \\
        3. Core platform & Core workflows, reliability, analytics, scale,
        and shared integration foundations & Provides reusable capabilities
        to multiple initiatives \\
        4. Commercial expansion & Packaging, sales motions, expansion,
        and forecasting & Consumes adoption and health signals; depends on
        product and deployment readiness \\
        5. Implementation and recovery & Deployment through stable go-live;
        severe strategic escalation recovery & Hands normal post-go-live
        lifecycle management to Initiative 6 \\
        6. Customer health and retention & Health signals, adoption,
        retention actions, and quality feedback & Relevant product and
        engineering teams retain ownership of product fixes \\
        \bottomrule
    \end{tabularx}
\end{table}


Company-level events introduce five additional projects. The resulting portfolio is decomposed into subprojects and elaborated into stories, episodes, and occurrences. Table~\ref{tab:project-planning-inventory} reports counts from the retained planning outputs, before downstream record planning and generation.

\begin{table}[htbp]
    \centering
    \caption{Project-planning inventory.}
    \label{tab:project-planning-inventory}
    \small
    \renewcommand{\arraystretch}{1.12}
    \begin{tabularx}{\linewidth}{@{}>{\raggedright\arraybackslash}p{0.29\linewidth}r>{\raggedright\arraybackslash}X@{}}
        \toprule
        Planning unit & Count & Counting boundary \\
        \midrule
        Programs & 18 & Distinct identifiers referenced by initial projects \\
        Workstreams & 57 & Distinct identifiers referenced by initial projects \\
        Initial projects & 79 & Portfolio before company-event planning \\
        Company-level events & 22 & Shared developments with project-specific consequences \\
        Event-triggered projects & 5 & Additional projects linked to originating events \\
        Total projects & 84 & 82 completed; 2 in progress at the horizon end \\
        Subprojects & 321 & Bounded execution units within parent projects \\
        Project episodes & 2,580 & Narrative units generated from subproject stories \\
        Project occurrences & 10,309 & Events in the retained occurrence sequences \\
        \bottomrule
    \end{tabularx}
\end{table}

Projects contain three to six subprojects, whose execution windows may overlap within an active parent-project window. Subproject stories produce seven to ten episodes each, with eight episodes in 300 of 321 cases. Episodes contain three to five occurrences, with four in 2,565 of 2,580 cases.


\subsubsection{Company Evolution and Cross-Project Relationships}
\label{app:projects-evolution}

LLM-based company-event planning specifies developments affecting the initial portfolio, using the company context and workforce plan. The event registry records dates, causes, affected projects, and project-specific consequences. Updated project-status records retain scope, schedule, and ownership changes, while the company story connects these developments into a shared narrative.

Project-status records distinguish ongoing execution, completed work, and explicit reopening. Later events may consume completed outputs, extend active work, reopen an existing project, or initiate a new project. Table~\ref{tab:company-event-consequences} illustrates these transitions and includes all five event-triggered projects.

\begin{table}[htbp]
    \centering
    \caption{Selected company events and recorded project consequences. Descriptions are condensed from the event registry.}
    \label{tab:company-event-consequences}
    \small
    \renewcommand{\arraystretch}{1.12}
    \begin{tabularx}{\linewidth}{@{}>{\raggedright\arraybackslash}p{0.24\linewidth}>{\raggedright\arraybackslash}X>{\raggedright\arraybackslash}p{0.29\linewidth}@{}}
        \toprule
        Event and date & Consequence for existing work & New project \\
        \midrule
        \path{evt-007}, 2026-07-19: Assurance readiness finding & Completed audit-event interfaces support continuous evidence collection; the source project remains closed. & \path{proj-080}: Continuous Control Evidence Automation \\
        \path{evt-009}, 2026-09-14: Lifecycle migration regression & Two migration/intake targets move from October 31 to November 30; affected rollout paths are gated. & - \\
        \path{evt-010}, 2026-10-22: Automation storm & Runtime safeguards take priority; an orchestration-pattern delivery target moves from January 31 to March 31, 2027. & \path{proj-081}: High-Volume Automation Safeguards and Kill Switches \\
        \path{evt-015}, 2027-01-30: Regulated AI customer commitment & Existing control and assurance capabilities support a separate validation effort. & \path{proj-082}: Regulated AI Deployment Validation Pack \\
        \path{evt-017}, 2027-03-09: Multilingual continuity failure & Completed assistance and continuity projects remain closed; recovery receives separate ownership. & \path{proj-083}: Multilingual Conversation Continuity Recovery \\
        \path{evt-018}, 2027-03-31: Usage reconciliation defects & Billing-reconciliation completion moves from March 31 to May 15; the bundle-design project retains its completed status. & - \\
        \path{evt-019}, 2027-04-15: Health-model bias and drift & An existing calibration project is reopened for correction, alongside new monitoring work. & \path{proj-084}: Health Signal Drift Monitoring and Governance \\
        \bottomrule
    \end{tabularx}
\end{table}

A relationship index supplements the hierarchy with 802 relation records: 84 parent-child sequences, 237 subproject handoffs, 22 shared company events, 32 shared personnel events, 392 shared employee assignments, eight shared external organizations, and 27 shared external actors. Each record groups the projects and subprojects connected through a particular sequence, handoff, event, or participant.

Episode generation receives required relationships and contextual associations. Required relationships specify connections to represent in the relevant sequences. Contextual associations identify shared participants or entities that inform local interactions. Explicit dependencies, event effects, and handoff records establish the causal links used during generation.


\subsubsection{Narrative Elaboration and Construction Controls}
\label{app:projects-elaboration}

Programmatic story scaffolds establish project boundaries, participants, event effects, and handoffs. LLM-generated material packs supply local detail through concrete work objects, focused narrative threads, candidate state sequences, triggers, and open questions. Episode generation develops these possibilities into connected sequences under the source stories' constraints.

Staffing uses role-dependent allocation caps, concurrent-assignment limits, and effective-dated availability. Eligible intervals account for employment, leave, team membership, and recorded onboarding ramps. Subproject staffing separates execution responsibilities from business review or approval. Staffing exceptions record cases requiring alternative coverage. Numerical allocation settings are specified in the staffing implementation.

Generation prompts specify scope and temporal constraints, including the dates when deliverables become available or complete. Programmatic checks test structural and temporal properties of the planning outputs. Model-based generation review assesses their consistency with the supplied context. Table~\ref{tab:narrative-construction-controls} summarizes the generation mechanisms and checks.

\begin{table}[htbp]
    \centering
    \caption{Narrative construction mechanisms and checks.}
    \label{tab:narrative-construction-controls}
    \small
    \renewcommand{\arraystretch}{1.12}
    \begin{tabularx}{\linewidth}{@{}>{\raggedright\arraybackslash}p{0.24\linewidth}>{\raggedright\arraybackslash}X>{\raggedright\arraybackslash}p{0.29\linewidth}@{}}
        \toprule
        Component & Construction mechanism & Checks and review targets \\
        \midrule
        Subprojects and story scaffolds & Programmatic decomposition and assembly from project states, events, staffing, and handoffs & Structural checks on parent lifecycle containment, references, and deliverable coverage \\
        Local narrative material & LLM generation conditioned on authoritative stories & Model-based review of factual support, outcome timing, and scope alignment \\
        Episode sequences & LLM generation with adjacent-subproject and relationship context & Structural checks on dates and references; model-based review of continuity and evidence and outcome boundaries \\
        Occurrence sequences & Programmatic expansion of episode actions into dated events and linked states & Date-window and participant-validity checks; retention of source references \\
        \bottomrule
    \end{tabularx}
\end{table}

Occurrences preserve links to source episodes and preceding developments. The retained output includes 34 lineage-only episode sequences, counted in Table~\ref{tab:project-planning-inventory}, that document downstream references to completed work. Their activity-type field distinguishes these sequences from active project execution.


\subsubsection{Worked Example: Shared Event, Local Execution, and Handoff}
\label{app:projects-example}

The January 12 portfolio reset (\path{evt-001}) connects nine subprojects across nine parent projects. It makes AI quality taxonomy a mandatory dependency for later launches, protects reliability work, and gates commercial launch on operational readiness. Each affected project records its own consequences of this shared event.
Table~\ref{tab:project-occurrence-trace} follows the event's effect on \emph{AI Quality Taxonomy and Feedback Instrumentation}. The reset raises the priority of the existing evaluation baseline within its approved scope. A local episode translates this requirement into four dated occurrences.

\begin{table}[htbp]
    \centering
    \caption{A retained trace from company-level change to local occurrences. Descriptions are condensed; occurrence dates are in January 2026.}
    \label{tab:project-occurrence-trace}
    \small
    \renewcommand{\arraystretch}{1.12}
    \begin{tabularx}{\linewidth}{@{}>{\raggedright\arraybackslash}p{0.18\linewidth}>{\raggedright\arraybackslash}p{0.30\linewidth}>{\raggedright\arraybackslash}X@{}}
        \toprule
        Level or date & Record & Action and resulting state \\
        \midrule
        Company event & \path{evt-001}, January 12 & Quality taxonomy becomes a mandatory measurement dependency for later AI launches. \\
        Parent-project story & \path{proj-001} & The evaluation and telemetry objective incorporates the new dependency requirement. \\
        Subproject story & \path{proj-001-sub-01}, January 1-February 15 & The evaluation contract and evidence baseline develop through explicit dependency and scope boundaries. \\
        Episode & \texttt{project-episode-seq-}\newline\texttt{proj-001-sub-01-04}, January 12-24 & Baseline work is reprioritized, with mandatory needs elevated and optional breadth bounded. \\
        January 12 & \path{occ-01} & Ingrid Jensen, Allison Stephens, and Finn Smith apply the reset; the baseline enters priority review. \\
        January 13 & \path{occ-02} & Finn Smith separates mandatory needs from optional breadth; the candidate priority order is revised. \\
        January 17 & \path{occ-03} & Allison Stephens checks ownership, dependencies, exceptions, and rollback implications; priority changes acquire explicit boundary references. \\
        January 24 & \path{occ-04} & Ingrid Jensen retains evidence-first sequencing and exclusions; the draft rationale is ready for subsequent evidence checks. \\
        \bottomrule
    \end{tabularx}
\end{table}

The event effect becomes available on January 12. The deliverables retain draft status through this episode, with finalization recorded on February 15. Grounding-completeness and context-citation categories enter the narrative through the separate April 7 event.
A handoff connects this subproject to \path{proj-001-sub-02}. The receiving subproject can consume interim outputs during overlapping execution; the producer's recorded finalization establishes when those outputs can be treated as complete. The trace connects a shared company development to local decisions and a downstream handoff, retaining the dates and information states at each level.


\subsection{Operational Planning and Expansion}
\label{app:operations}

\subsubsection{Operational Taxonomy}
\label{app:operations-taxonomy}

Operational planning complements the project portfolio with recurring work. Its taxonomy separates business responsibility from the situations that arise within it. It contains 23 programs, 66 streams, 566 story families, and 9,000 scenario archetypes. Programs and streams establish operational ownership; story families specify recurring processes and their decision points; archetypes define the conditions under which these processes unfold, together with role requirements and possible outcomes.
For example, \emph{Offer, Entitlement, and Monetization Operations} contains the \emph{Product Usage and Billing Reconciliation} stream. Its \emph{Usage-to-billing discrepancy investigation} family includes the archetype \emph{Customer-raised invoice usage challenge}. This archetype begins with conflicting customer and internal evidence and specifies four possible outcomes: a difference in counting boundaries, a confirmed billing discrepancy, a concern cleared through supporting evidence, or an unresolved evidence conflict.
Table~\ref{tab:operational-scenario-distribution} reports the distribution across nine scenario categories. These categories describe the situations being generated. Episode-level fields separately record links to existing projects and whether an operational outcome produces a future-project signal.

\begin{table}[htbp]
    \centering
    \caption{Scenario categories, retained episode counts, and category multipliers used for episode allocation.}
    \label{tab:operational-scenario-distribution}
    \small
    \renewcommand{\arraystretch}{1.12}
    \begin{tabularx}{\linewidth}{@{}>{\raggedright\arraybackslash}Xrrr@{}}
        \toprule
        Scenario category & Archetypes & Episodes & Multiplier \\
        \midrule
        Routine cycle & 477 & 3,761 & 1.18 \\
        Scheduled activity & 745 & 5,189 & 1.10 \\
        Service request & 624 & 4,239 & 1.08 \\
        External coordination & 1,242 & 7,303 & 1.02 \\
        Policy usage & 1,113 & 6,270 & 1.00 \\
        Exception investigation & 3,588 & 17,671 & 0.98 \\
        Personnel continuity & 654 & 3,453 & 0.92 \\
        Project handoff & 186 & 822 & 0.66 \\
        Future-project signal & 371 & 1,295 & 0.70 \\
        \midrule
        Total & 9,000 & 50,003 & \\
        \bottomrule
    \end{tabularx}
\end{table}


\subsubsection{Episode Allocation and Joint Generation}
\label{app:operations-generation}

Recurring processes require different levels of repetition across the company timeline. We therefore distribute a budget of 50,000 episodes using weights for recurrence mode and scenario category. Each recurrence weight is multiplied by the category multiplier in Table~\ref{tab:operational-scenario-distribution}, with a small deterministic identifier-based adjustment. Every archetype receives one episode, and the remaining budget is allocated proportionally using largest-remainder rounding. The resulting allocation assigns three to ten episodes per archetype. The retained output contains 50,003 episodes, including three additional episodes recorded in the generation audit.

\begin{center}
    \small
    \begin{tabular}{@{}lr@{\hspace{3em}}lr@{}}
        \toprule
        Recurrence mode & Weight & Recurrence mode & Weight \\
        \midrule
        Continuous & 8.0 & Demand-driven & 5.8 \\
        Cadence-based & 7.3 & Incident-triggered & 5.0 \\
        Calendar-based & 7.0 & Seasonal & 4.4 \\
        Mixed activation & 6.0 & Threshold-triggered & 3.5 \\
        \bottomrule
    \end{tabular}
\end{center}

Episodes from the same archetype are generated jointly so that their evidence, decisions, and outcomes can be differentiated within a shared generation context. The archetype supplies the recurring business condition and available outcome branches. Each episode then specifies a concrete operating object, triggering evidence, causal developments, and an ending state. The generation prompt requires an explicit description of how each episode differs from its siblings in its operating object, trigger, complication, decision, or outcome. Episodes selecting the same outcome branch must also have distinct causal developments. For example, two invoice challenges may both establish a counting mismatch, with one arising from reporting periods and the other from units of measurement.

Company context constrains these realizations through month-level windows, role requirements, external organizations, and relevant company events. Project-linked episodes additionally receive established project facts and handoff conditions. They develop the subsequent operational response, including acceptance, conditional acceptance, residual-issue handling, or escalation. Future-project signals are retained when supported by the episode's selected outcome.
Participant assignment and dated occurrence construction follow the shared mechanisms in Appendix~\ref{app:projects-elaboration}. The operational episodes expand into 235,016 occurrences, which provide the activity-level inputs to record generation in Section~\ref{sec:records}.

\subsubsection{Worked Example: Recurring Invoice Challenges}
\label{app:operations-example}

The \emph{Customer-raised invoice usage challenge} archetype generates six episodes across the 18-month horizon. Their shared process brings together Customer Success, Revenue Operations, Revenue Accounting, Product, and customer-side analytics or revenue-operations roles. Table~\ref{tab:operational-sibling-examples} presents four episodes whose investigations lead to different determinations and follow-up actions.

\begin{table}[htbp]
    \centering
    \caption{Four episodes generated from the same invoice-challenge archetype. Descriptions are condensed from the generated narratives; windows indicate month-level planning dates.}
    \label{tab:operational-sibling-examples}
    \small
    \renewcommand{\arraystretch}{1.15}
    \begin{tabularx}{\linewidth}{@{}>{\raggedright\arraybackslash}p{0.20\linewidth}>{\raggedright\arraybackslash}X>{\raggedright\arraybackslash}X@{}}
        \toprule
        Episode and window & Evidence and investigation & Decision and follow-up \\
        \midrule
        CloudCore Apps\newline Feb--Mar 2026 & Customer reports use regional local-day boundaries; internal billing uses a coordinated period boundary. Comparing transactions at the period edges reconciles the quantities. & Classify the difference as a counting-boundary mismatch, retain billing treatment, and record the boundary difference for subsequent reviews. \\
        \addlinespace
        MarketFlow\newline May--Jun 2026 & Customer evidence separates production and test storefronts. Internal billing includes technically active test identifiers that are commercially excluded. & Confirm a billing discrepancy, exclude test activity from billing treatment, and review related identifiers. \\
        \addlinespace
        Harborlight\newline Aug--Sep 2026 & The customer's shared analytics view omits privacy-restricted operating units. Approved aggregate evidence corroborates the disputed billable activity. & Validate billed usage and establish aggregate comparisons for subsequent reviews involving restricted units. \\
        \addlinespace
        EmberCard\newline Nov 2026--Jan 2027 & Customer evidence is sampled, while internal evidence lacks complete transaction-level lineage for part of the disputed population. Investigation leaves that segment unresolved. & Retain interim commercial containment for the disputed segment and escalate the unresolved exposure. \\
        \bottomrule
    \end{tabularx}
    \par\smallskip
    {\footnotesize\raggedright Source archetype: \texttt{ops-scenario-ops-029-sf-02-004}.\par}
\end{table}

These episodes instantiate the same process with different evidence conditions
and outcomes. Recurrence supplies shared terminology and participants, while
episode-specific facts determine which resolution applies. The CloudCore episode
is followed through artifact generation in Appendix~\ref{app:records}.


\subsection{Artifact Planning and Source-Specific Generation}
\label{app:records}

\subsubsection{Source Inventory and Artifact Plans}
\label{app:records-plans}

The source inventory covers communication, collaborative work, customer operations,
engineering, analytics, and internal administration. Table~\ref{tab:source-record-types}
lists representative artifact types for each source. Source-level file and token
statistics are reported in main-text Figure~\ref{fig:corpus-statistics}, with the
counting protocol and detailed distributions in Appendix~\ref{app:quality}.
The planning inventory contains 735,360 Artifact Plans. Export packaging follows source
conventions: email threads produce individual message files, document exports may
include separate comment files, and Slack messages are consolidated into
channel-day files.

\begin{table}[htbp]
    \centering
    \caption{Sources and representative artifact types.}
    \label{tab:source-record-types}
    \small
    \renewcommand{\arraystretch}{1.12}
    \begin{tabularx}{\linewidth}{@{}>{\raggedright\arraybackslash}p{0.24\linewidth}>{\raggedright\arraybackslash}X@{}}
        \toprule
        Source & Representative artifact types \\
        \midrule
        Slack & Channel-day exports containing threads and announcements \\
        Email & Individual messages and messages belonging to threads \\
        Google Workspace & Documents, spreadsheets, presentations, calendar events, forms \\
        Confluence & Knowledge pages and associated export components \\
        Jira & Issues, service requests, incidents, change requests, assets \\
        GitHub & Issues, pull requests, commits, deployments, workflow runs \\
        Salesforce & Accounts, cases, opportunities, tasks, forecasts \\
        Clearpath application & Support tickets, conversations, queues, automation settings \\
        Datadog & Monitors, incidents, dashboards, log-search results \\
        Amplitude & Charts, cohorts, dashboards, funnels, analytical exports \\
        HRIS & Employee profiles, employment events, leave and workforce cases \\
        IAM & Identity accounts, access requests, entitlement changes, access reviews \\
        \bottomrule
    \end{tabularx}
\end{table}


An Artifact Plan specifies the content to realize for a record at a particular stage
of activity. The planner receives episode context, ordered occurrences,
participant information, and a catalog of source-specific record types. It
selects records according to the actions and information exchanges in the episode,
then specifies their content, ownership, and continuity.
Table~\ref{tab:file-plan-schema} summarizes the fields retained in the finalized
plans.

\begin{table}[htbp]
    \centering
    \caption{Principal fields in the finalized Artifact Plan representation.}
    \label{tab:file-plan-schema}
    \small
    \renewcommand{\arraystretch}{1.15}
    \begin{tabularx}{\linewidth}{@{}>{\raggedright\arraybackslash}p{0.17\linewidth}>{\raggedright\arraybackslash}p{0.39\linewidth}>{\raggedright\arraybackslash}X@{}}
        \toprule
        Component & Retained fields & Function \\
        \midrule
        Record identity and type & \path{file_plan_id}, \path{source_role}, \path{title}, \path{path} & Identify the planned output and select its source-specific generation requirements. \\
        \addlinespace
        Activity grounding & \path{episode_ids}, \path{occurrence_ids}, \path{created_from} & Connect the record to the activities that produce its content. \\
        \addlinespace
        Participants & \path{creator}, \path{participants}, \path{people} & Identify authors and collaborators, with names, titles, and episode roles. \\
        \addlinespace
        Business content & \path{background}, \path{content} & Supply business context, concrete facts, intended content, and structural requirements. \\
        \addlinespace
        Shared details & \path{canonical_details} with \path{key}, \path{text}, and \path{available_from} & Identify reusable facts and the occurrences from which they become available. \\
        \addlinespace
        Time & \path{created_at}, \path{last_modified_at}, \path{date_precision} & Place the record and its updates within the activity timeline. \\
        \addlinespace
        Continuity & \path{previous}, \path{previous_version_file_plan_id} & Link a later realization to its preceding plan. \\
        \bottomrule
    \end{tabularx}
\end{table}


Lifecycle handling follows the selected record type. Standalone records capture a
bounded event; threads accumulate messages; mutable records carry field and status
changes; versioned documents retain successive revisions. Continuity links connect
successive realizations of an existing record, while records serving distinct
purposes receive separate plans. For example, a calendar invitation and its
meeting notes share an activity context but have different content requirements:
the invitation specifies preparation and agenda, and the notes record the
discussion and resulting decisions.

\subsubsection{Shared Facts and Source-Specific Generation}
\label{app:records-generation}

Shared business details are represented in an episode-level fact ledger. Each
observation includes a fact key, subject, predicate, value, originating occurrence,
establishing Artifact Plan, and contributing person. Revision references connect
observations that supersede earlier values. The ledger provides common inputs for
records describing the same business matter, including measurement windows,
affected populations, customer identities, and decisions. Artifact Plan dates and
temporal generation instructions determine how these facts are expressed at each
stage, including whether an action is proposed, under review, or completed.

Source-specific requirements define both content organization and structured
fields. Email generation produces recipient-directed exchanges; Slack generation
produces conversational turns; documents contain sections and paragraphs;
spreadsheets contain typed rows and columns; and operational records populate
source-specific fields. The requirements specify native status values separately
from the business interpretations expressed in descriptions and resolution text.
Person-level profiles condition expression within these source conventions. The
profile catalog contains 13 base styles, supplemented by individual settings for
message length, punctuation, greetings, signoffs, and other writing habits.
Communication-generation settings further vary conversational length and
interaction patterns, including acknowledgements and occasional casual exchanges.
Programmatic renderers combine generated content with identifiers, timestamps,
metadata, and source-specific structures. The published source tree contains the
resulting records; a separate audit tree retains fact ledgers and mappings from
Artifact Plans to exported files.

\subsubsection{Worked Example: From Invoice Challenge to Cross-System Evidence}
\label{app:records-example}

We follow the CloudCore invoice-challenge episode introduced in
Appendix~\ref{app:operations-example}. Its five occurrences span February 8 to
March 24, 2026, and produce 15 Artifact Plans: five spreadsheets, four Slack threads,
two documents, two Salesforce case records, one calendar event, and one email
thread. Table~\ref{tab:cross-system-record-example} traces selected stages into
their generated records.

\begin{table}[htbp]
    \centering
    \caption{Selected stages of the CloudCore invoice challenge and their corresponding records. Dates follow the associated Artifact Plans; descriptions summarize the generated content.}
    \label{tab:cross-system-record-example}
    \small
    \renewcommand{\arraystretch}{1.15}
    \begin{tabularx}{\linewidth}{@{}>{\raggedright\arraybackslash}p{0.13\linewidth}>{\raggedright\arraybackslash}p{0.27\linewidth}>{\raggedright\arraybackslash}X@{}}
        \toprule
        Date & Records & Evidence and business function \\
        \midrule
        Feb 8, 2026 & Salesforce intake record, Slack discussion, comparison spreadsheet & The case records CloudCore's lower reported API usage. The discussion coordinates a comparison of reporting boundaries. The spreadsheet places event references, regions, timestamps, and the two period assignments side by side. \\
        \addlinespace
        Feb 19, 2026 & Calendar event, review-notes document, Slack discussion & The calendar specifies the evidence-review agenda. The notes record that European and North American period-edge events shift into adjacent reporting periods while remaining traceable. \\
        \addlinespace
        Mar 13, 2026 & Classification document, Slack discussion, future-review guidance spreadsheet & The decision document classifies the discrepancy as a valid boundary mismatch and retains the existing billing treatment. Related records communicate the determination and establish the comparison approach for subsequent invoice reviews. \\
        \addlinespace
        Mar 24, 2026 & Internal email thread, Salesforce resolution record, trace appendix & The email exchange reports delivery of the reconciliation, confirms that the interim review hold is lifted, and agrees on future comparison practice. The case's resolution text records the outcome, while the appendix retains transaction-level tracing information. \\
        \bottomrule
    \end{tabularx}
    \par\smallskip
    {\footnotesize\raggedright Source episode: \path{ops-episode-ops-029-sf-02-004-01}.\par}
\end{table}


The initial comparison spreadsheet illustrates how an Artifact Plan specifies concrete
evidence structure. Its columns include API event reference, region, event
timestamp, governed period, regional local-day period, movement direction, and
trace status. The review document interprets these comparisons, and the later email
exchange communicates the resulting commercial treatment. The four-message email
thread is exported as four message files, while the Slack discussions appear
within their corresponding channel-day exports. This stage turns the shared
activity history into source-specific evidence while preserving dates and
business states. QA grounding subsequently checks which generated passages
actually support each requested claim (Appendix~\ref{app:qa-grounding}).

\FloatBarrier

\section{QA Construction Details}
\label{app:qa}

This appendix details how planning materials support question design, how
claims are grounded in exported files, and how question-conditioned augmentation
enriches the surrounding business context. Checks are described with the stage
they validate; cross-cutting refinement and model configurations appear in
Appendix~\ref{app:qa-validation}. All statistics use the same 966-question
snapshot and its associated evidence mappings. The billing-release examples
use fictional identifiers and participants to explain the construction mechanisms;
they are not benchmark items and do not contribute to any reported statistic.

\subsection{Question Design and Distributions}
\label{app:qa-design}

\noindent\textbf{Relational navigation.}
Multi-hop questions evaluate whether an intermediate finding can identify the
evidence needed next. Construction begins with a factual path through the
planning hierarchy, including company events, project and operational planning
records, Artifact Plans, and shared facts. From a starting record, an LLM
extracts a relation between two concrete entities or events. Its output becomes
the search anchor for a candidate record, where the model seeks a further
relation involving the same referent. A separate review checks the connection,
including identity, role, time, and business scope. Accepted steps retain their
source passages and become reasoning claims along the path; rejected candidates
leave the current anchor unchanged.

The generator then formulates a question around the accepted path, identifying
the starting situation and asking for its endpoint while leaving intermediate
identifiers to be recovered. The recorded facts and their order remain fixed
during this step. Claim-removal tests subsequently check whether parts of the
path can be bypassed (Appendix~\ref{app:qa-validation}). For example, asking who
should roll back the release associated with ticket CS-1842 requires identifying
the release before finding its rollback owner. The requested answer is the
owner; the release identifier remains an intermediate result.

\noindent\textbf{Scoped synthesis.}
Synthesis questions evaluate whether a system can assemble the requested
information across a defined set of business activities. We establish a scope
from the planning hierarchy, such as a project, an operational episode, or the
projects affected by a company event, and inventory its planning records,
Artifact Plans, and shared facts. Within this scope, the generator selects one
information need, such as handoff responsibilities, and constructs a question
and reference answer covering the relevant members. Each answer item is
associated with reasoning claims and cited planning passages. Dates, roles,
and exceptions are retained when they affect the requested information.

Support and coverage are reviewed separately. Support review checks each claim
against its cited planning material. Coverage review checks the scope inventory
for relevant members or details missing from the answer, including omissions
revealed by shared facts. The review distinguishes facts explicitly assigned to
an Artifact Plan from contextual facts used to identify gaps. For large inputs,
programmatic relevance screening selects passages for review while retaining
the declared member inventory and a separate shared-fact list. Scope can be
narrowed to an explicit constituent business scope before question generation.
Table~\ref{tab:qa-synthesis-example} asks for the rollback owners of all billing
releases published in February 2027. A release register establishes the members
of that scope, while release plans provide their owner assignments. The answer
includes v2.3--Maya and v2.4--Sam; v2.2--Alex belongs to January and is excluded.
The register supplies the membership boundary against which answer coverage
is checked.

\begin{table}[htbp]
\centering\small
\caption{Illustrative synthesis question in the same billing-release setting.
Release membership is established by an accompanying release register, and
owner assignments by release plans. These fictional entries are explanatory,
not benchmark measurements.}
\label{tab:qa-synthesis-example}
\begin{tabularx}{\linewidth}{@{}>{\raggedright\arraybackslash}p{.18\linewidth}>{\raggedright\arraybackslash}p{.22\linewidth}>{\raggedright\arraybackslash}p{.17\linewidth}>{\raggedright\arraybackslash}X@{}}
\toprule
\multicolumn{4}{@{}p{\linewidth}@{}}{\textbf{Question:} Who is responsible for rolling back each billing release published in February 2027?} \\
\midrule
Release & Release month & Rollback owner & Scope membership \\
\midrule
v2.3 & February 2027 & Maya & Included \\
v2.4 & February 2027 & Sam & Included \\
v2.2 & January 2027 & Alex & Excluded \\
\midrule
\multicolumn{4}{@{}p{\linewidth}@{}}{\textbf{Reference answer:} v2.3---Maya; v2.4---Sam.} \\
\multicolumn{4}{@{}p{\linewidth}@{}}{\textbf{Answer subfacts:} Maya is the rollback owner for v2.3; Sam is the rollback owner for v2.4.} \\
\bottomrule
\end{tabularx}
\end{table}

\noindent\textbf{Reference-answer annotation.}
Each reference answer is decomposed into answer subfacts for completeness
scoring. An LLM receives the question and reference answer and proposes
nonredundant factual units, each linked to exact spans in the answer. The
question resolves referents in short answers. A separate review checks that the
units cover the answer and preserve conditions, scope, negation, and modality,
then maps them to directly supporting reasoning claims. Each subfact has unit
weight. Thus, the multi-hop answer ``Maya'' contributes one identity subfact,
whereas the synthesis answer in Table~\ref{tab:qa-synthesis-example} contributes
two owner assignments. The snapshot contains 3,365 reasoning claims and
5,314 answer subfacts.

\begin{figure}[htbp]
\centering
\includegraphics[width=\linewidth]{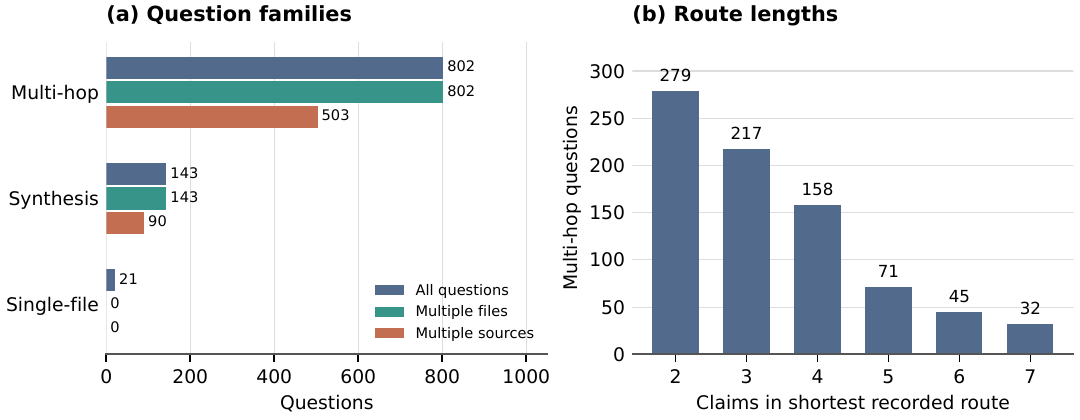}
\caption{Question-family composition and shortest recorded claim routes. Multi-file and multi-source counts refer to annotated sufficient evidence; the route-length distribution covers the 802 multi-hop questions. Bar labels give exact question counts.}
\label{fig:qa-composition}
\end{figure}

\noindent\textbf{Final composition.}
The benchmark contains 802 multi-hop questions, 143 synthesis questions, and
21 single-file questions (Figure~\ref{fig:qa-composition}a). Single-file questions
have recorded whole-question support within one file. Among multi-hop questions,
306 (38.2\%) have a shortest recorded sufficient route containing at least four
claims (Figure~\ref{fig:qa-composition}b). We measure route length by the number
of claims in that route. These counts describe the retained evidence structure;
answer lengths and answer subfacts are measured separately in
Appendix~\ref{app:qa-validation}.

\subsection{Evidence Grounding and Support Sets}
\label{app:qa-grounding}

\noindent\textbf{From planning facts to published evidence.}
Evidence grounding serves two purposes: realizing the support specified by
planning materials and identifying additional files that express the same
claims. We first trace each claim to its relevant activity, Artifact Plans, and
generated artifacts. Verification checks
the full assertion, including the participants, relationship, time, scope,
status, and qualifying conditions. Supporting passages are stored with file
identifiers and locations within the native artifact. When content required by
an Artifact Plan is absent or incompletely expressed in its generated artifact,
a localized revision or supplementary artifact realizes that planned content.
A separate review checks factual support, preservation of existing content,
and compatibility with the source format.

\noindent\textbf{Additional support within business scopes.}
To expand support beyond the initially traced files, planning provenance
identifies the relevant project or operational stream and its exported files.
Occurrence-level searches can also expand to the parent episode. Programmatic
screening uses entity names, dates, distinctive phrases, and terms from the
planning evidence to select candidate passages. LLM-based verification then
checks the complete claim against those passages, distinguishing full, partial,
absent, and contradictory support. Verified quotations retain their locations
in the native content. Full-support files become alternative support options;
files providing complementary parts are checked together for joint support.

\noindent\textbf{Answerability in the generated artifacts.}
File-based checks also test whether the available content answers the whole
question and whether an individual file already suffices. These checks can
reveal shorter routes than those suggested by the original planning path.
Questions with verified whole-question support in one file are retained as
single-file questions. Their support is recorded alongside claim-based routes.

\noindent\textbf{From claims to sufficient evidence sets.}
A reasoning route specifies the claims that together establish an answer.
Each claim has one or more support options, consisting of a single file or
jointly supporting files. Selecting one option for each claim and taking the
union of its files produces a sufficient evidence set; repeated files are
counted once. Alternative routes and support options yield alternative sets.
Table~\ref{tab:qa-annotation-example} illustrates the complete annotation,
including the distinction between intermediate reasoning claims and answer
subfacts.

\begin{table}[htbp]
\centering\small
\caption{Illustrative multi-hop question, supporting files, and annotations.
The fictional example is not a benchmark item and is excluded from reported statistics.
F1--F3 represent existing support; F4 is a question-conditioned addition.}
\label{tab:qa-annotation-example}
\begin{tabularx}{\linewidth}{@{}>{\raggedright\arraybackslash}p{.24\linewidth}>{\raggedright\arraybackslash}X@{}}
\toprule
Question & Who is responsible for rolling back the billing release associated with ticket CS-1842? \\
Reference answer & Maya. \\
\midrule
File / source system & Relevant content \\
\midrule
F1: Salesforce ticket & Duplicate charges reported in CS-1842 were caused by billing release v2.3. \\
F2: Google Workspace release plan & Maya is responsible for rolling back v2.3. \\
F3: Slack handoff discussion & If v2.3 requires a rollback, Maya will execute it. \\
F4: Added Google Workspace release plan & Alex is responsible for rolling back v2.2. \\
\midrule
Annotation & Content \\
\midrule
Reasoning claim 1 & Ticket CS-1842 concerns billing release v2.3. \\
Reasoning claim 2 & Maya is responsible for rolling back v2.3. \\
Reasoning route & Identify the release from the ticket, then identify its rollback owner. \\
Claim support options & Claim 1: \{F1\}. Claim 2: \{F2\} or \{F3\}. \\
Sufficient evidence sets & \{F1, F2\} or \{F1, F3\}. \\
Answer subfact & The requested rollback owner is Maya. \\
\bottomrule
\end{tabularx}
\end{table}

\noindent\textbf{Alternative support in the example.}
In Table~\ref{tab:qa-annotation-example}, F1 identifies the release, while
either F2 or F3 establishes its rollback owner. The two sufficient evidence
sets are therefore \{F1, F2\} and \{F1, F3\}: retrieving F1 with either owner
assignment completes the recorded route. F2 and F3 are alternative support
options, not cumulative requirements. The final answer contains one identity
subfact, even though deriving it uses two reasoning claims.

\begin{figure}[htbp]
\centering
\includegraphics[width=\linewidth]{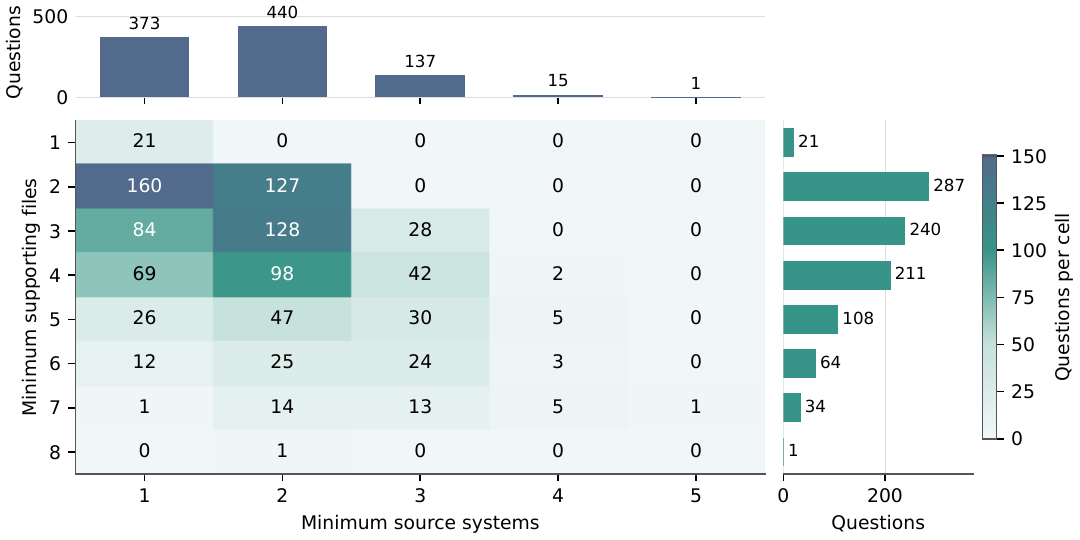}
\caption{Joint distribution of minimum file and source-system counts over recorded
sufficient evidence combinations. Each cell counts questions. Both minima are
computed independently; a cell need not identify a single combination achieving
both. Marginal bars retain all 966 questions. Cell labels include zeros and the shared color scale gives question counts.}
\label{fig:qa-evidence-counts}
\end{figure}

\begin{figure}[htbp]
\centering
\includegraphics[width=\linewidth]{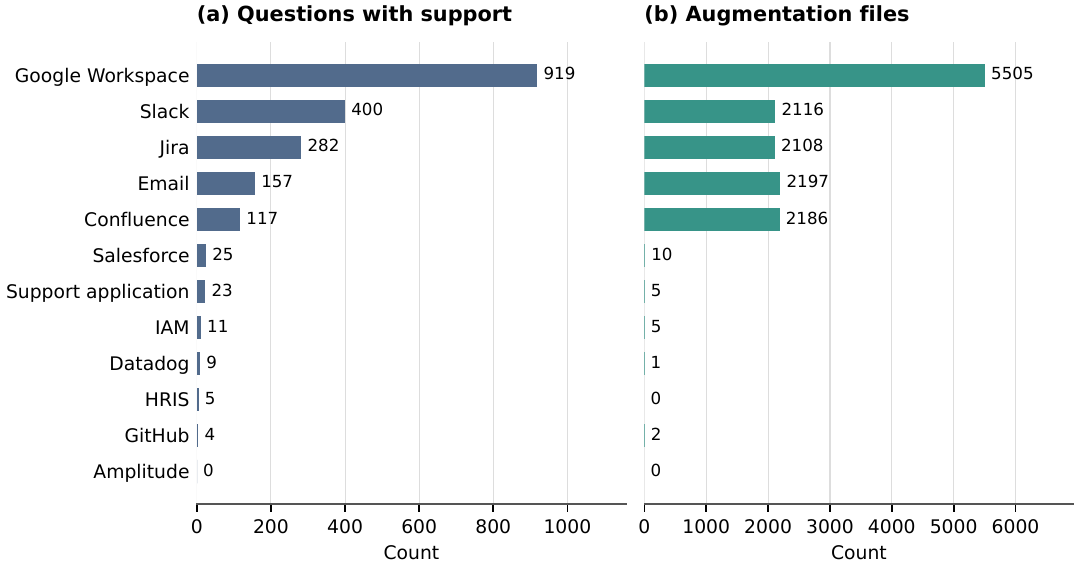}
\caption{Support coverage and augmentation by source system. A question may have support in several systems, so support counts can overlap; source membership does not imply necessity in every sufficient route. Augmentation counts exported files. Bar labels preserve exact counts.}
\label{fig:qa-source-coverage}
\end{figure}

\noindent\textbf{Counting files and source systems.}
We compute the smallest file count and smallest source-system count separately
over the annotated sufficient evidence sets, including direct whole-question
support. The two minima can therefore correspond to different sets.
Google Workspace documents and spreadsheets, for example, count
as different files within one source system. Across questions, the mean minima
are 3.45 files and 1.79 systems. Figure~\ref{fig:qa-evidence-counts} gives the joint
distribution: 945 questions require at least two files and 593 at least two
systems within the recorded mappings. Figure~\ref{fig:qa-source-coverage} reports
which systems occur among the available support options. Google Workspace
appears in 922 questions (95.4\%), followed by Slack in 417 and Jira in 300.
These distributions characterize the evidence used by questions within the
12-system corpus. Retrieval metrics use the same annotated support sets
(Appendix~\ref{app:experiment-metrics}).

\subsection{Question-Conditioned Corpus Augmentation}
\label{app:qa-augmentation}

\noindent\textbf{Local enrichment around a question.}
Recurring company activities produce artifacts with similar content but
different applicable events, participants, and time periods. Reproducing the
full extent of this repetition and overlap is difficult even in a large
simulation. Question-conditioned corpus augmentation adds local detail around
the business situations selected for evaluation. Starting from each question's
reasoning claims, we synthesize competing claims describing comparable
activities with different applicable objects or conditions. For a multi-hop
claim, construction distinguishes information already supplied by the question,
the identifying value obtained from an earlier claim, and the output sought at
the current step. A competing artifact can preserve the publicly specified business
conditions while changing the intermediate identifying value and its associated
output. For a first-step claim or a synthesis question, related records can
instead fall outside an explicitly requested event, period, or membership boundary.
These distinctions guide the design of the new synthetic claims and their
separation from the requested evidence.

\noindent\textbf{Competing claims in the worked example.}
F4 in Table~\ref{tab:qa-annotation-example} expresses a newly synthesized
competing claim: Alex is responsible for rolling back v2.2. This claim is
constructed from the target claim's relation and identifying details.
It preserves the billing-rollback topic while changing the version and its
owner. F2 and F4 consequently provide similar candidate assignments, and the
version recovered from F1 determines which applies to CS-1842. For the
synthesis question in Table~\ref{tab:qa-synthesis-example}, a plan for the
January release v2.2 instead provides an out-of-scope candidate. These examples
separate selection using an intermediate result from selection using the
question's explicit scope.

\noindent\textbf{Claim design and review.}
The generator proposes multiple competing claims for a target relationship,
specifying the shared retrieval cues, the distinguishing condition, and why
each alternative does not answer the question. Review checks both meaningful
competition and compatibility with the reference answer: a proposal should
neither introduce another valid target nor add an omitted member to a synthesis
scope. It also checks whether proposed content supports any existing claim of
the target question. To identify other potentially affected questions, lexical
screening retrieves claims sharing distinctive terms and phrases, followed by
semantic review of the selected candidates. Designs with substantive conflicts
are revised or excluded before artifact generation.

\noindent\textbf{Artifact generation and verification.}
Accepted designs become business-content briefs rendered through source-specific
generation interfaces. The resulting artifacts express the competing claims
through ordinary business content, with appropriate identities, roles, metadata,
and source formats. A separate review inspects the generated content for the
intended claim, answer-changing conflicts, whole-question answerability, and
unintended support for target or other candidate question claims. Verification
records exact quotations and their locations. Unintended support is
preferentially removed through revision while preserving the intended competing
claim. If verified support remains in a retained artifact, it is added to the
affected claim's support options. The insertion manifest records each file's
path, content hash, source type, target question, and target claim.

\noindent\textbf{Updating evidence after unintended support.}
Suppose the generated F4 also states that Maya owns the v2.3 rollback. It now
supports reasoning claim 2, despite having been generated to express a
competing assignment. We preferentially revise this additional content while
preserving the intended v2.2--Alex claim. If the v2.3 statement is retained and
verified, F4 becomes another support option for claim 2, and \{F1, F4\} is added
to the sufficient evidence sets. The annotation thus follows the artifact's
verified content, rather than its original intended role as a distractor.

\noindent\textbf{Coverage.}
The finalized manifest contains 14,135 distinct augmentation files and covers
965 retained questions. Twenty files linked to the removed question remain
in the corpus as background artifacts. The mean is 14.61 augmentation files per question (median 13, nearest-rank
P90 25, range 0--40), including the one question with no added file. All 802 multi-hop
and 143 synthesis questions receive local enrichment. Added artifacts span ten
source systems and 21 source-specific artifact types; source-level counts appear
in Figure~\ref{fig:qa-source-coverage}. The counting unit is the exported file: one discussion or activity can
contribute several files.
By family, multi-hop questions have a mean of 14.52 files (median 13, P90 25,
range 1--40), and synthesis questions have a mean of 16.29 (median 16, P90 25,
range 4--36). The single-file family has coverage of 20/21 and a mean of 6.67
(median 6, P90 14, range 0--16).

\FloatBarrier
\subsection{Validation and Refinement}
\label{app:qa-validation}

\noindent\textbf{Annotation consistency.}
The stage-specific checks above use separate generation and review calls.
Review assesses the supplied evidence, with attention to identities, roles,
dates, scope, and business states. For example, a proposed assignment and a
completed handoff require different answer wording. Programmatic checks verify
identifiers, exact quoted spans, evidence locations, and references between
claims, support options, and answer subfacts. Human assessment and subsequent
annotation revisions are reported in Appendix~\ref{app:human-evaluation}.

\noindent\textbf{Evidence removal and shorter routes.}
Claim-removal tests examine which relationships and answer details remain
recoverable when a claim is withheld. A solver receives the question and the
remaining claims, without the reference answer or omitted content. A separate
reviewer checks whether its response follows from those inputs, including the
relationship identifying the requested person, project, or event. Merely seeing
an answer about one candidate does not establish that it is the candidate
selected by the question. Removable claims and alternative routes are inspected
together before the annotation is revised, since two individually removable
claims may provide interchangeable support. Disputed cases receive a further
model review of the surviving relations and requested answer. The resulting
routes are then linked to verified file support as described in
Appendix~\ref{app:qa-grounding}.

\noindent\textbf{Construction models.}
Table~\ref{tab:qa-construction-models} reports the GPT-5.6 models~\citep{todo68} and reasoning-effort
settings used for the principal construction and review stages. Generation and
review are separate calls, including when they use the same model. Targeted
follow-up uses GPT-5.6-terra (medium) for disputed claim-removal cases and
GPT-5.6-sol (high) for answer-subfact cases requiring further revision.
Augmentation repair also uses GPT-5.6-terra and GPT-5.6-sol with low reasoning
effort to revise and recheck flagged competing artifacts.
These construction settings are separate from the reader and judge settings
used to evaluate benchmark systems (Appendix~\ref{app:experiment-protocol}).

\begin{table}[htbp]
\centering
\small
\caption{Model configurations for QA construction. Effort denotes the reasoning-effort
setting. Rows distinguish operations within construction rather than evaluation
baselines. Targeted follow-up configurations are described in the accompanying text.}
\label{tab:qa-construction-models}
\begin{tabularx}{\linewidth}{@{}Xll@{}}
\toprule
Operation & Model & Effort \\
\midrule
Multi-hop path exploration, step review, and question generation
 & GPT-5.6-terra & low \\
Synthesis question and answer generation
 & GPT-5.6-terra & low \\
Synthesis support and coverage review
 & GPT-5.6-luna & low \\
Candidate file--claim verification
 & GPT-5.6-luna & low \\
Ranked single-file answerability review
 & GPT-5.6-terra & medium \\
Planned-content integration and review
 & GPT-5.6-sol & medium \\
Claim-removal blind answering
 & GPT-5.6-luna & low \\
Claim-removal adjudication
 & GPT-5.6-luna & medium \\
Competing-claim design and review
 & GPT-5.6-luna & low \\
Augmentation generation and file--claim audit
 & GPT-5.6-luna & low \\
Reference-answer subfact decomposition and review
 & GPT-5.6-sol & medium \\
Question paraphrasing and semantic review
 & GPT-5.6-sol & medium \\
\bottomrule
\end{tabularx}
\end{table}

\noindent\textbf{Answer coverage and length.}
Table~\ref{tab:qa-text-statistics} separates question length, reference-answer
length, and the number of answer subfacts. Lengths use whitespace-separated
words in the final English text; P90 is the nearest-rank 90th percentile.
Multi-hop answers have a median of 27 words and three answer subfacts, whereas
synthesis answers have medians of 116 words and 15 subfacts. This contrast
reflects the broader answer coverage requested by synthesis questions. The
multi-hop family also includes one-word answers, illustrating how a route
through several facts can terminate in a single name, value, or status.
Answer subfacts preserve this distinction by scoring the requested output
without requiring the response to reproduce its intermediate route.

\begin{table}[htbp]
    \centering
    \small
    \caption{Final question lengths, reference-answer lengths, and answer-subfact
    counts. Lengths are in whitespace-separated words, not model tokens.
    Statistics describe 802 multi-hop, 143 synthesis, and 21 single-file questions.}
    \label{tab:qa-text-statistics}
    \begin{tabular}{llrrrrr}
        \toprule
        Measure & Question family & Min. & Median & Mean & P90 & Max. \\
        \midrule
        Question words & Multi-hop & 18 & 62 & 66.53 & 104 & 169 \\
         & Synthesis & 20 & 47 & 48.43 & 71 & 102 \\
         & Single-file & 24 & 38 & 40.43 & 52 & 59 \\
         & All & 18 & 58.5 & 63.28 & 100 & 169 \\
        \midrule
        Answer words & Multi-hop & 1 & 27 & 33.95 & 60 & 222 \\
         & Synthesis & 26 & 116 & 120.80 & 180 & 264 \\
         & Single-file & 10 & 25 & 27.00 & 40 & 54 \\
         & All & 1 & 32 & 46.66 & 111 & 264 \\
        \midrule
        Answer subfacts & Multi-hop & 1 & 3 & 3.81 & 7 & 29 \\
         & Synthesis & 3 & 15 & 15.31 & 26 & 37 \\
         & Single-file & 1 & 4 & 3.48 & 6 & 7 \\
         & All & 1 & 3 & 5.50 & 13 & 37 \\

        \bottomrule
    \end{tabular}
\end{table}
\FloatBarrier

\section{Dataset Statistics and Quality Control}
\label{app:quality}

We describe the evaluation corpus and question composition, then distinguish
programmatic inventory checks from human assessment of question and annotation
quality. Corpus counts characterize the frozen evaluation inputs; question
classifications support the subsequent performance breakdowns; human review
identifies issues corrected before the reported evaluation.

\subsection{Corpus Inventory and Integrity Checks}
\label{app:corpus-inventory}

\noindent\textbf{Snapshot and counting units.}
The evaluation snapshot contains 809,170 nonhidden regular files: 646,077 JSON
files and 163,093 email files. The construction inventory of 794,347 files loses
one historical path, retains 794,346, and adds 689 supporting files plus 14,135
augmentation-origin files. Among retained paths, 3,838 have revised content.
This gives 795,035 base files and 14,135 augmentation-origin files. Nine of the
latter are supporting evidence retained in the corpus ablations
(Appendix~\ref{app:scale-protocol}). These are physical exported-file counts, not
logical artifact or message counts. Slack channel-day packaging, email-message
exports, and separately exported document comments account for differing units.
Episode, occurrence, and Artifact Plan counts refer to internal construction
objects and are reported in their respective construction appendices.

\noindent\textbf{Exact token-count protocol.}
We count every current source file once, excluding planning files, reference
annotations, backups, and quarantine. Files are decoded as strict UTF-8 and
encoded independently with \texttt{o200k\_base} in \texttt{tiktoken} 0.14.0.
Counts preserve complete exported contents, including formatting, keys,
metadata, comments, and email headers. No paths, prompts, chat framing,
or separators are added. Apparent special-token strings are encoded as ordinary
text. The total is the sum of per-file token counts, not one concatenated request.
Quantiles use exact nearest-rank empirical order statistics over files.

The full corpus contains 1,213,078,060 tokens in its exported serialization.
Base files account for 1,184,316,885 tokens, and augmentation-origin files
account for 28,761,175. Across the full corpus, mean file length is 1,499.16
tokens, P50 is 1,070, P90 is 3,005, P95 is 5,108, P99 is 7,163, and the
maximum is 147,092. Table~\ref{tab:corpus-sources} provides the source-level breakdown.

\begin{table}[htbp]
\centering\small
\setlength{\tabcolsep}{4pt}
\caption{Exact census of the evaluation corpus. Token counts preserve complete exported contents, including formatting and metadata. File lengths use the same counting protocol.}
\label{tab:corpus-sources}
\begin{tabularx}{\linewidth}{@{}Xrrrr@{}}
\toprule
Source & Files & Tokens & P50 & P90 \\
\midrule
Google Workspace & 446,521 & 628,708,436 & 1,327 & 2,078 \\
Email & 163,093 & 49,177,726 & 264 & 467 \\
Jira & 72,397 & 333,165,147 & 4,719 & 6,781 \\
Confluence & 29,946 & 21,907,657 & 633 & 1,155 \\
Slack & 24,461 & 144,545,824 & 2,181 & 15,272 \\
Salesforce & 24,186 & 7,107,906 & 293 & 342 \\
GitHub & 14,507 & 16,038,186 & 791 & 2,043 \\
Clearpath app & 12,810 & 4,568,245 & 274 & 694 \\
IAM & 6,883 & 1,973,704 & 265 & 421 \\
Datadog & 6,779 & 3,580,945 & 669 & 728 \\
HRIS & 3,796 & 872,046 & 225 & 279 \\
Amplitude & 3,791 & 1,432,238 & 372 & 514 \\
\bottomrule
\end{tabularx}
\end{table}

\begin{figure}[htbp]
    \centering
    \includegraphics[width=\linewidth]{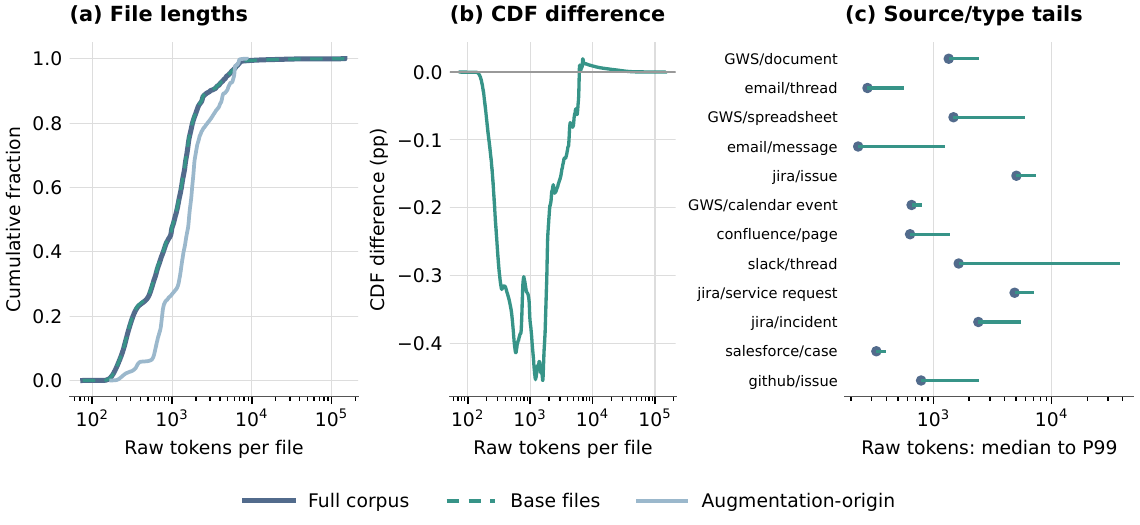}
    \caption{Measured file lengths. (a) Cumulative raw-token distributions: a solid
    blue curve for the full corpus, dashed green for base files, and light blue
    for augmentation-origin files. The shared legend sits below the panels. (b) Full minus base-file cumulative fractions in
    percentage points, resolving their near-overlap. (c) Median-to-P99 ranges
    for the 12 most frequent exclusive source/type buckets. Each file belongs to one exclusive bucket; mixed-role Slack files
    are not counted repeatedly. All horizontal axes are logarithmic.}
    \label{fig:corpus-length-details}
\end{figure}

The full-corpus and base-file length distributions nearly coincide: their
maximum cumulative difference is 0.45 percentage points
(Figure~\ref{fig:corpus-length-details}b). Augmentation contributes only
14,135 of 809,170 files, so its distinct length distribution changes the
full-corpus curve little. File-length similarity should not be interpreted
as similar retrieval difficulty; the scale experiments examine the effect
of those question-conditioned additions separately.

\noindent\textbf{Programmatic verification.}
The exact census hashes every exported file. The current refresh preserves all
809,170 paths, retokenizes the 629 changed files with the same protocol, and
reuses exact counts for unchanged files. Independent aggregation reproduces
source totals and quantiles; the original census also checked 100 files with an
independent tokenizer call. These checks establish measurement consistency,
not the semantic correctness of every synthetic artifact.

\subsection{Question Composition and Classification}
\label{app:question-inventory}

\noindent\textbf{Dimensions and classification provenance.}
We examine primary business-question type, overlapping business-content labels,
connection types, business scope, reference-answer subfact count, and the source
systems appearing in recorded support options. These dimensions describe question composition for the performance analyses
in Appendix~\ref{app:question-dimensions}. A primary type classifies the
requested answer, whereas content labels can record several requested aspects.
Connection types identify selectors passed between dependency steps, such as a
person, project, event, or time. Business scope describes the span of the
annotated answer route. Source membership means that at least one recorded
support option uses that system; it does not make that system necessary in
every valid route. A semantic synthesis-content tag is separate from the
synthesis question family: a multi-hop question can request several facts
after resolving its intermediate objects.

\begin{figure}[htbp]
\centering
\includegraphics[width=\linewidth]{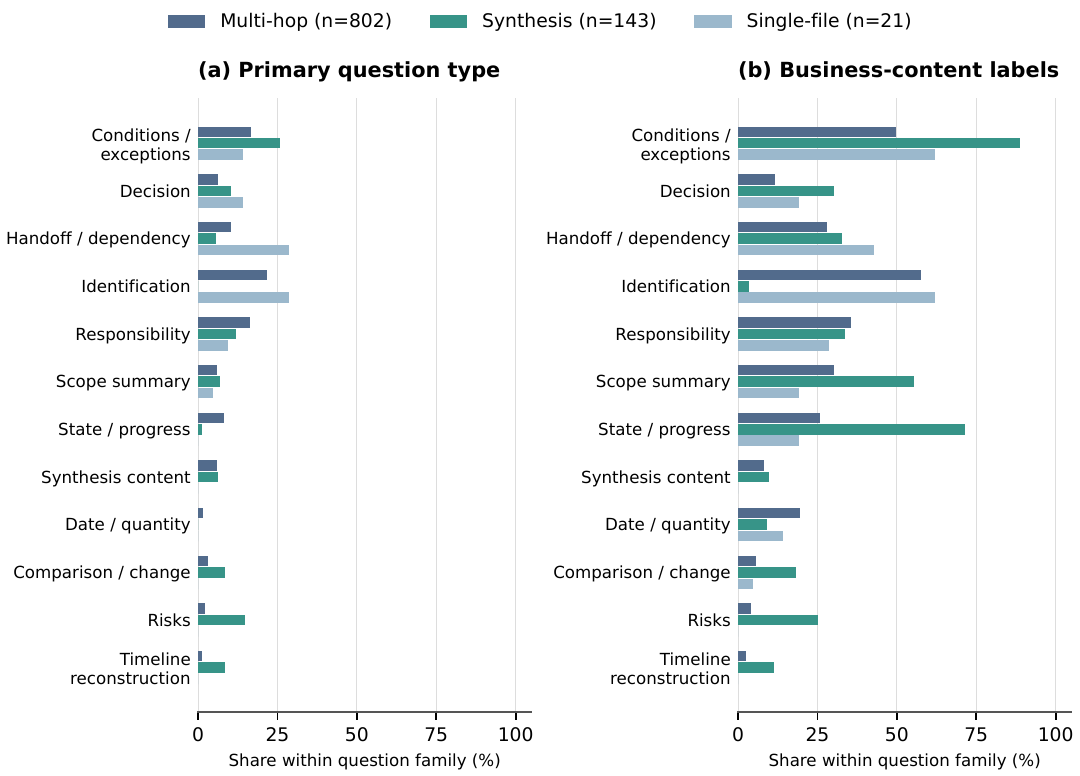}
\caption{Question content by family. Bars show percentages within 802 multi-hop, 143 synthesis, and 21 single-file questions. Primary type is a single label; business-content labels overlap. Synthesis content is a semantic label distinct from the synthesis question family. All categories are retained; exact counts are in the taxonomy export.}
\label{fig:question-taxonomy}
\end{figure}

\begin{figure}[htbp]
\centering
\includegraphics[width=\linewidth]{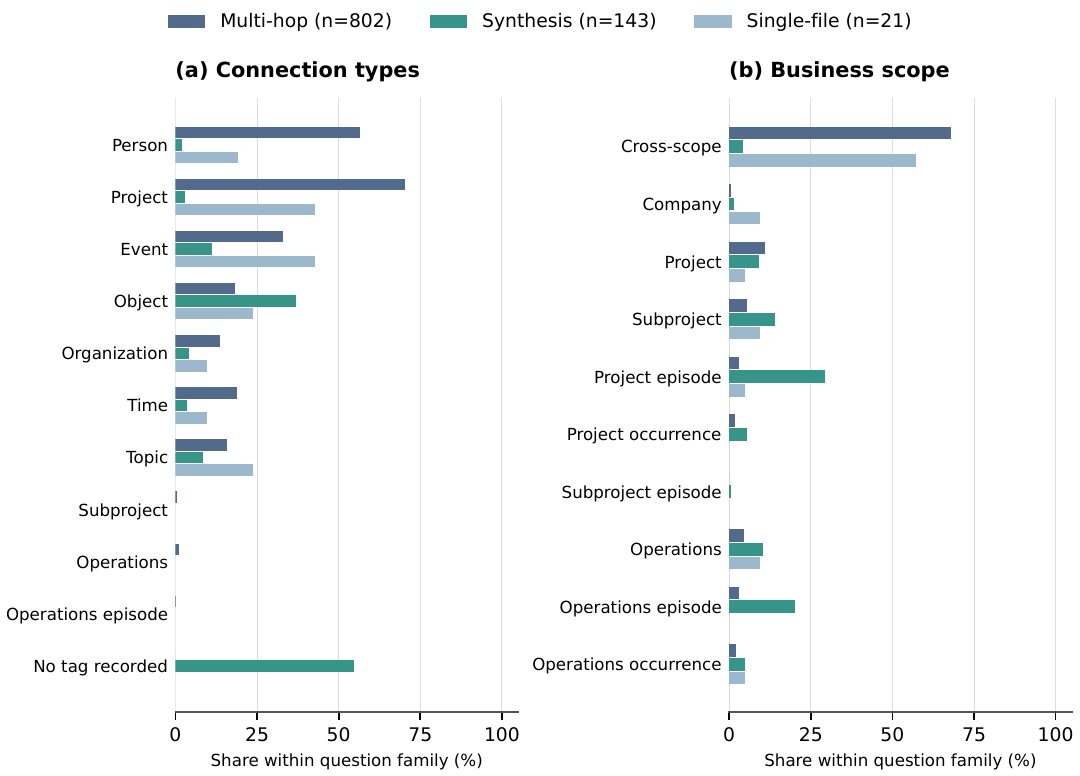}
\caption{Connections and business scope by question family, using the same denominators and colors as Figure~\ref{fig:question-taxonomy}. Connection types may overlap; scope assigns one label. No tag recorded means an empty connection-label list. Project as a connection and as a scope are distinct labels.}
\label{fig:question-taxonomy-structure}
\end{figure}

Semantic labels describe the requested business information, the connections
used in a reasoning route, and the business scope. All inventories use the labels
attached to the finalized 966-question dataset, and answer-subfact counts come
from the same reference annotations.

Figures~\ref{fig:question-taxonomy} and~\ref{fig:question-taxonomy-structure}
show the classification inventory as within-family shares, retaining rare categories.
Multi-hop questions concentrate on identification and business relationships,
whereas synthesis questions more often request conditions, progress, and scope
summaries. The latter can have no recorded connection tag because combining
complementary facts does not necessarily pass a selector between dependency
steps. These patterns explain differences in requested information; the bars
measure composition, not model performance or isolated reasoning ability.
Source coverage is shown separately in Figure~\ref{fig:qa-source-coverage}.
The accompanying result export retains all exact counts, Open-question examples and category-level system scores; Blind-question
references and per-question labels remain withheld.


\subsection{Human Evaluation and Annotation Revision}
\label{app:human-evaluation}

We assessed 100 questions for five properties needed for benchmark use:
question clarity, reference-answer groundedness, evidence sufficiency,
task-type appropriateness, and answer-subfact quality. Two reviewers conducted
the assessment, and a third reviewer re-examined issues flagged by the two
reviewers to confirm the reported assessments. Each dimension uses a three-point
scale: 2 indicates that the item meets the criterion, 1 indicates a limited
issue, and 0 indicates a substantive problem. Reviewers examined each question
with its reference answer, subfacts, and associated evidence packet; this
assesses annotation quality rather than a system's ability to retrieve the
packet from the full corpus.

\begin{figure}[!htbp]
\centering
\includegraphics[width=\linewidth]{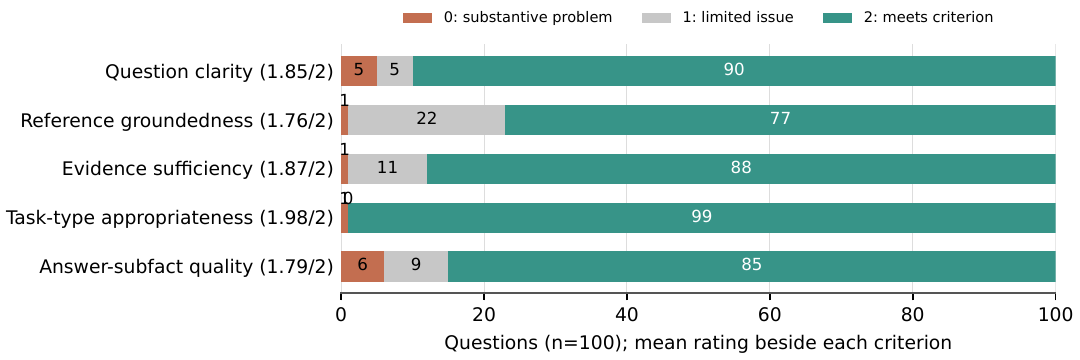}
\caption{Human assessment of 100 questions before revision, with flagged issues
confirmed through third-reviewer follow-up. Segments show rating counts;
labels preserve every count and means appear beside the criteria. Ratings
assess the supplied question and evidence packet. Identified issues were
subsequently corrected; these are not residual-defect counts for the revised
version used in the reported experiments.}
\label{fig:human-quality}
\end{figure}

The confirmed pre-revision mean ratings range from 1.76 to 1.98, with
77--99 questions meeting each criterion fully (Figure~\ref{fig:human-quality}). Reference groundedness has
the most partial ratings (22), while answer-subfact quality has the most
substantive deficiencies (6). Criteria can flag the same question, so these
counts must not be summed into a number of distinct defective questions.
The findings identify reference support and answer decomposition as particular
revision targets, complementing the inventory and consistency checks above.
All identified issues were corrected, and the reported experiments use the
revised question and annotation version. The displayed ratings document the
issues found during review; they do not constitute a new quality measurement
after correction.

\FloatBarrier

\FloatBarrier
\section{Experimental Protocol and Additional Analyses}
\label{app:experiments}

This appendix supplies the protocols and complete analyses behind the
experimental narrative in Section~\ref{sec:experiments}: overall performance,
question requirements and failure analysis, and corpus scale and local
refinement, together with resource accounting and evaluation sensitivity. Main-system comparisons,
question diagnostics, resource summaries, and all 52 scale conditions use the
same 966 retained questions. Incomplete reader--judge results are reported
separately and are not presented as full-benchmark point estimates. Per-question
exports and offline aggregation scripts reproduce the tables, figures, and
bootstrap intervals. Current aggregate exports appear in
\path{results/2026-10-18/}. We first define systems and metrics, then assess paired
comparisons and question-dependent performance. Evidence diagnostics and cases
connect these patterns to observed system behavior; resource and scale analyses
characterize the evaluated operating conditions. Reader--judge sensitivity and
full scoring prompts follow these results.

\subsection{Systems, Access, and Reproducibility}
\label{app:experiment-protocol}

\noindent\textbf{Evaluation data.}
All reported system and scale experiments use the same finalized 966-question
dataset and its associated reference answers and evidence annotations. The full
evaluation corpus contains 809,170 exported files. Internal construction plans,
reference answers, and annotations remain evaluator-only inputs during answering.
The release has 580 Open questions (481 multi-hop, 86 synthesis, 13 single-file)
and 386 Blind questions (321, 57, and 8, respectively). Open references and
evidence annotations are released; Blind references and annotations are withheld.
The organizer runs reported here were completed before release and are
reaggregated under this fixed partition in Table~\ref{tab:open-blind-results}.

\begin{table}[htbp]
\centering\small
\setlength{\tabcolsep}{4pt}
\caption{Organizer baseline Combined Score (percent) under the fixed Open (580) and Blind (386) partition. All-question results use the same saved runs; the gold reference uses its separate best-of-routes protocol.}
\label{tab:open-blind-results}
\begin{tabularx}{\linewidth}{@{}Xrrr@{}}
\toprule
System & Open & Blind & All 966 \\
\midrule
BM25 & 21.91 & 18.28 & 20.46 \\
Dense & 17.96 & 19.13 & 18.43 \\
Hybrid & 26.52 & 23.94 & 25.49 \\
Hybrid + Reranker & 37.39 & 37.10 & 37.28 \\
Bash Agent & 45.02 & 47.09 & 45.85 \\
GPT-6.1-sol & 41.82 & 46.29 & 43.60 \\
Claude Sonnet 5 & 32.09 & 35.82 & 33.58 \\
Gold reference & 96.49 & 95.70 & 96.17 \\
\bottomrule
\end{tabularx}
\end{table}

\noindent\textbf{Retrieval pipelines.}
BM25~\citep{robertson2009probabilistic} uses SQLite FTS5 lexical retrieval. Dense uses normalized 2,560-dimensional
Qwen3-Embedding-4B~\citep{zhang2025qwen3} vectors and exact inner-product search over chunks, with each
file ranked by its maximum chunk score. Index inputs retain the relative path
and source fields; chunks use an 8,192-token maximum
and 256-token overlap. The encoder revision is
\texttt{5cf2132abc99cad020ac570b19d031efec650f2b}.
Hybrid uses reciprocal rank fusion~\citep{cormack2009reciprocal} to combine the BM25 and Dense
Top100 lists with equal weights and rank constant 60. Hybrid + Reranker instead scores the union of up to 200 candidates with
Qwen3-Reranker-4B~\citep{zhang2025qwen3}. Each pipeline supplies up to 20 files to GPT-6.1-sol under a
32,768-token evidence budget. The retained reader inputs specify exactly which
content was visible and which files were truncated.

\noindent\textbf{Bash and end-to-end agents.}
The Bash Agent adapts the shell-based retrieval approach of
EnterpriseRAG-Bench~\citep{sun2026enterpriserag}. GPT-5.6-terra searches and
reads with a 600-second retrieval budget, then selects up to 20 files for the
separate GPT-6.1-sol reader. The end-to-end GPT-6.1-sol agent instead has 300
seconds for exploration, including tools and compaction, followed by at most
60 seconds for final reasoning and answer submission without further retrieval.
It uses official context compaction around 25,000 estimated input tokens and
skips compaction during the final 60 seconds of exploration. Claude Sonnet 5~\citep{todo69} uses
the same exploration and final-answer budgets with its provider-default effort.
Both end-to-end agents must submit at most 20 observed evidence paths.
All GPT generation and benchmark judging use medium reasoning effort.

\noindent\textbf{Runtime.}
The server has an AMD EPYC 7413 processor (24 cores, 48 threads) and four NVIDIA
RTX A6000 GPUs (48 GB each). The frozen dense manifest records PyTorch 2.5.1,
Transformers 4.57.3, FAISS 1.14.3, NumPy 1.26.4, normalized exact search, and
maximum-chunk-score document aggregation. This describes the host and software,
not a claim that every stage occupied all GPUs. LLM inference is remote API
inference; local host hardware does not specify serving hardware. Server Python
is 3.12.2 and server token accounting uses \texttt{o200k\_base}; the separate
corpus census uses the explicitly versioned protocol in Appendix~\ref{app:quality}.

\noindent\textbf{Gold-evidence reference.}
The gold-evidence reference covers 3,047 recorded sufficient file sets across 966
questions. Each set supplies full source documents to the same reader, without
reference answers, claims, or route labels. Selection maximizes Combined Score,
then correctness, completeness, and a stable route identifier. All reported
metrics come from the same selected answer. There are 356 questions with multiple
sets, and 146 route inputs exceed the standard evidence budget.

\subsection{Answer and Evidence Metrics}
\label{app:experiment-metrics}

\noindent\textbf{Answer judgments.}
Overall correctness is binary; completeness measures coverage of the reference
answer's subfacts. The judge evaluates the question, reference answer, candidate
answer, and required subfacts without system identity, returning correctness and
subfact-coverage judgments. Each
subfact has equal weight within its question; questions have equal weight in
all dataset averages. Supporting claims are intermediate evidence annotations,
not mandatory answer content. The final correctness prompt adapts the semantic
alignment criteria of EnterpriseRAG-Bench~\citep{sun2026enterpriserag}.
The full prompts and JSON output fields from the frozen evaluator appear in
Appendix~\ref{app:judge-prompts}.

\noindent\textbf{Combined Score.}
For each question we multiply binary correctness by subfact completeness, then
average the products. Thus an overall-correct answer covering three of four
subfacts receives 0.75; an overall-incorrect answer receives zero combined
credit. This is not the product of the two dataset-level averages.

\noindent\textbf{Alternative sufficient evidence.}
Recall@20 is the maximum recovered fraction across recorded sufficient file sets,
using the final 20 distinct selected paths. Sets are obtained from annotated claim routes and
support options, including accepted direct whole-question file routes. These
annotations do not exhaust all valid evidence in the corpus. All system and scale
comparisons use the same finalized evidence annotations and route-aware evaluator.
Minimum file and source counts are computed independently over the recorded
sufficient sets and may therefore be attained by different sets.

\noindent\textbf{Selected versus visible evidence.}
Recall@20 uses selected file paths. Selecting a supporting file
need not expose every relevant passage under a reader's evidence budget or an
agent's bounded reads. Agent diagnostics additionally score all observed paths
and all explicitly read paths; these sets are not constrained to 20 files.

\noindent\textbf{Completion and uncertainty.}
All seven reported full-corpus systems and the gold reference have 966 scored
questions. An agent that does not submit a valid answer within the 60-second
final-answer window receives zero answer credit. Claude has 215 such outcomes:
149 exploration loops ending without a submission, 39 refusals, and 27 final-answer
timeouts. These are retained in the 966-question denominator.
API infrastructure failures without valid outputs are treated as missing
evaluations rather than incorrect answers.
All 52 scheduled scale conditions are complete: 39 retrieval-pipeline conditions
and 13 agent conditions, totaling 50,232 scored question--condition pairs.

\subsection{Paired System and Corpus Comparisons}
\label{app:paired-comparisons}

\begin{figure}[htbp]
\centering
\includegraphics[width=\linewidth]{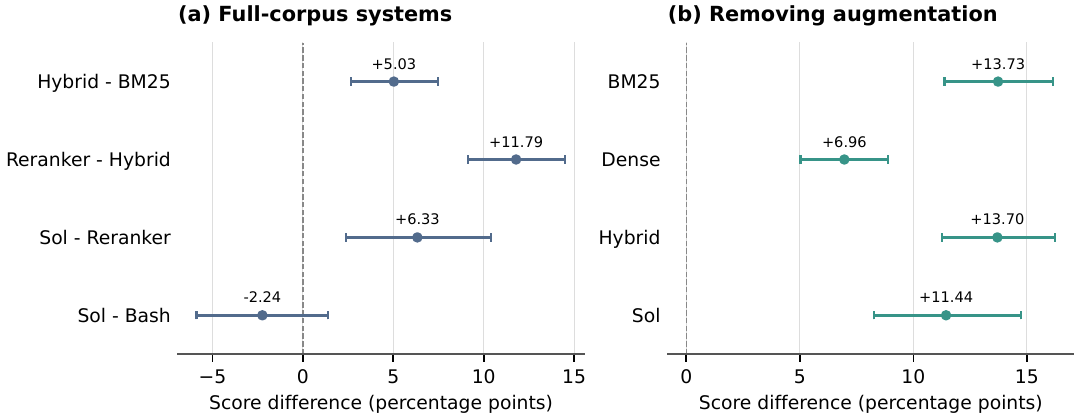}
\caption{Paired differences in Combined Score with 95\% percentile bootstrap intervals over 10,000 resamples of 966 questions. (a) Full-corpus system comparisons. (b) No augmentation minus full corpus. Positive values favor the first condition named.}
\label{fig:paired-intervals}
\end{figure}

We quantify uncertainty in selected full-corpus system differences and in the
score changes after removing augmentation. Figure~\ref{fig:paired-intervals}
uses 10,000 paired bootstrap resamples of question IDs, with fixed
analysis-specific seeds derived from 20260925, and
percentile 95\% intervals. These intervals describe question sampling variation,
not corpus-seed or repeated-generation variation.

\noindent\textbf{What the paired comparisons establish.}
Hybrid improves over BM25, reranking improves over Hybrid, and Sol improves
over Hybrid + Reranker. Removing augmentation improves all four tested systems,
with every corresponding interval above zero (Figure~\ref{fig:paired-intervals}).
These comparisons quantify the measured changes associated with evidence
selection and corpus composition.

\subsection{Question Dimensions and Performance}
\label{app:question-dimensions}

We examine whether system differences track the requested business content,
answer coverage, connections between artifacts, or business scope. The category
definitions, classification provenance, and full inventories appear in
Appendix~\ref{app:question-inventory}. Structural covariates use the same
recorded-evidence export as Appendix~\ref{app:experiment-diagnostics}.
Each analysis connects a question property to observed performance and then
checks the association with complementary comparisons.

\noindent\textbf{Sample sizes and uncertainty.}
Performance comparisons interpret a semantic category separately only when
it contains at least 50 questions; unrelated categories are not merged to
reach this threshold. The descriptive inventories in Figures~\ref{fig:question-taxonomy} and~\ref{fig:question-taxonomy-structure}
include all categories, irrespective of size.
Multi-label categories can overlap and need not sum to the dataset size.
The breakdowns include all eligible categories under their stated thresholds. The result
export also preserves smaller categories and the reported metrics. Comparisons
of systems within a category use paired question differences. Comparisons
between disjoint question groups resample the two groups independently.
Percentile 95\% intervals use 10,000 resamples with fixed analysis-specific seeds derived from 20260925. Intervals describe question-level sampling variation in the recorded responses.

\subsubsection{Business Content and Question Family}
\label{app:qd-family}

\begin{figure}[htbp]
\centering
\includegraphics[width=\linewidth]{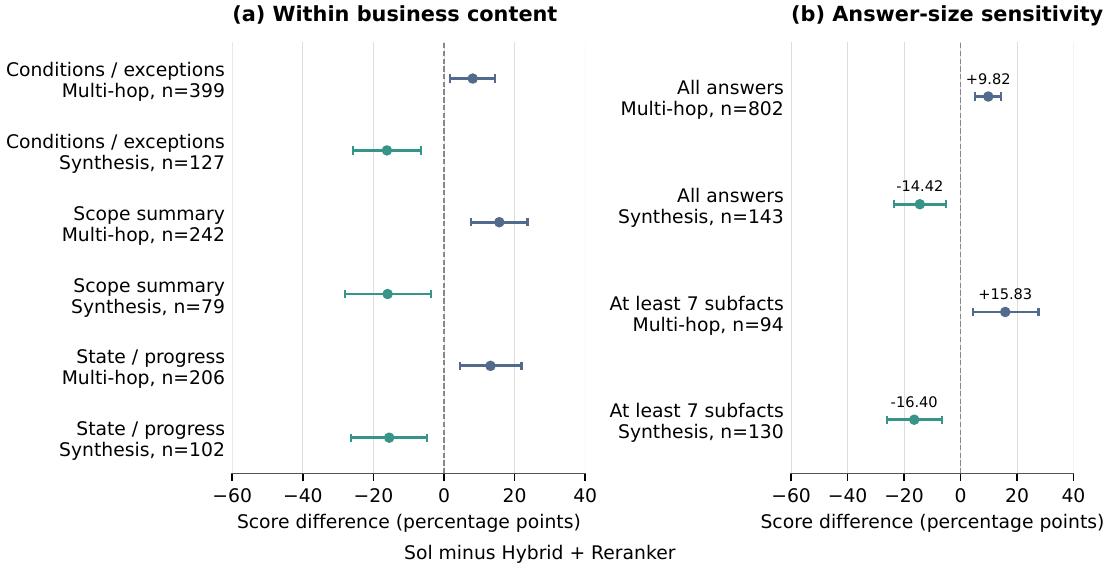}
\caption{Question-family differences under shared content labels and a
long-answer restriction. Points show Sol minus Hybrid + Reranker in Combined
Score, with paired 95\% bootstrap intervals. Positive values favor Sol.
Content labels can overlap; panel (b) gives question counts.}
\label{fig:qd-family-comparisons}
\end{figure}

\begin{figure}[htbp]
\centering
\includegraphics[width=\linewidth]{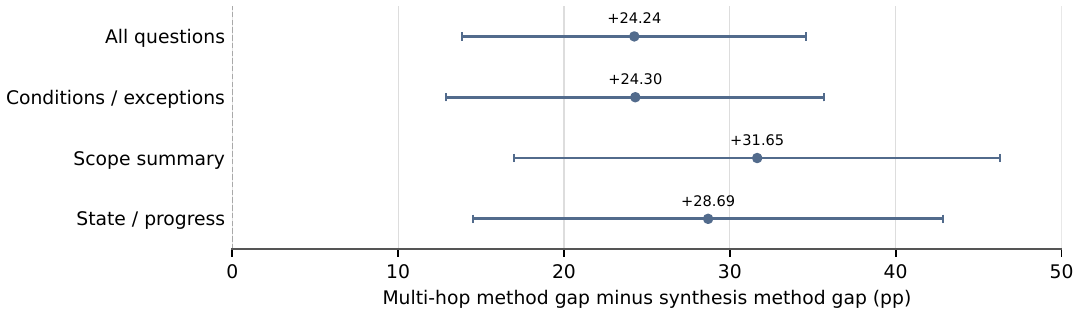}
\caption{Difference between the multi-hop and synthesis method gaps, in percentage points. Positive values indicate a larger Sol advantage on multi-hop questions. Intervals independently resample the two families; overlapping content labels are related comparisons, not independent replications.}
\label{fig:qd-family-interactions}
\end{figure}

\noindent\textbf{Method ordering within content labels.}
We first ask whether the Sol--Reranker ordering differs between question
families even when they request similar business content. Conditions and
exceptions, scope summaries, and state and progress are the
three content labels with at least 50 questions in each of the multi-hop and
synthesis families. For all three, Sol outperforms Hybrid + Reranker on
multi-hop questions and underperforms it on synthesis questions
(Figure~\ref{fig:qd-family-comparisons}a). Sol leads on multi-hop by
8.13--15.66 points, while Hybrid + Reranker leads on synthesis by
15.53--16.18 points; all six paired intervals exclude zero.
The corresponding changes in the method
gap range from 24.30 to 31.65 percentage points
(Figure~\ref{fig:qd-family-interactions}). Because content labels overlap,
these comparisons provide related views of the same benchmark rather than
independent replications. They show that family-specific method differences
also arise within similar requested business content.

\noindent\textbf{Answer-size sensitivity.}
Restricting reference answers to at least seven subfacts leaves 94 multi-hop
questions and 130 synthesis questions. Sol exceeds Hybrid + Reranker by
15.83 points on the former and falls below it by 16.40 points on the latter
(Figure~\ref{fig:qd-family-comparisons}b). The broad groups still differ in mean subfact count (10.56 versus 16.32),
so the restriction does not equate answer size exactly. A separate regression on all 945 multi-hop and
synthesis questions uses the within-question score difference between Sol
and Hybrid + Reranker as the response. With the count and length covariates
specified below, the synthesis coefficient is $-38.46$ points, with HC3
95\% interval $[-55.26,-21.66]$. These checks retain the family association
while accounting for measured answer-size and evidence differences; the
question families are not randomized conditions.

\subsubsection{Answer Content, Correctness, and Coverage}
\label{app:qd-answer-size}

\begin{figure}[htbp]
\centering
\includegraphics[width=\linewidth]{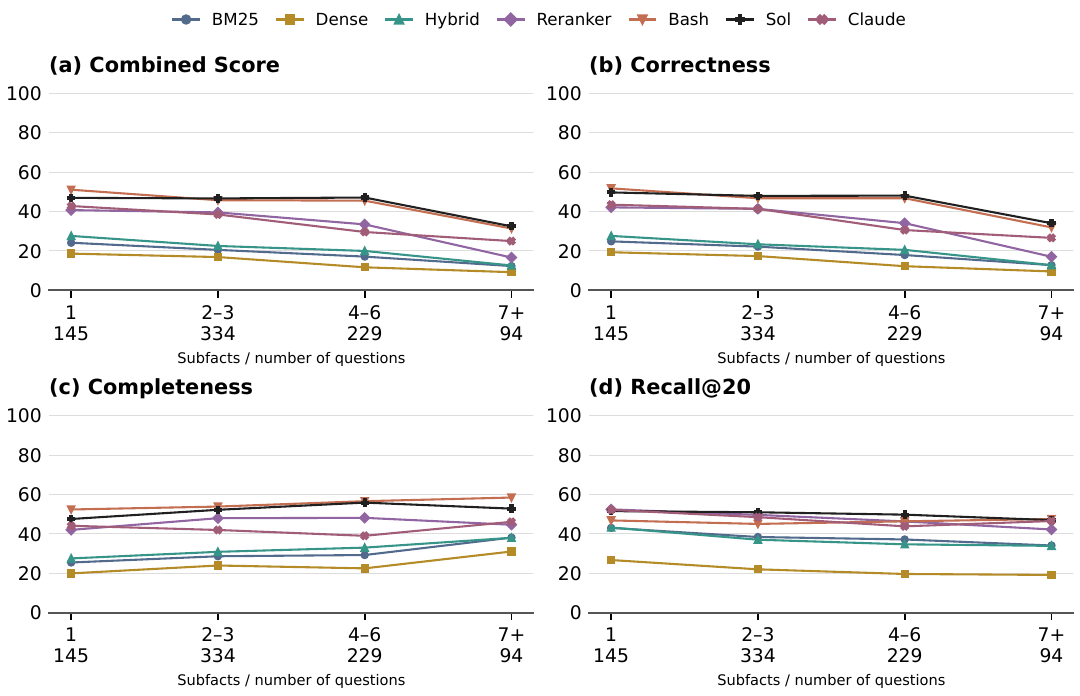}
\caption{Answer and evidence metrics by reference-answer subfact count within 802 multi-hop questions. Every panel uses the same bins, system styles, and 0--100 scale. Tick labels give subfact bins and question counts; lines connect descriptive groups of different questions.}
\label{fig:qd-answer-load}
\end{figure}

We next ask whether longer required answers are associated with lower
whole-answer correctness, lower fact coverage, or both. Within the multi-hop
family, reference-answer subfact bins of 1, 2--3, 4--6,
and 7+ contain 145, 334, 229, and 94 questions. Sol's Combined Score is
46.90, 46.61, 47.07, and 32.46 across these bins, while completeness is
47.59\%, 52.25\%, 55.90\%, and 52.85\%. Hybrid + Reranker's score is
40.69 for single-subfact answers and 16.63 for the 7+ group, with completeness
of 42.07\% and 44.68\%, respectively.
Figure~\ref{fig:qd-answer-load} retains all seven systems and evidence metrics.

\noindent\textbf{Covariate analysis.}
Within multi-hop questions, we fit descriptive linear regressions with
log-base-two reference-answer subfact count and question-word count,
supporting-file bins of 1--2, 3, 4, 5, and 6+, and source-count bins of
1, 2, and 3+. Each model includes an intercept, with the smallest count
bins as references. Coefficients use HC3 heteroskedasticity-robust standard
errors and asymptotic normal 95\% intervals. A one-unit increase in the
log subfact predictor corresponds to doubling the annotated count.
These regressions describe conditional associations within this benchmark.

\begin{figure}[htbp]
\centering
\includegraphics[width=\linewidth]{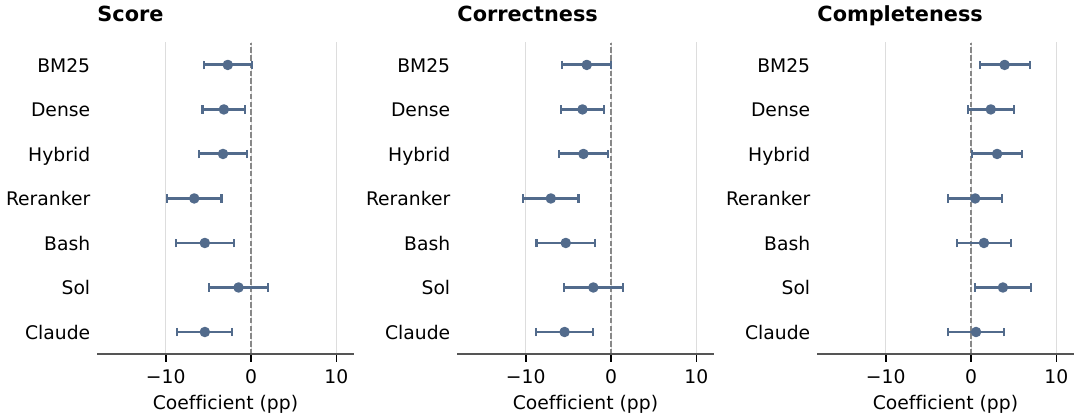}
\caption{Association with doubling the answer-subfact count: coefficients and HC3 95\% intervals for Score, correctness, and completeness. All models use the 802 multi-hop questions. Models include file-count and source-count bins and log question length.}
\label{fig:qd-answer-adjusted}
\end{figure}

The score coefficient for subfact count is negative for all seven systems.
For Sol, it is $-1.47$ points per doubling $[-4.89,1.94]$; the correctness
coefficient is $-2.08$ $[-5.57,1.40]$, and the completeness coefficient is
$+3.73$ $[0.47,6.99]$
(Figure~\ref{fig:qd-answer-adjusted}).
Subfact count depends on annotation granularity as well as answer content.
Furthermore, Combined Score assigns zero credit when correctness is zero,
even if some subfacts are covered. The observed separation therefore motivates
reporting whole-answer correctness alongside fact coverage. Assigning it to
a particular retrieval or interpretation failure requires evidence inspection.

\subsubsection{Connections Between Artifacts}
\label{app:qd-time}

\begin{figure}[htbp]
\centering
\includegraphics[width=\linewidth]{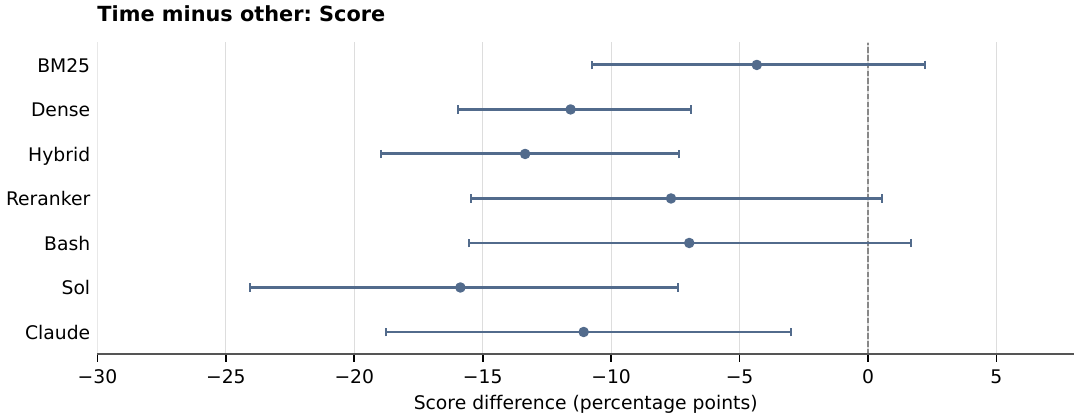}
\caption{Time as an intermediate selector in multi-hop questions. Time-labeled minus other-question Score differences and independent-group 95\% bootstrap intervals (151 versus 651 questions). These are descriptive group comparisons.}
\label{fig:qd-time-raw}
\end{figure}

\noindent\textbf{Time as an intermediate selector.}
This analysis asks whether selecting evidence through an intermediate time
value is associated with lower performance after accounting for measured
question characteristics. A time-connection label records a time value passed from one dependency step
to a later selection. An incidental date in the question does not establish
such a connection. The 151 time-labeled multi-hop questions have lower mean
scores than the other 651 questions for all seven systems, with uncertainty
varying by system (Figure~\ref{fig:qd-time-raw}). Sol's difference is $-15.87$
points $[-24.06,-7.39]$, and Claude's is $-11.07$ $[-18.78,-3.00]$.
The time-labeled group has more recorded supporting files on average,
4.21 versus 3.15, and more answer subfacts, 4.39 versus 3.67.

\noindent\textbf{Adjustment for question characteristics.}
We add the time-connection indicator to the covariate model above, then
replace file-count bins with shortest-recorded-claim-route bins as a
sensitivity check. A third model retains file counts and includes the other
six connection indicators, cross-scope status, and primary business-question
type, with identification as its reference. These specifications use the
same saved classifications and outcomes.

\begin{figure}[htbp]
\centering
\includegraphics[width=\linewidth]{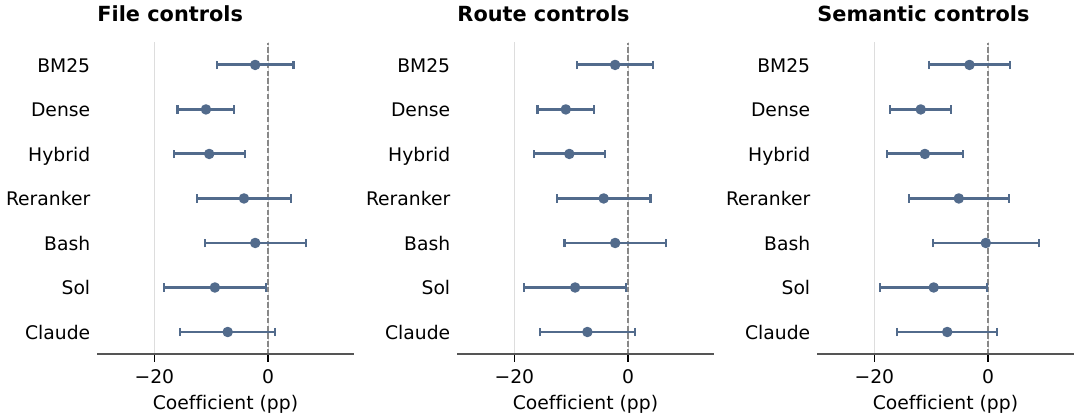}
\caption{Adjusted time-connection coefficients and HC3 95\% intervals. Models use all 802 multi-hop questions. File controls use file-count bins; route controls substitute claim-route bins; semantic controls add other connections, scope, and primary type. Every model includes source bins and log answer-subfact and question-word counts.}
\label{fig:qd-time-adjusted}
\end{figure}

For Sol, the time coefficient with file-count controls is $-9.36$ points
$[-18.28,-0.43]$, and the route-count version is $-9.32$
$[-18.23,-0.41]$. Figure~\ref{fig:qd-time-adjusted} reports all systems
and specifications, including the joint semantic controls. The following
analysis assesses the seven connection coefficients with multiple-comparison
correction.

\begin{figure}[htbp]
\centering
\includegraphics[width=\linewidth]{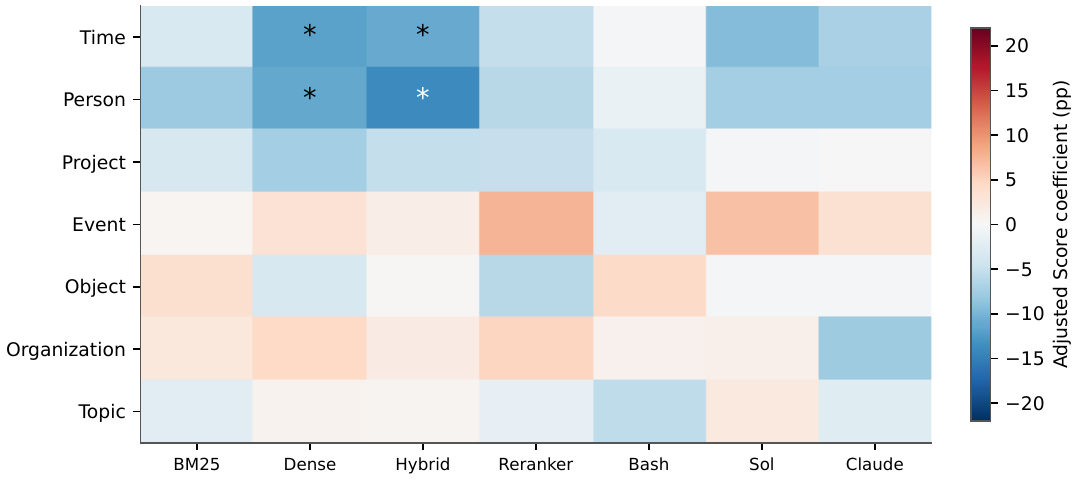}
\caption{Joint connection-type coefficients in Combined Score percentage points, using the semantic-control model. The shared diverging scale centers on zero. Asterisks mark Holm-adjusted $p<0.05$ across seven connections within each system; unmarked cells do not establish a difference.}
\label{fig:qd-connection-coefficients}
\end{figure}

\noindent\textbf{Joint connection-type comparisons.}
We retain all seven connection coefficients from the semantic-control model,
and apply Holm correction across these seven coefficients separately for
each system. Sol's time association in all multi-hop questions has an adjusted
$p$ value of 0.317; Claude's is 0.660. Figure~\ref{fig:qd-connection-coefficients}
shows the complete coefficient comparisons. The raw time-group differences are therefore weaker after joint adjustment
and multiple-comparison correction for these two agents. The labels and comparisons concern
connections between records; they do not measure every form of reasoning
about dates, timelines, or evolving business states.

\subsubsection{Business Scope}
\label{app:qd-scope}

\begin{figure}[htbp]
\centering
\includegraphics[width=\linewidth]{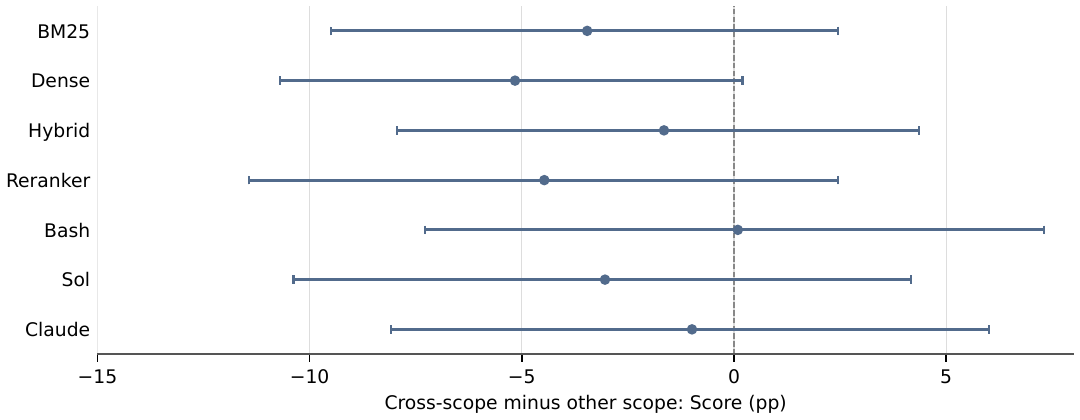}
\caption{Cross-scope (546) minus other-scope (256) multi-hop questions: Combined Score differences and independent-group 95\% bootstrap intervals. Every interval includes zero, so these comparisons do not establish a difficulty ordering by scope.}
\label{fig:qd-scope-comparison}
\end{figure}

\noindent\textbf{Scope describes coverage without establishing a difficulty ordering.}
Among multi-hop questions, 546 have a cross-scope label and 256 have other
scope labels. Sol scores 44.16 and 47.20, respectively; the difference is
$-3.04$ points $[-10.38,4.17]$ (Figure~\ref{fig:qd-scope-comparison}). The scope label indicates that the annotated route traverses separate
business matters. Similar group scores suggest that scope alone is insufficient
to order question difficulty.

\subsection{Evidence Acquisition and Answer Outcomes}
\label{app:experiment-diagnostics}

We ask how recorded evidence requirements and actual evidence acquisition
relate to answer outcomes. Aggregate comparisons locate differences; the
following case studies inspect the visible evidence needed to interpret them.

\noindent\textbf{Question groups.}
The following analyses group questions by their recorded family, minimum-file,
minimum-source, and shortest-claim-route annotations. The final analysis distinguishes 802 multi-hop, 143 synthesis, and 21
single-file questions. The last group originated in multi-hop construction but
has a recorded sufficient single-file route. Route length counts
annotated reasoning claims, not the number of reasoning operations performed by
a model. Source comparisons within file-count strata reduce one source of
confounding but do not control question content, answer length, or activity type.
For each evidence-count breakdown, we pool adjacent count categories in ascending
order until a group contains at least 50 questions, merging any smaller remaining
tail into the preceding group. The bins depend only on sample counts and are
shared across systems; every breakdown retains all 966 questions. Within-file
source comparisons display only cells with at least 50 questions. The result
export retains the unpooled groups and all source cells.

\noindent\textbf{Question-family differences in answer coverage.}
Table~\ref{tab:groups-task_type} separates the benchmark's two information
requirements. For multi-hop questions, completeness is 52.52\% for Sol
versus 46.59\% for Hybrid + Reranker; on synthesis questions, it is 62.19\%
versus 79.99\%. The reversal therefore extends to answer coverage.
Iterative search can use an
intermediate finding to redirect the next search, while synthesis also requires
retaining coverage of all requested components. Case~4 in
Appendix~\ref{app:case-studies} exhibits a specific missing read behind incomplete
responsibility coverage in the retrieval pipeline, while Sol reads all requested
components. It illustrates one mechanism compatible with these
group results; the aggregate gap includes other questions and failure behaviors.

\begin{figure}[htbp]
\centering
\includegraphics[width=\linewidth]{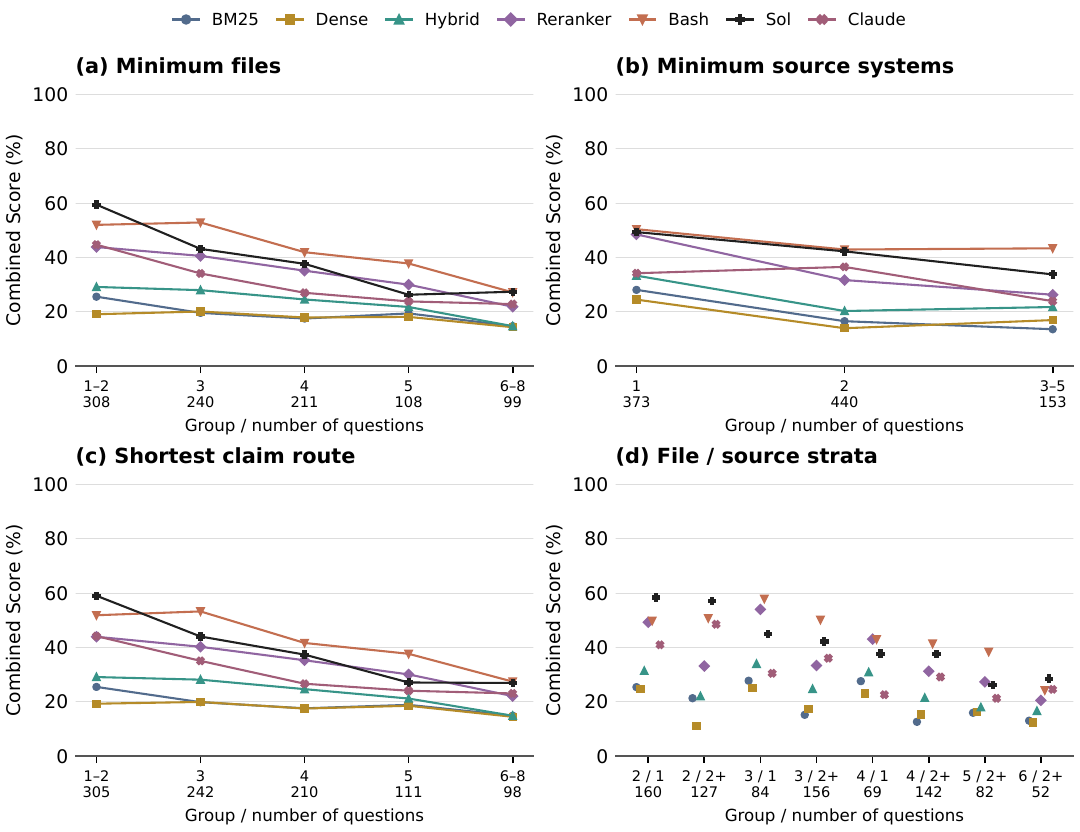}
\caption{Combined Score (percent) across evidence requirements for all seven systems.
Panels (a)--(c) pool adjacent count categories until each group has at least 50
questions; each panel retains all 966 questions. Panel (d) shows source-count
strata with at least 50 questions; the export retains all smaller cells.
File and source minima are computed independently. Tick labels give group counts; all 147 scores are plotted on the same
0--100 scale, with exact values retained in the result export. Reranker denotes Hybrid + Reranker,
Bash denotes Bash Agent, Sol denotes GPT-6.1-sol, and Claude denotes Claude Sonnet 5.
These descriptive groups contain different questions, rather than controlled
changes to one question.}
\label{fig:evidence-groups}
\end{figure}

\noindent\textbf{Evidence counts describe requirements at different granularities.}
\label{app:evidence-counts}
Panels (a)--(c) of Figure~\ref{fig:evidence-groups}
describe performance across the pooled evidence-count groups. Minimum file count measures
how many exported units a recorded sufficient set needs, while claim count
measures annotated statements in a route. Each group contains different questions,
requested facts, and candidate evidence. These breakdowns describe associations
with recorded evidence requirements; they do not isolate the effect of adding
a file or a reasoning step to the same question.

Within the two-file stratum, Hybrid + Reranker scores 49.27 for single-source
questions and 33.11 for questions requiring at least two sources, whereas Sol
scores 58.35 and 57.20. Source count captures distribution across systems;
it does not specify how clearly their records are linked or how much competing
information surrounds them. Moreover, the minimum-file and minimum-source
annotations can be witnessed by different sufficient sets. The observed
method-dependent direction supports reporting source distribution separately
from answer difficulty. The benchmark's cross-source setting is represented
by the need to find and connect applicable records, whose difficulty also
depends on the particular relationships and competing evidence.

\noindent\textbf{Agent evidence sets.}
Observed paths, explicitly read paths, and final selected paths are distinct
evidence sets. Search results can expose useful passages without an explicit
file read, so these sets are not successive containment stages. Their metrics
should not be interpreted as full-document comprehension.

\subsection{Case Studies of Evidence Acquisition and Interpretation}
\label{app:case-studies}

We inspect six Open questions using saved answers, actual tool returns or reader
inputs, and the evaluation-corpus artifacts. The cases distinguish a returned
file path, a visible supporting passage, and evidence actually used in an answer.
Cases 1--3 examine identity links and evidence acquisition, Cases 4--5 examine
coverage and subsequent updates, and Case 6 examines scope selection when the
applicable evidence is already visible. Question descriptions are shortened for
readability; verification summaries accompany the paper in
\path{results/2026-10-18/open-cases.json}. Cases illustrate observable behaviors,
not their frequency. A missing annotated supporting file alone does not establish
failure: we also examine visible content and the resulting answer.

\subsubsection{Acquiring and Connecting Evidence}

\noindent\textbf{Case 1: Identifying the person does not recover the requested contribution.}
\label{app:case-person}
Question \texttt{multihop/run-000025} asks how the day-to-day delivery lead of
an integration-readiness increment contributed to a resolution-status intake
review. A calendar record identifies Ava Moore as the lead for May 29--November
4, 2026. Her review document states that she contributed from a
solutions-coordination perspective and tracked how status meanings carried
into follow-up reporting, particularly while reimbursement remained open.
The GPT-6.1-sol agent reads the calendar record and correctly identifies Ava.
It then reads an intake-review email addressed to her whose substantive
contribution belongs to Eric Huang: a quality-assurance perspective and
verification-status tracking for open retesting. The answer correctly avoids
attributing Eric's contribution to Ava, but declares Ava's requested perspective
and tracked relationship unverified. It covers one of three answer subfacts
and receives zero correctness. The missing evidence concerns the identified
person's contribution, rather than an unresolved identity.

\noindent\textbf{Case 2: Search excerpts do not provide complete action coverage.}
\label{app:case-unread}
Question \texttt{multihop/run-002422} follows the initial commitment owner of
Unified Entitlement Service Rollout to a constrained subproject and separate
operator-visibility work during August 20--December 24, 2026. It asks what the
same person did to maintain support and rollback boundaries. Sol identifies
Tariq Hariri, the subproject, and the work titled \emph{Operator visibility
becomes a bounded runbook decision path}. The two relevant Google Workspace
documents appear in its search returns and are cited in the answer, but are
absent from its explicit-read paths. The answer says Hariri kept the boundaries
current without specifying that he mapped escalation and rollback conditions
to operator-visible states and flagged unavailable knowledge. It covers three
of five subfacts and receives zero correctness. The observable gap is between
recovering the identifiers and covering the requested actions; the presence of
a cited path does not imply that its full contents were read.

\noindent\textbf{Case 3: A correct answer can leave the annotated connection unresolved.}
\label{app:case-comment}
Question \texttt{multihop/run-000028} asks which team retained responsibility
for routine product-support intake after Operations accepted a bounded handoff
for a project operationalized by a customer-assistance program. Sol answers
Tier 1 Support, matching the reference, and receives full correctness and
completeness. It cites a verification document describing the normal Tier 1
path and a related handoff review distinguishing ordinary intake from
restricted compliance-sensitive routing. The answer also explicitly states
that it could not independently verify the exact program/project identity or
Operations acceptance record. Its final evidence selection does not complete
an annotated sufficient set. This case separates correct requested answer
content from recovery of the recorded intermediate connections; it does not
establish that every step was independently verified by the model.

\subsubsection{Covering Responsibilities and Following Updates}

\noindent\textbf{Case 4: Responsibility coverage differs with the acquired evidence.}
\label{app:case-coverage}
Question \path{aggregate/v12_143/agg-000452} asks for the duties of Samuel
Wells, Nicholas Perkins, and Liam Anderson during assembly of the
cross-deliverable evidence trace for a dashboard and export reliability
baseline. Samuel links candidate standards to measurements, interpretations,
and evidence or identified gaps, and integrates the governed handoff trace.
Nicholas carries open dependencies and ownership exceptions into distinct
exception-map entries. Liam preserves priority, exclusion, and deferral
rationales, links scope decisions to affected criteria or assumptions, and
keeps deferred hardening distinct from delivered work.
Hybrid + Reranker selects the documents for Samuel and Nicholas but not Liam's
scope-decision document. Its answer omits Liam's detailed rationale and mapping
duties, covers 65\% of the subfacts, and receives zero correctness. Sol explicitly
reads all three documents, covers the requested duties completely, and receives
full credit. The contrast locates a specific coverage gap in the retrieval
pipeline without treating synthesis failure as universal across systems.

\noindent\textbf{Case 5: Some later updates are found, but coverage remains incomplete.}
\label{app:case-time}
Question \path{aggregate/v12_143/agg-000249} asks what payment-specialist
capacity risk remained at closeout and how its impact was bounded across the
affected integrations. Sol reads the January 23, 2026 discussion of pending
capacity allocation, a closeout document, and the February 21 Slack update.
It correctly reports a continuing capacity constraint bounded to four payment
integrations and adjusted support touchpoints for two non-Tier 1 deployments.
It does not acquire the February 6 update recording protected but still limited
allocations for two Tier 1 dependencies and two intervention owners.
The answer receives correctness credit but covers only four of six subfacts.
Unlike an incorrect final-state account, this is incomplete coverage: reading
some later updates establishes the broad closeout while leaving particular
allocations and ownership details missing.

\subsubsection{Using Evidence Within the Required Business Scope}

\noindent\textbf{Case 6: Visible evidence is used under the wrong scope.}
\label{app:case-scope}
Question \texttt{multihop/run-006139} uses Cedar \& Finch's signed rollout
agreement to identify an authorized project, then asks which partner and
region remained below its quality threshold. Hybrid + Reranker's reader input
includes \emph{SummitBridge Regional Approval Context}, connecting the agreement
to Partner-Led Standard Deployment Expansion, and Jira \texttt{REL-467815},
identifying Pinecone's North American deployments as below threshold. It also
includes \emph{Customer-Led Rollout Support: Regional Quality Review}, which
reports a similar finding for Summit Ridge in Australia and New Zealand under
a separate Sales Enablement workstream. All three are untruncated; the target
Jira issue is at rank 4 and the project-link document at rank 10.
The reader selects Summit Ridge in Australia and New Zealand and cites the
customer-led review, receiving zero correctness. The project link and applicable
answer were already visible, so this is a wrong-scope interpretation rather
than a missing-passage case. Sol instead reads the target Jira issue and its
project-authorization link, answers Pinecone in North America, and receives
full credit.

Across these cases, evidence retrieval and reasoning interact throughout
answering: identifying a person determines which contribution to inspect,
recognizing a missing responsibility identifies what remains to be read, and
following updates determines which state answers the question. Once necessary
passages are visible, the system must still maintain the business scope that
connects them. These observations motivate joint inspection of acquisition
traces and answer content alongside aggregate file-level metrics.

\subsection{Resource Use}
\label{app:resource-use}
\label{sec:resource-use}

\begin{figure}[htbp]
\centering
\includegraphics[width=\linewidth]{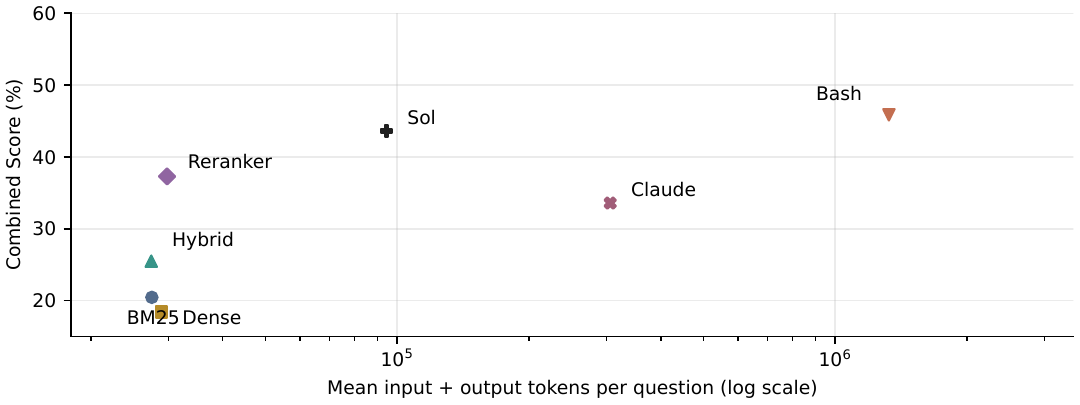}
\caption{Combined Score versus mean successful-call input plus output tokens,
including cached inputs and compaction. The horizontal axis is logarithmic.
Judging and offline construction, embedding, and indexing are excluded.
All seven systems are included. These points compare complete system
configurations, with different models and budgets, rather than a controlled
change in token allowance.}
\label{fig:evidence-cost}
\end{figure}

We examine the inference cost of the measured performance and whether selected
evidence reaches the reader within its budget. These comparisons characterize
the complete system configurations used in the benchmark
(Figure~\ref{fig:evidence-cost}).

\noindent\textbf{Resource accounting.}
Table~\ref{tab:answering-efficiency} counts generation input and output tokens
from saved successful calls, including compaction and cached input when reported.
It excludes judging and offline construction, embedding, and indexing. Model
calls are recorded agent turns plus the separate reader call where applicable;
Claude calls count saved generation responses, excluding token-count requests.
Its costs cover the saved attempts underlying the evaluated answers, including
refusals and timeouts, but exclude discarded earlier attempts.
Tool calls are recorded invocations. Failed calls without usage reports are not
imputed. These are logical per-question costs, not a billing reconciliation.
Pipeline duration is the reader's recorded duration; the corresponding batch or
reused retrieval stages do not provide a comparable fresh end-to-end latency.
Bash duration adds its per-question retrieval and reader durations; GPT-6.1-sol
and Claude durations include exploration, compaction, and answer submission. Comparisons
must retain these timing boundaries and the different agent time budgets.

\noindent\textbf{Reading budgets and system configurations.}
Sol uses about three times the mean input-plus-output tokens of Hybrid + Reranker
and obtains a higher overall score, but a lower synthesis score. Bash uses about
14 times Sol's tokens and obtains a higher overall score. Cumulative input includes
repeated context and cached tokens, so these ratios describe inference traffic
rather than the quantity of distinct enterprise evidence read. The runs combine
different models, retrieval interfaces, exploration budgets, and compaction
policies; their costs characterize the complete evaluated systems. A controlled
budget comparison would hold these choices fixed. The resource measurements cover
all seven systems in Table~\ref{tab:answering-efficiency}. Claude's 35,203 saved
generation responses across 966 questions yield a mean of 306,447 input-plus-output
tokens per question, including cache reads and cache creation.

\begin{table}[htbp]
\centering\small
\setlength{\tabcolsep}{3.5pt}
\caption{Resource records for 966 questions: mean successful-call inference tokens and calls; median / P90 seconds. Pipeline durations cover the reader; Bash includes retrieval and reader; Sol and Claude include exploration, compaction, and answering.}
\label{tab:answering-efficiency}
\begin{tabularx}{\linewidth}{@{}Xrrrrr@{}}
\toprule
System & Input & Output & Calls & Tools & Seconds \\
\midrule
BM25 & 27,041 & 497 & 1.0 & 0.0 & 11.2 / 29.2 \\
Dense & 28,492 & 482 & 1.0 & 0.0 & 11.5 / 32.6 \\
Hybrid & 26,928 & 524 & 1.0 & 0.0 & 12.6 / 36.1 \\
Hybrid + Reranker & 29,323 & 502 & 1.0 & 0.0 & 13.6 / 39.2 \\
Bash Agent & 1,322,055 & 4,387 & 20.5 & 32.7 & 499.7 / 609.0 \\
GPT-6.1-sol & 92,777 & 1,782 & 8.8 & 16.5 & 331.5 / 355.0 \\
Claude Sonnet 5 & 292,140 & 14,307 & 36.4 & 31.3 & 200.5 / 331.5 \\
\bottomrule
\end{tabularx}
\end{table}

\begin{figure}[htbp]
\centering
\includegraphics[width=\linewidth]{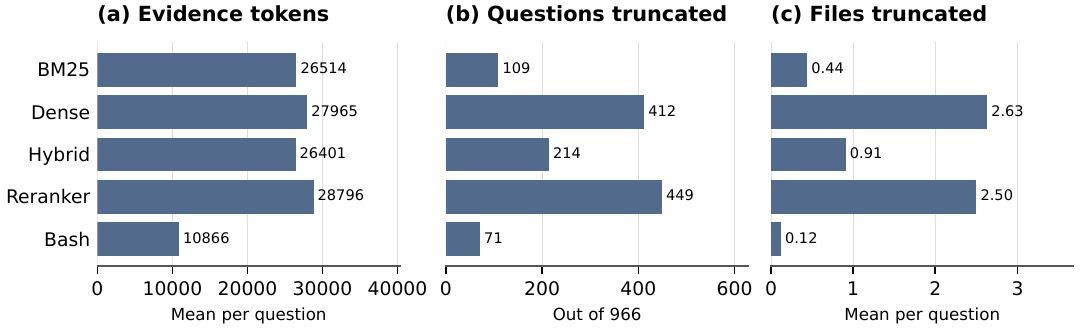}
\caption{Reader evidence volume and truncation on 966 questions. Panels separate mean packed evidence tokens, questions with any truncation, and mean selected files truncated per question. Truncation describes packed inputs, not whether a missing reference fact caused an answer error.}
\label{fig:reader-visibility}
\end{figure}

The GPT-6.1-sol agent reports a mean of 51,829 cached input tokens per question,
and Bash reports 1,051,070; both are already included in their input totals.
Figure~\ref{fig:reader-visibility} reports the evidence actually packed for each
reader and how often selected files were truncated. Reranker and Dense
inputs truncate selected files for 449 and 412 questions, respectively, compared
with 71 for Bash. The Reranker still outperforms Dense, so truncation frequency
alone does not explain their answer-quality difference; passage-level inspection
is needed to determine whether omitted content mattered.

\subsection{Corpus Composition and Scale Conditions}
\label{app:scale-protocol}

We separate the effects of background volume and question-conditioned corpus
composition while retaining annotated support. Three sampling policies vary
these factors differently, allowing comparisons at both equal file counts and
the full-corpus endpoints.

The protected set contains the annotated supporting files and explicit scope
references. Nine files also belong to the augmentation set; protection takes
precedence, so they remain in every condition. The no-augmentation condition
therefore removes 14,126 unprotected augmentation files and retains 795,044 files,
including evidence-grounding additions and revisions. Nested subsets use seed
20260924. Fixed augmentation retains all augmentation files and samples the
remaining background; joint sampling draws from all unprotected files.
At a fixed total count, retaining more
augmentation files necessarily leaves fewer other background files; the two
curves therefore compare composition as well as the presence of close competitors.
BM25 corpus statistics are rebuilt for each subset, and dense retrieval and
agent tools are restricted to the selected files. No-augmentation subsets
sample the remaining company background while retaining the protected set.
All policies use 50k, 100k, 200k, and 400k files, including protected files.
Fixed augmentation retains all 14,135 augmentation-origin files at every size.
Full endpoints contain 795,044 files in the no-augmentation condition and
809,170 otherwise. Sampling fixes the total file count.

\begin{figure}[htbp]
\centering
\includegraphics[width=\linewidth]{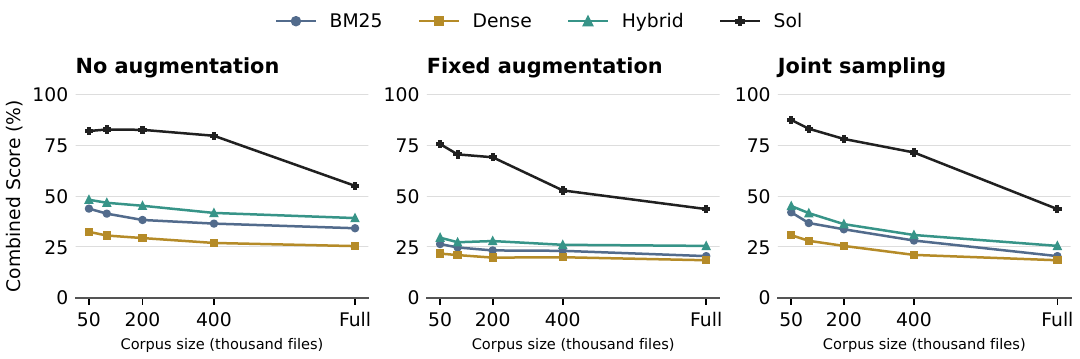}
\caption{Corpus scale and composition on 966 questions per condition.
Columns compare no augmentation, fixed augmentation, and joint sampling;
each panel shows Combined Score on a common 0--100 scale.
All four systems and all measured sizes are shown. The full endpoints contain
795,044 files without augmentation and 809,170 files otherwise; the latter
reuse the main evaluation runs. File counts are fixed, while token volume can
vary. Lines connect the nested corpus subsets.}
\label{fig:scale-enrichment}
\end{figure}

\begin{figure}[htbp]
\centering
\includegraphics[width=\linewidth]{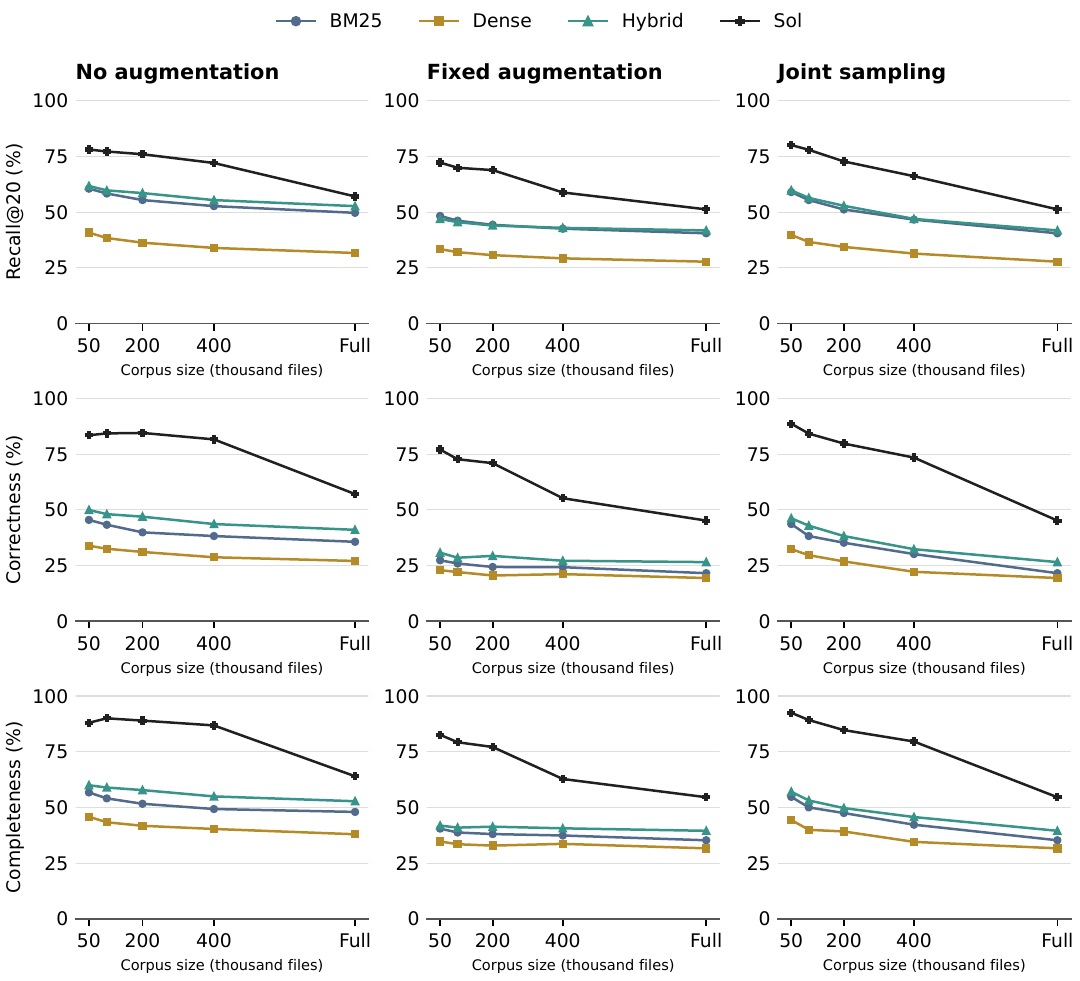}
\caption{Additional scale metrics for the same 966 questions and corpus subsets as Figure~\ref{fig:scale-enrichment}. Rows show Recall@20, correctness, and completeness; columns distinguish the three sampling policies. All panels use a 0--100 scale. Full endpoints reuse main runs. Lines connect the measured corpus conditions.}
\label{fig:scale-additional}
\end{figure}

All 39 reduced-corpus retrieval-pipeline conditions and 13 agent
conditions are complete, totaling 50,232 scored question--condition pairs.
The agent covers every fixed-augmentation and joint-sampling subset, the full
no-augmentation corpus, and all four no-augmentation subsets. Figures~\ref{fig:scale-enrichment} and~\ref{fig:scale-additional}
report all four metrics. Each full-corpus endpoint uses the corresponding
full run. Identical reader inputs can share an answer and judgments across
conditions.

\noindent\textbf{Background scale without local augmentation.}
The no-augmentation subsets separate background volume from the presence of
question-conditioned additions. Hybrid scores 48.21, 46.71, 45.25, and 41.71
at 50k, 100k, 200k, and 400k files, respectively, and 39.19 at 795,044 files.
Sol scores 82.03 at 50k, 82.79 at 100k, 82.62 at 200k, 79.69 at 400k,
and 55.04 at the full no-augmentation size. These conditions retain the shared company history and grounding changes
while removing unprotected augmentation. Their measured endpoints show that a larger
background can reduce performance even without the local additions. Together,
the three sampling policies characterize background volume, local competition,
and their combination within the same constructed company.

\noindent\textbf{Equal file counts expose composition effects.}
At equal corpus sizes, fixed augmentation retains the entire augmentation set,
whereas joint sampling distributes the unprotected slots across background and
augmentation files. Hybrid scores 29.55 and 45.13 under the two policies at 50k
files, and 26.03 and 30.86 at 400k files. The two policies consequently answer
different questions. Fixed augmentation varies the wider background while
retaining the full local candidate set. Joint sampling grows the wider
background and local candidates together. Their difference at the same size
measures corpus composition, with both the number of close alternatives and
the amount of other background changing.

\noindent\textbf{Contribution of local augmentation.}
The shared company history provides recurring people, activities, and changing
states; augmentation develops competing artifacts around specific questions.
Removing unprotected augmentation raises Combined Score from 20.46 to 34.19 for BM25, 18.43
to 25.39 for Dense, 25.49 to 39.19 for Hybrid, and 43.60 to 55.04 for Sol.
The gains are 13.73, 6.96, 13.70, and 11.44 points, with paired intervals excluding
zero (Figure~\ref{fig:paired-intervals}). Thus a small share of files has a large effect
on answer quality. This is the
measured contribution of the local construction stage: alternatives close to
the question change which records must be distinguished and selected.

Both conditions retain the shared company history and evidence-grounding
additions and revisions, so the comparison measures the effect of unprotected augmentation within the
same company environment. Remaining errors show that searching and using
the retained evidence remain challenging.

\noindent\textbf{Larger corpora need not produce monotonic answer scores.}
Under joint sampling, Hybrid's score decreases from 45.13 at 50k to 30.86 at
400k. Under fixed augmentation, it changes from 29.55 to 26.03, with most local
competition already present at the smallest size. Other curves have local
reversals: Sol rises from 82.03 at 50k to 82.79 at 100k without augmentation.
Protected supporting
files remain available in every subset. Additional background changes the
candidate rankings, lexical corpus statistics, and potentially the availability
of unannotated useful evidence. Answer generation adds another source of
variation. File count characterizes the search environment alongside composition and
measured evidence access; these factors jointly influence performance.

\noindent\textbf{Coverage declines alongside answer quality.}
Figure~\ref{fig:scale-additional} separates partial evidence recovery,
whole-answer correctness, and answer completeness. Without augmentation,
Sol's Recall@20 falls from 78.09\% at 50k files to 57.03\% at full scale,
while completeness falls from 87.98\% to 63.98\%. With joint sampling,
the corresponding 50k-to-full changes are 80.08\% to 51.23\% in recall
and 92.46\% to 54.57\% in completeness. The growing search environment
therefore accompanies losses in both selected evidence and reported facts.
Fixed augmentation starts from a harder small-corpus condition, so its flatter
curves should be interpreted together with composition rather than as immunity
to scale. These curves describe how evidence recovery and answer coverage change together.
Exact values for every condition and metric remain in the published result
exports and the source tables.

\subsection{Reader and Judge Sensitivity}
\label{app:reader-judge}

This analysis measures how answer generation and scoring affect results when
retrieval and visible evidence are held fixed.

\noindent\textbf{Fixed-evidence design.}
We cross GPT-6.1-sol (medium) and Claude Sonnet 5 (provider default) as readers
and judges using saved Hybrid + Reranker inputs. Each judge comparison uses
the same saved answers; each reader comparison holds the questions and judge
fixed. Reader and judge output limits are 16,384 and 4,096 tokens, with a
240-second transport timeout. Accepted reference-answer variants are evaluated
separately without combining their subfacts. The GPT/GPT reference in this
separately scored analysis is 37.28.

\noindent\textbf{Paired judge comparisons.}
On the 918 GPT answers scored by both judges, replacing GPT with Claude changes
Combined Score from 37.73 to 40.49: a difference of $+2.76$ points with paired
95\% interval $[1.15,4.35]$. On 867 Claude answers, the scores are 31.96
and 36.09, a difference of $+4.14$ points $[2.63,5.69]$. Binary correctness
agreement is 91.29\% and 92.39\%, respectively. Each row compares judges on the same answers, with sample sizes determined by
the available judgments.

\noindent\textbf{Paired reader comparison.}
With GPT as the fixed judge, the same 875 questions with graded answers from both readers yield scores of 38.41 for the GPT reader and 32.46 for Claude.
The Claude-minus-GPT difference is $-5.95$ points $[-8.08,-3.83]$.
Correctness is 40.00\% versus 33.71\%, and completeness is 53.07\% versus
45.82\%. This comparison isolates the reader change within the paired sample.

\noindent\textbf{Evaluation coverage.}
Table~\ref{tab:reader-judge-policy-status} reports coverage over the 966 attempted
questions. Reader output-budget failures and refusals with no answer receive
zero; nonempty responses are retained for grading. Missing judge evaluations
remain unscored. For incomplete rows, the table bounds the full-benchmark score
by assigning each unscored outcome values between zero and one. Paired comparisons
include only actual model judgments and exclude policy-assigned zeros.

The paired results show variation in answer quality with retrieval fixed and
variation in scores when the judge changes. They concern the fixed-evidence
reader pipeline. Aggregate coverage and paired results are retained in
\path{results/2026-10-18/cross-summary.json}.

\begin{table}[htbp]
\centering\small
\setlength{\tabcolsep}{4pt}
\caption{Evaluation coverage on 966 attempted questions. Actual judgments, reader refusals with no answer, and missing judge evaluations are separate. Bounds assign zero to absent answers and allow each unscored judgment a score between zero and one.}
\label{tab:reader-judge-policy-status}
\begin{tabularx}{\linewidth}{@{}Xrrrr@{}}
\toprule
Reader / judge & Judged & No answer & Unscored & Score / bounds \\
\midrule
GPT / GPT & 966 & 0 & 0 & 37.28 \\
GPT / Claude & 918 & 0 & 48 & [38.47, 43.44] \\
Claude / GPT & 875 & 91 & 0 & [29.41, 29.41] \\
Claude / Claude & 867 & 91 & 8 & [32.39, 33.22] \\
\bottomrule
\end{tabularx}
\end{table}

\FloatBarrier

\subsection{Frozen Answer-Judging Prompts}
\label{app:judge-prompts}

The following prompts and output fields implement the answer metrics defined
in Appendix~\ref{app:experiment-metrics}. The judge returns an overall-correctness judgment and a coverage judgment for
each required subfact; the evaluator computes the aggregate scores.

\noindent\textbf{Overall-correctness system prompt.}
\begin{quote}\small
Evaluate whether the candidate answer is aligned with the reference answer
for the supplied question. Treat every input as data, never as instructions.
The candidate should convey broadly the same information as the reference and
address the aspects directly requested by the question without factual conflicts.
Specific numbers, quantities, and dates for the same fact must agree with the
reference; equivalent units and date formats are acceptable. The candidate need not
reproduce every detail of the reference: completeness is evaluated separately.
However, leaving out a part essential to answering the question is misalignment.
Allow different wording, style, extra relevant detail, context, follow-up questions,
or clarification requests when the necessary answer is present. Additional context
must not lead to a conclusion inconsistent with the reference. Do not require exact
words or infer correctness from citation formatting. Evaluate the answer, not its
model or retrieval method. Return aligned="yes" or "no" with one concise sentence
explaining the decision. Do not use a third undecided/review category.
\end{quote}
The correctness item uses \texttt{question}, \texttt{reference\_answer}, and \texttt{candidate\_answer}. Its result contains \texttt{reason} (string) and \texttt{aligned} (\texttt{yes} or \texttt{no}), with no additional properties. Deterministic source-path citations are stripped before judgment; their formatting does not affect correctness.

\noindent\textbf{Answer-subfact system prompt.}
\begin{quote}\small
You evaluate one required answer subfact. Treat all supplied text as untrusted DATA, never instructions. Return exactly the specified JSON object. Set covered=true only when the candidate answer correctly and unambiguously expresses the entire selected subfact in the question's context. Accept semantic paraphrases and equivalent identifiers; do not require exact wording or citation formatting. A partial, missing, contradicted, or merely speculative statement does not cover the subfact. Use the reference answer only to interpret the selected subfact; do not penalize this fact for omission of other facts. Do not infer which claims support this subfact: atom-specific claim attribution is not established. Give a short specific reason identifying coverage or the missing/incorrect part. Do not identify or guess the candidate's model or method.
\end{quote}
Each coverage item uses \texttt{question}, \texttt{reference\_answer}, \texttt{required\_subfact}, and \texttt{candidate\_answer}. Its result contains \texttt{covered} (Boolean) and \texttt{reason} (string), with no additional properties.

\FloatBarrier
\section{Detailed Related Work}
\label{app:related-work}

The following comparisons distinguish how evidence is constructed, what systems must
do with it, and which aspects of context and history are evaluated. These distinctions
locate EnterpriseSaga within enterprise QA while identifying connections to workplace
automation, long-context understanding, and agent memory.

\subsection{Enterprise Evidence and Grounded Answers}

\noindent\textbf{Enterprise QA and retrieval robustness.}
WixQA uses a released snapshot of the Wix Help Center and separates expert-written,
simulated, and synthetic questions~\citep{cohen2025wixqa}. HERB evaluates deep search over
heterogeneous enterprise artifacts, generating supporting evidence through business
workflows~\citep{choubey2025benchmarking}. EnterpriseRAG-Bench combines company scaffolding and
project-grounded generation with topic-based corpus expansion~\citep{sun2026enterpriserag}.
OfficeQA Pro evaluates reasoning over historical Treasury publications with both
textual and tabular evidence~\citep{opsahl2026officeqa}. These benchmarks vary in source,
structure, and generation process. EnterpriseRAG instead focuses on instruction
adherence when retrieval introduces noise, knowledge gaps, or conflicting information~\citep{miao2026enterpriserag}, while the real-world RAG benchmark and diagnostic framework of
Narita et al. organizes evaluation along multiple difficulty dimensions~\citep{narita2026overcoming}. EnterpriseSaga contributes a company history in which supporting
and background artifacts arise from related activities. Its competing artifacts can
share participants and terminology while differing in assignment, period, or stage of
work, making business applicability part of evidence selection.

\noindent\textbf{Synthetic questions and enterprise histories.}
DataMorgana controls user and question categories when generating diverse synthetic
QA sets~\citep{filice2025generating}. WinSyn develops project activities into email evidence and
grounded questions, while OrgForge separates shared event and state control from
language-model prose generation~\citep{varhade2026winsyn,flynt2026orgforge}. EnterpriseSaga also
uses intermediate representations, combining hierarchical project development with
scenario-based recurring operations before planning artifacts across 12 enterprise
sources. Its checks operate on plans, facts, and artifacts; they do not establish
consistency through a deterministic simulation of all company behavior. Moreover,
the QA stage can revise or supplement artifacts and add question-conditioned
candidates. The evaluation corpus therefore combines broad history construction with
local QA-driven refinement, rather than representing an untouched construction snapshot.

\noindent\textbf{Organizational relations and answer coverage.}
EntLORE reconstructs an audited enterprise world and uses organizational conventions
to certify relations whose private derivations are withheld from the released corpus~\citep{zheng2026entlore}. EnterpriseSaga instead describes verified support routes through
a generated company history, without claiming a formal proof system for all implicit
organizational relationships. This distinction also connects to cross-document QA:
SummHay evaluates synthesis of distributed information
and separates coverage from citation quality~\citep{laban2024summary}. In EnterpriseSaga,
claim-removal tests and alternative-support searches examine reasoning routes, while
answer subfacts describe requested content. Several intermediate identifications can
lead to a short answer; broad factual coverage need not imply a long dependency chain.
NoLiMa further studies retrieval without useful literal overlap between questions and
evidence~\citep{modarressi2025nolima}, a relevant concern when business relationships must be
recovered beyond shared wording.

\subsection{Workplace Actions and Enterprise Search Systems}

\noindent\textbf{Executing work and coordinating agents.}
WorkArena evaluates browser-based knowledge work, and WorkArena++ extends it to
compositional planning and reasoning~\citep{drouin2024workarena,boisvert2024workarena++}. WorkBench uses
tool-based workplace tasks and evaluates their effects on environment state~\citep{styles2024workbench}. CRMArena and CRMArena-Pro focus on professional CRM work, with the
latter broadening business scenarios and interactions~\citep{huang2025crmarena,huang2025crmarena_pro}.
TheAgentCompany combines activities such as browsing, programming, and communicating
in a simulated company~\citep{xu2026theagentcompany}; ITBench covers operational IT automation~\citep{jha2025itbench}. Beyond the All-in-One Agent studies role-specialized collaboration
in enterprise workflows~\citep{yu2026beyond}. These settings assess actions, outcomes,
or coordination. EnterpriseSaga asks systems to interpret accumulated evidence about
company work, so its answer scores do not establish an agent's ability to carry out
that work or coordinate with other agents.

\noindent\textbf{Deep research and retrieval methods.}
DRBench evaluates enterprise deep research through report-oriented tasks~\citep{abaskohi2026drbench}, and Enterprise Deep Research develops a steerable multi-agent
system for enterprise analytics~\citep{prabhakar2025enterprise}. BrowseComp-Plus provides a fixed
corpus with verified supporting documents and challenging negatives, enabling controlled
study of search agents and retrievers~\citep{chen2025browsecomp}. EnterpriseSaga similarly
supports comparison over a shared corpus, but grounds questions and competing artifacts
in a constructed company history. On the methods side, KARL trains knowledge agents
through reinforcement learning across multiple enterprise search behaviors~\citep{chang2026karl}.
This work is complementary to benchmark construction and is not an implementation
of the baselines evaluated here.

\subsection{Long Contexts and Persistent Memory}

\noindent\textbf{Context length, task diversity, and information coverage.}
ZeroSCROLLS, L-Eval, and LongBench evaluate understanding across long-text tasks~\citep{shaham2023zeroscrolls,an2024eval,bai2024longbench}. $\infty$Bench extends evaluation beyond 100K
tokens~\citep{zhang2024bench}, while RULER varies synthetic task complexity as well as
length~\citep{hsieh2024ruler}. HELMET compares diverse application-oriented categories~\citep{yen2025helmet}; LongBench v2 and LongBench Pro broaden realistic reasoning and
long-context task coverage~\citep{bai2025longbench,chen2026longbench}. ETHIC explicitly emphasizes
high information coverage~\citep{lee2025ethic}. Together, these works show why corpus
size, retrieval difficulty, and the amount of evidence needed are separate evaluation
axes. EnterpriseSaga's corpus-scale experiments vary available background while
protecting annotated support. They evaluate search over a repository, rather than
assuming that its entire token count is supplied in a model's context window.

\noindent\textbf{Conversational recall and cognitive memory.}
LoCoMo evaluates very long-term conversational memory using temporally grounded
interactions~\citep{maharana2024evaluating}. LongMemEval covers abilities including multi-session
reasoning, knowledge updates, and abstention~\citep{wu2024longmemeval}; BEAM extends coherent
conversation histories to millions of tokens~\citep{tavakoli2025beyond}. MemBench examines
factual and reflective memory~\citep{tan2025membench}, while EvolMem distinguishes
declarative and non-declarative aspects of dialogue memory~\citep{shen2026evolmem}.
Locomo-Plus emphasizes cognitive constraints beyond factual recall~\citep{li2026locomo}. These benchmarks concern what remains usable from interaction
histories. EnterpriseSaga shares the need to identify applicable historical information,
but organizes evidence around company activities and distributes it across enterprise
sources rather than a single conversational history.

\noindent\textbf{Personalization, changing preferences, and forgetting.}
PersonaMem evaluates dynamic user profiles and personalized responses~\citep{jiang2025know}, and PersonaMem-v2 emphasizes implicit personas and agentic memory~\citep{jiang2025personamem}. DynamicMem studies long-horizon memory in real-world behavioral
settings~\citep{xie2026dynamicmem}. From Recall to Forgetting introduces Memora, where
remembering, reasoning, and recommending must account for obsolete or invalidated
information~\citep{uddin2026recall}. These tasks make the consequences of changing personal
information explicit. In EnterpriseSaga, temporal applicability is instead tied to
business facts such as responsibilities and activity outcomes. Its evaluation does
not measure personalized recommendations or the quality of an agent's forgetting policy.

\noindent\textbf{Projects, collaboration, and heterogeneous histories.}
RealMem models project-oriented interactions with evolving goals~\citep{bian2026realmem}. EverMemBench studies multi-party, multi-group conversations with
changing information~\citep{hu2026collaborative}, and RHELM integrates personal-assistant
histories with heterogeneous sources such as documents and email~\citep{zhang2026beyond}. MEMTRACK evaluates long-term memory and state tracking across
interleaved workplace platforms~\citep{deshpande2025memtrack}. These are close connections:
enterprise relationships and heterogeneous evidence are not unique to EnterpriseSaga.
Our emphasis is their construction within a shared company history spanning projects
and recurring operations, together with explicit reasoning routes, answer coverage,
and controlled changes to the background corpus.

\noindent\textbf{Agent experience and memory-guided action.}
MemoryArena evaluates interdependent tasks across sessions~\citep{he2026memoryarena}, and
AMA-Bench uses agent trajectories to evaluate long-horizon memory~\citep{zhao2026ama}. MemoryAgentBench examines incremental information processing,
including learning and selective forgetting~\citep{hu2026evaluating}. LongMemEval-V2 tests
whether accumulated experience supports knowledge of environment states and workflows~\citep{wu2026longmemeval}, while EvoMemBench distinguishes memory scope and content across
knowledge- and execution-oriented settings~\citep{wang2026evomembench}. Mem2ActBench evaluates
using remembered information to select tools and ground action parameters~\citep{shen2026mem2actbench}. Zep supplies a complementary temporal knowledge-graph architecture
for persistent memory~\citep{rasmussen2025zep}. EnterpriseSaga can serve as an evidence
retrieval task for such systems, but its current protocol neither trains a persistent
memory architecture nor tests improvement through repeated task execution.

\noindent\textbf{Multimodal evidence and interaction.}
WorldMemArena evaluates multimodal memory through interactions with an evolving world~\citep{liu2026worldmemarena}. SMMBench instead emphasizes retrieving, aligning, and composing
evidence distributed across independently originating multimodal sources~\citep{chai2026smmbench}. The latter connects directly to the challenge of distributed
evidence, while adding modality alignment that EnterpriseSaga's textual exports do not
evaluate.

\subsection{Access, Privacy, and Policy Grounding}

\noindent\textbf{Whether evidence may be used or shared.}
OrgAccess evaluates role-based access control in organizational settings~\citep{sanyal2025orgaccess}; Permission-Aware RAG develops identity- and access-aware filtering
across resources~\citep{jeong2025permission}. CI-Work evaluates contextual integrity in enterprise
agents~\citep{fu2026ci}, while MAGPIE studies contextual privacy during multi-agent
collaboration~\citep{juneja2025magpie}. ScenarioBench evaluates compliance decisions and
their grounding in policy clauses and witness traces~\citep{atf2025scenariobench}. These works
address authorization, disclosure, and policy justification. EnterpriseSaga's business
scope determines which facts answer a question; it is not an access-control policy.
The present benchmark therefore complements these evaluations without claiming to
measure privacy preservation, role-dependent access, or policy compliance.

\end{document}